\documentclass[11pt]{article}

\newif\ifblind        \blindfalse         
\newif\ifdoublespaced \doublespacedfalse  
\newif\ifcompactback  \compactbacktrue    

\newcommand{\mainpagelimit}{30}         

\usepackage[margin=1in]{geometry}
\usepackage{setspace}

\usepackage{graphicx}
\usepackage{amsthm,amsmath,amssymb}
\usepackage{multirow}
\usepackage{url}
\usepackage{algorithm}
\usepackage{algorithmic}
\usepackage{bm}
\usepackage{dsfont}
\usepackage{natbib}
\usepackage[colorlinks=true,
            linkcolor=blue,
            citecolor=blue,
            urlcolor=blue]{hyperref}
\usepackage{subcaption}
\usepackage{xcolor}
\definecolor{navy}{rgb}{0.10,0.25,0.60}

\newcommand{\papertitle}{Active Estimation and Inference for Logistic Regression with Imbalanced Data}
\title{\papertitle}
\ifblind
  \author{}
  \date{}
  \hypersetup{pdfauthor={}}
\else
  \author{Lehao Fu\thanks{Department of Statistics and Data Science, Cornell University, Ithaca, NY 14853. E-mail: \texttt{lf449@cornell.edu}.}
    \and
    Yang Ning\thanks{Department of Statistics and Data Science, Cornell University, Ithaca, NY 14853. E-mail: \texttt{yn265@cornell.edu}.}}
  \date{\today}
\fi

\makeatletter
\newcommand{\EndOfMainText}{%
  \ifdoublespaced
    \clearpage
    \@tempcnta=\numexpr\value{page}-1\relax
    \typeout{^^J*** Main text: \the\@tempcnta\space pages (limit: \mainpagelimit) ***^^J}%
    \ifnum\@tempcnta>\mainpagelimit\relax
      \@latex@warning@no@line{Main text is \the\@tempcnta\space pages,
        over the \mainpagelimit-page limit}%
    \fi
    \ifcompactback\singlespacing\fi
  \fi
}
\makeatother

\newcommand{\RR}{\mathbb{R}}
\newcommand{\EE}{\mathbb{E}}
\newcommand{\PP}{\mathbb{P}}
\newcommand{\bX}{\mathbf{X}}
\newcommand{\bS}{\mathbf{S}}
\newcommand{\bZ}{\mathbf{Z}}
\newcommand{\bx}{\mathbf{x}}
\newcommand{\bv}{\mathbf{v}}
\newcommand{\thact}{\hat{\btheta}_{\mathrm{act}}}
\newcommand{\thada}{\hat{\btheta}_{\mathrm{ada}}}
\newcommand{\thran}{\hat{\btheta}_{\mathrm{ran}}}
\newcommand{\Hact}{\hat{H}_{\mathrm{act}}}
\newcommand{\Hada}{\hat{H}_{\mathrm{ada}}}
\newcommand{\Ract}{R^{\mathrm{act}}}
\newcommand{\Rada}{R^{\mathrm{ada}}}
\newcommand{\Rran}{R^{\mathrm{ran}}}
\newcommand{\bu}{\mathbf{u}}
\newcommand{\bl}{\mathbf{l}}
\newcommand{\bt}{\mathbf{t}}
\newcommand{\bw}{\mathbf{w}}
\newcommand{\ba}{\mathbf{a}}
\newcommand{\bb}{\mathbf{b}}
\newcommand{\btheta}{\bm{\theta}}
\newcommand{\bbeta}{\bm{\beta}}
\newcommand{\bmu}{\bm{\mu}}
\newcommand{\bomega}{\bm{\omega}}
\newcommand{\ind}{\mathds{1}}
\newcommand{\Var}{\mathrm{Var}}
\newcommand{\sd}{\mathrm{sd}}
\newcommand{\neff}{n_{\textrm{eff}}}
\providecommand{\norm}[1]{\|#1\|}
\providecommand{\bnorm}[1]{\big\|#1\big\|}

\ifx\theorem\undefined
\newtheorem{theorem}{Theorem}[section]
\fi

\ifx\remark\undefined
\newtheorem{remark}{Remark}
\fi

\ifx\lemma\undefined
\newtheorem{lemma}{Lemma}[section]
\fi
\ifx\proposition\undefined
\newtheorem{proposition}{Proposition}[section]
\fi
\ifx\corollary\undefined
\newtheorem{corollary}{Corollary}[section]
\fi
\ifx\definition\undefined
\newtheorem{definition}{Definition}[section]
\fi
\ifx\assumption\undefined
\newtheorem{assumption}{Assumption}[section]
\fi
\ifx\claim\undefined
\newtheorem{claim}{Claim}[section]
\fi

\begin{document}

\ifblind
  \begin{center}
    {\LARGE \papertitle\par}
  \end{center}
  \vspace{1em}
\else
  \maketitle
\fi

\setstretch{1.3}

\begin{abstract}
We study logistic regression with a vanishing minority class proportion $\delta$ when covariates are available for a pool of $N$ observations but only $n$ labels can be acquired in expectation. We propose a two-stage active sampling algorithm that first obtains a pilot estimator from a random sample and then samples observations from an active set near the estimated Bayes decision boundary. Our results reveal that active sampling substantially alleviates the degeneracy of the Fisher information under severe class imbalance, but the scarcity of informative observations in the unlabeled pool emerges as a new statistical bottleneck. The interplay between these two phenomena gives rise to a phase transition in estimation accuracy. Specifically, suppressing logarithmic factors throughout, we show that the $L_2$ estimation error of the active sampling estimator is $O_p(\sqrt{d/\min\{n,NP_S\}})$, where $d$ is the parameter dimension and $P_S$ is the probability mass of the active set. When the pool is sufficiently large, the estimator achieves the rate $O_p(\sqrt{d/n})$, substantially improving upon the random sampling rate $O_p(\sqrt{d/(n\delta)})$. For smaller pools, however, active sampling can yield a slower convergence rate than random sampling. We therefore develop a budget-adaptive algorithm that achieves the rate $O_p(\sqrt{d/\min\{n,NP_S+n\delta\}})$, retaining the advantages of active sampling while guaranteeing a rate at least as fast as that of random sampling across all regimes. A matching local minimax lower bound establishes the rate optimality of the budget-adaptive estimator and reveals how $n$, $N$, and $\delta$ jointly determine the fundamental limits of estimation accuracy. We further establish the asymptotic normality of both estimators and construct asymptotically valid confidence intervals for the regression parameters. Simulation studies and a real data analysis support our theoretical findings.
\end{abstract}


\section{Introduction}

Binary data with a rare class, commonly referred to as imbalanced data, arise in many applications, including fraud detection \citep{bolton2002statistical} and the diagnosis of rare diseases \citep{mitani2020small}. Statistical analysis of such data typically requires a large sample size to ensure that sufficiently many observations from the minority class are available. In many applications, however, while a large pool of unlabeled data is readily available, collecting the responses, or labels, for the entire pool can be prohibitively expensive or even infeasible. For example, consider a study that aims to identify risk factors for a rare disease using electronic health record (EHR) data. Patient characteristics, such as demographic information and routine biomarkers, are readily accessible, whereas assessing the disease status of each patient may require manual chart review by medical experts or additional costly clinical tests. Under a limited budget, researchers can acquire disease labels for only a relatively small subset of patients in the EHR database. More generally, we consider a setting in which the covariates are fully observed for a large pool of observations, whereas the labels are initially unobserved and can be acquired for only a small subset of the pool. When the minority class is rare, random sampling from the pool may yield too few minority observations for accurate parameter estimation. This raises a natural question: how can we leverage the covariate information in the unlabeled pool to select observations for labeling and therefore improve estimation accuracy under a limited label budget?

In this paper, we investigate this question in the context of logistic regression. Let $\delta = \PP(Y=1)$ denote the minority class proportion, and consider the regime in which $\delta \rightarrow 0$. Suppose that the covariates are available for a pool of $N$ observations, but labels can be acquired for only $n$ observations in expectation, where the label budget $n$ can be much smaller than the pool size $N$. A fundamental challenge in estimating the regression parameters under class imbalance is the degeneracy of the Fisher information. Under random sampling, we show that the minimum eigenvalue of the Fisher information per labeled observation vanishes at the rate $\delta$, as $\delta \rightarrow 0$. Consequently, the effective sample size under random sampling is of order $n\delta$, corresponding to the expected number of labeled minority observations, which can be substantially smaller than the label budget $n$. This observation motivates us to investigate whether the degeneracy of the Fisher information can be alleviated by strategically selecting observations for labeling. A key insight is that sampling observations near the decision boundary offers a natural way to mitigate class imbalance in the labeled sample and increase the information contributed by each acquired label. Since the Bayes decision boundary is unknown, we propose a two-stage active sampling algorithm. In the first stage, we obtain a pilot estimator using a random sample from the unlabeled pool. In the second stage, we construct an active set around the estimated Bayes decision boundary and randomly select observations from this set for labeling.

Theorem \ref{thm: para bound for active} shows that the $L_2$ estimation error of our proposed active sampling estimator is $O_p(\sqrt{\frac{d}{\min (n, NP_S)}})$ up to logarithmic factors in $n$, $d$ and $1/\delta$, where $d$ is the dimension of the regression parameter, and $P_S$ is the probability that the covariates belong to the active set. We establish a sharp characterization of $P_S$ under the conditional Gaussian design, which shows that the leading term of $P_S$ decays to $0$ exponentially in $\log^2 (1/\delta)$ as $\delta\rightarrow 0$. Together, these results reveal a phase transition in the estimation rate governed by the interplay among the label budget $n$, the pool size $N$, and the minority class proportion $\delta$. When $n\lesssim NP_S$, its estimation error reduces to $O_p(\sqrt{d/n})$ up to logarithmic factors. This is the same rate as that attainable with $n$ i.i.d.\ samples from a balanced logistic regression model. Compared with the random sampling estimator, whose estimation error is of order $O_p(\sqrt{d/(n\delta)})$, the active sampling estimator achieves a faster convergence rate and, more importantly, its dependence on $\delta$ is only logarithmic. When $n \gtrsim NP_S$, however, either the pool is too small or the class imbalance is too severe to provide sufficiently many observations in the active set. In this regime, the estimation error is of order $O_p(\sqrt{d/(NP_S)})$, which can be even larger than that of the random sampling estimator. This reveals a fundamental limitation of restricting sampling to the active set. A more refined characterization of the phase transition is provided in Remark~\ref{rmk: regime boundary}. A discussion from the perspective of Fisher information is shown in Remark \ref{rem_act_infor}.

To overcome this limitation, we propose a budget-adaptive sampling algorithm that allocates the remaining label budget to observations randomly selected from outside the active set. An appealing feature of this procedure is that its Fisher information per labeled observation is a convex combination of those under active and random sampling, with the mixing weight automatically determined by the availability of observations in the active set relative to the label budget. We refer to Remark \ref{rem_ada_infor} for details.  Proposition~\ref{prop: adaptive} shows that the estimation error of the budget-adaptive estimator is $O_p(\sqrt{\frac{d}{\min (n, NP_S+n\delta)}})$ up to logarithmic factors in $n$, $d$ and $1/\delta$. Heuristically, this rate yields three regimes. When the pool is sufficiently large ($NP_S \gtrsim n$), the budget-adaptive estimator achieves the same fast rate $O_p(\sqrt{d/n})$ as the active sampling estimator. When the pool is of moderate size ($n\delta \lesssim NP_S \lesssim n$), the estimation rate deteriorates to $O_p(\sqrt{d/(NP_S)})$ but remains favorable relative to random sampling. When the pool is small ($NP_S \lesssim n\delta$), the estimation rate matches that of random sampling, namely, $O_p(\sqrt{d/(n\delta)})$. Thus, the budget-adaptive algorithm retains the advantages of active sampling when the pool is sufficiently large or moderately sized, while guaranteeing a rate at least as fast as that of random sampling across all three regimes, up to logarithmic factors.

To establish the rate optimality of the budget-adaptive algorithm, we develop a local minimax framework that characterizes the fundamental limits of estimation under a label budget. Specifically, we consider the worst-case risk over a local neighborhood of conditional Gaussian models and minimize this risk jointly over all estimators based on the observed data and a suitable class of sampling schemes that do not rely on unobserved labels. The minimax lower bound established in Theorem~\ref{thm: lower-bound} matches the convergence rate of the budget-adaptive estimator up to logarithmic factors across all three regimes. This result demonstrates that the dependence of the estimation rate on $n$, $N$, and $\delta$ is intrinsic to the problem.

Finally, we develop a framework for statistical inference on the regression parameters based on both the active sampling and budget-adaptive estimators. Theorems~\ref{thm: CLT of Algo 1} and~\ref{thm: CLT of Algo 2} establish the asymptotic normality of the two estimators, respectively. The corollaries further show that their asymptotic variances can be consistently estimated using the corresponding empirical Hessian matrices. These results enable the construction of asymptotically valid $(1-\alpha)$-level confidence intervals for the regression parameters.

\noindent\textbf{Related literature}. Logistic regression with imbalanced data has been studied by \cite{king2001logistic}, \cite{owen2007infinitely} and \cite{wang2020logistic}, among others. In particular, \cite{wang2020logistic} established the asymptotic normality of the maximum likelihood estimator (MLE) and showed that its convergence rate is determined by the number of minority observations rather than the total sample size. Several sampling strategies have been proposed to address class imbalance. One widely used approach is case-control sampling, which retains observations from the minority class while subsampling those from the majority class \citep{anderson1972separate, prentice1979logistic, scott1986fitting, king2001logistic, fithian2014local, han2020local, wang2020logistic, wang2021nonuniform}. Since the amount of information available for estimation is largely determined by the number of minority observations, a substantial fraction of the majority observations can be discarded with little loss of statistical efficiency. Another approach is to oversample minority observations or generate synthetic observations from the minority class \citep{chawla2002smote}. Both approaches, however, rely on knowledge of class membership to distinguish $Y=1$ from $Y=0$. Consequently, they are not directly applicable to our setting, where only the covariates are initially observed.


When only the covariates are initially observed, a central question is which observations to select for labeling under a limited label budget. This problem has been studied in the statistics literature under the framework of subsampling under measurement constraints \citep{wang2017computationally, zhang2021optimal, liu2022sat, duan2024active, zrnic2024active} and in the machine learning literature under the framework of pool-based active learning \citep{balcan2007margin, castro2008minimax, koltchinskii2010rademacher, minsker2016active, chaudhuri2015convergence, wang2016noise}. Methods for subsampling under measurement constraints typically seek to optimize an experimental design criterion, such as the MSE of the resulting estimator. However, the existing theory is largely developed under a fixed data-generating distribution and does not address the increasingly imbalanced regime in which $\delta \rightarrow 0$. Moreover, little is known about the fundamental limits on estimation accuracy imposed by the finite size of the unlabeled pool in this regime.

Active learning methods, on the other hand, often seek to improve upon the classification performance of passive learning by sampling observations near the estimated decision boundary. Although our approach shares this sampling strategy, it differs from existing active learning methods in several important respects. First, our primary objective is to improve parameter estimation and statistical inference by mitigating class imbalance in the labeled sample and alleviating the degeneracy of Fisher information, whereas much of the active learning literature focuses on reducing misclassification error. Second, our algorithm requires only two stages of label acquisition, making it particularly appealing in applications where repeated rounds of labeling are costly or logistically challenging. Third, we explicitly account for the finite size of the unlabeled pool. While many existing active learning methods implicitly assume that the unlabeled pool is sufficiently large to supply the desired observations throughout the sampling process, our results reveal a new phenomenon that the pool size $N$ can fundamentally constrain the gains from active sampling. Finally, the existing active learning theory does not address the increasingly imbalanced regime in which $\delta \rightarrow 0$. To the best of our knowledge, neither strand of the literature has characterized how the label budget $n$, the pool size $N$, and the minority class proportion $\delta$ jointly determine the optimal estimation rate and the validity of statistical inference.

The rest of the paper is organized as follows. Section \ref{sec: setup} introduces the model and the two-stage active sampling algorithm. Section \ref{sec: upper bound} shows the convergence rates of random sampling and active sampling. Section \ref{sec: budget-adaptive active} presents the budget-adaptive algorithm, and Section \ref{sec: lower-bound} establishes the minimax lower bound. Section \ref{sec: inference} studies asymptotic normality and active inference. Sections \ref{sec: simulation} and \ref{sec: real data} report the simulation studies and the real data analysis. Section \ref{sec: conclusion} concludes the paper. The proofs and additional technical details are given in the Appendix.


\noindent\textbf{Notation.} For a vector $\bv$, $\norm{\bv}_2$ and $\norm{\bv}_\infty$ denote its Euclidean norm and maximum norm. For a symmetric matrix $A$, $\lambda_{\min}(A)$ and $\lambda_{\max}(A)$ denote its smallest and largest eigenvalues, $\norm{A}_{op}$ denotes its operator norm, and $A \preceq B$ means that $B - A$ is positive semidefinite. We write $\mathbb{I}$ for the identity matrix and $\ind(\cdot)$ for the indicator function. For $\btheta \in \RR^{d}$ and $r > 0$, $B(\btheta, r) = \{\btheta' : \norm{\btheta' - \btheta}_2 \leq r\}$ denotes the Euclidean ball. For $k \in \{0, 1\}$, $\EE_k$, $\PP_k$ and $\Var_k$ denote the expectation, probability and variance conditional on $Y = k$. For two sequences $a_n$ and $b_n$, we write $a_n \lesssim b_n$ if $a_n \leq C b_n$ for some constant $C > 0$, $a_n \gtrsim b_n$ if $b_n \lesssim a_n$, and $a_n \asymp b_n$ if both hold. We write $a \wedge b = \min(a, b)$ and $a \vee b = \max(a, b)$. Throughout the paper, $c$ and $C$ denote positive constants that do not depend on $n$, $N$, $d$ or $\delta$ and whose values may change from line to line.

\section{Model Setup and Active Estimation}\label{sec: setup}
\subsection{Logistic Regression with Imbalanced Data}
Let $\bX \in \RR^d$ denote a vector of covariates and $Y \in \{0,1\}$ a binary response. We consider the logistic regression model, 
\[
p_{\btheta}(\bx) = \sigma(\btheta^T \tilde{\bx}) = \sigma(\alpha + \bbeta^T \bx) = \frac{e^{\btheta^T \tilde{\bx}}}{1 + e^{\btheta^T \tilde{\bx}}},
\]
where $\sigma(x) = \frac{1}{1+e^{-x}}$ is the sigmoid function, $\tilde{\mathbf{x}}=(1,\bx^T)^T$, and $\btheta=(\alpha,\bbeta^T)^T$ consists of an intercept $\alpha \in \RR$ and a vector of regression coefficients $\bbeta \in \RR^d$. We assume that the logistic model is correctly specified, i.e., there exists a unique parameter $\btheta^*$ such that $\PP(Y=1 \mid \bX = \bx)=p_{\btheta^*}(\bx)$. 

To characterize the degree of class imbalance, let $\delta = \PP(Y=1)$ denote the minority class proportion, and consider the regime $\delta \rightarrow 0$. To relate $\delta$ to the logistic model, let $f_k(\bx)$ denote the conditional density of $\bX$ given $Y=k$ for $k=0,1$. The marginal density of $\bX$ is $f(\bx) = \delta f_1(\bx) + (1-\delta)f_0(\bx)$. By Bayes’ formula, we have
\begin{equation}\label{eq: bayes density}
    \PP(Y=1 \mid \bX = \bx) = \frac{\delta f_1(\bx)}{f(\bx)} = \frac{\delta f_1(\bx)}{\delta f_1(\bx) + (1-\delta)f_0(\bx)}.
\end{equation}
Under the logistic model, the corresponding log odds under (\ref{eq: bayes density}) can be computed as
\[
\alpha^* + \bbeta^{*T}\bx = \log{\frac{\PP(Y=1 \mid \bX = \bx)}{\PP(Y=0 \mid \bX = \bx)}} = \log{\frac{\delta f_1(\bx)}{(1-\delta) f_0(\bx)}} = \log{\frac{\delta}{1-\delta}} + \log \frac{f_1(\bx)}{f_0(\bx)}.
\]
Thus, a sufficient condition for the logistic model to be correctly specified is that 
\begin{equation}\label{eq_truth}
f_1(\bx)=f_0(\bx)\exp(\bbeta^{*T}\bx-C), ~~\textrm{and}~~\alpha^*=\log\frac{\delta}{1-\delta} - C 
\end{equation}
where $C=\log \int f_0(\bx)\exp(\bbeta^{*T}\bx)d\bx$ is a normalization constant. If $C$ is bounded as $\delta \to 0$, then $\alpha^* = \log\delta + O(1)$ and hence $\alpha^* \to -\infty$. Thus, increasing class imbalance manifests itself through a diverging negative intercept, which can cause the Fisher information to degenerate as $\delta\rightarrow 0$ and complicate both parameter estimation and statistical inference; see Remark \ref{rem_fisher}.

\subsection{A Framework of Active Sampling and Estimation}
In this section, we propose a framework of active sampling and estimation algorithms for logistic regression with imbalanced data. We start with a large unlabeled data pool $D = \{\bX_i\}_{i=1}^N$ with $N$ i.i.d copies of $\bX$. Due to the budget constraint, we can only label a small subset of the observations in $D$. To simplify the presentation, for $i=1,...,N$, we introduce a binary indicator $R_i\in\{0,1\}$, where $R_i=1$ if the label $Y_i$ associated with $\bX_i$ is acquired and $R_i=0$ otherwise. We assume that the expected number of acquired labels satisfies $\EE(\sum_{i=1}^N R_i)\leq n$, where $n$ denotes the label budget. Our goal is to develop a framework that adaptively selects observations for labeling and provides corresponding estimation procedures for the unknown parameter $\btheta^*$.

To motivate our proposed method, we first introduce a benchmark estimator based on random sampling and discuss its limitations. In this method, we randomly sample $n$ observations in $D$ to acquire the labels and estimate $\btheta$ by the maximum likelihood estimators. In particular, we generate the binary indicator $\Rran_i\in\{0,1\}$ independently from a Bernoulli distribution with probability $n/N$. The corresponding negative log-likelihood function based on the labeled data is 
\begin{equation}
    L_n(\btheta) = - \frac{1}{N} \sum_{i=1}^N \left[Y_i \btheta^T\tilde\bX_i - \log(1+e^{\btheta^T\tilde\bX_i}) \right]\Rran_i.
\end{equation}
The random sampling  estimator is defined as $\thran = \arg\min_{\btheta} L_n(\btheta)$. Under this sampling scheme, the expected number of sampled cases $(Y_i=1)$ and controls $(Y_i=0)$ are $n\delta$ and $n(1-\delta)$. Under class imbalance, the effective sample size for the random sampling estimator $\thran$ is determined by the number of sampled cases $n\delta$, which can be substantially smaller than the overall label budget $n$. In other words, random sampling allocates most of the label budget to the majority class, resulting in an inefficient use of labeling resources.  More precisely, we establish the convergence rate of $\thran$ in Lemma \ref{thm: para bound for random}, and show that the convergence rate can be improved by using the proposed active sampling framework. 

A natural strategy to mitigate class imbalance is to oversample cases to construct a more balanced labeled dataset. However, the main obstacle is that the class labels are unavailable in the unlabeled dataset $D$, making it impossible to directly identify cases and controls before labeling. To overcome this difficulty, we exploit the connection between logistic regression and binary classification. Under the logistic regression model, the Bayes decision boundary is given by $B=\{\bX: \btheta^{*T} \tilde\bX=0\}$. By definition, for any $\bx\in B$, we have $\PP(Y=1 \mid \bX = \bx)=\PP(Y=0 \mid \bX = \bx)=1/2$. Consequently, if we could sample $n$ observations exactly on $B$, the resulting labeled dataset would be perfectly balanced in expectation, with $n/2$ cases and $n/2$ controls. 

However, in practice, sampling on the Bayes decision boundary is infeasible for two reasons. First, $B$ depends on the unknown parameter $\btheta^*$. Second, when some components of $\bX$ are continuous, the probability of observing a data point exactly on $B$ is typically zero. To address these challenges, we propose the following two-step active sampling procedure in Algorithm \ref{algo: active}.

We first randomly split the unlabeled data pool $D$ into 2 batches, $D_1$ and $D_2$, of sizes $N_1$ and $N_2$. We allocate the budget $n_1$ and $n_2$ to the two batches, where $N_1+N_2=N$ and $n_1+n_2=n$. In the first stage, we generate the binary indicator $R_i\in\{0,1\}$ independently from a Bernoulli distribution with probability $c_{n,1}=n_1/N_1$ for the observations in the first dataset $D_1$, that is
$$
\PP(R_i=1 \mid \bX_i) = c_{n,1}, ~~\textrm{where}~~\ c_{n,1} = \frac{n_1}{N_1}, \ \text{for } \bX_i \in D_1.
$$
We then acquire the labels of the selected observations and obtain a pilot estimator $\hat\btheta_1=\arg\min_{\btheta} L_{N_1}^{D_1}(\btheta)$, where  for $k=1,2$, we define 
\begin{equation}\label{eq: neg log likelihood}
    L_{N_k}^{D_k}(\btheta) = - \frac{1}{N_k} \sum_{\bX_i \in D_k} \left[Y_i \btheta^T\tilde\bX_i - \log(1+e^{\btheta^T\tilde\bX_i}) \right]R_i.
\end{equation}
Given the pilot estimator $\hat\btheta_1$, we construct an estimate of the Bayes decision boundary and define the active set
$$
S=\Big\{\bX: |\hat\btheta_1^T \tilde\bX| \leq b \Big\},
$$
where $b>0$ is a bandwidth tuning parameter controlling the width of the active set around the estimated decision boundary. In the second stage,  we propose to sample observations from $D_2$ falling within the active set $S$. Specifically, conditional on $\bX_i\in D_2$ and the pilot estimator $\hat\btheta_1$, we independently generate $\Ract_i\in\{0,1\}$  according to
$$
\PP(\Ract_i=1 \mid \bX_i, \hat\btheta_1) = c_{n,2} \ind(\bX_i \in S), ~~\textrm{where}~~\ c_{n,2} = \min\Big(\frac{n_2}{N_2 P_S}, 1\Big),
$$
where $P_S=\PP(\bX \in S|\hat\btheta_1)$ denotes the probability mass of the active set. This choice of $c_{n,2}$ ensures that, conditional on $\hat{\btheta}_1$, the expected number of labels acquired in the second stage is $\min\{n_2,N_2P_S\}$. In particular, when $N_2P_S\geq n_2$, the second-stage label budget is fully utilized in expectation. Otherwise, all observations in the active set are selected for labeling, leaving $n_2-N_2P_S$ labels unused in expectation. To address this limitation, we further generalize our active sampling framework to adaptively allocate the label budget when the number of available observations in the active set is limited; see Section \ref{sec: budget-adaptive active}.

The sampling probability $c_{n,2}$ depends on the unknown quantity $P_S$, which can be estimated empirically using an independent sample of unlabeled observations. For example, we can further partition $D_1$ into two subsets, $D_1^{(1)}$ and $D_1^{(2)}$, using the former to construct the pilot estimator $\hat{\btheta}_1$ and the latter to estimate $P_S$. To simplify the exposition and focus on the main ideas, we assume throughout the paper that $P_S$ is known.

Finally, we acquire the labels of the selected observations in $D_2$ and construct the active sampling estimator
 $$
\thact= \arg\min_{\btheta} L_{N_2}^{D_2}(\btheta),
$$ 
where $L_{N_2}^{D_2}(\btheta)$ is defined in (\ref{eq: neg log likelihood}) with $R_i$ replaced by $\Ract_i$. 

\begin{remark}[Fisher information]\label{rem_fisher}
The proposed active sampling strategy can also be motivated from the perspective of Fisher information. Under the logistic regression model, the Fisher information per observation is given by $\mathcal{I}(\btheta^*)=\EE[p_{\btheta^*}(\bX)\{1-p_{\btheta^*}(\bX)\}\tilde{\bX}\tilde{\bX}^T]$. Under random sampling, the expected scalar weight satisfies $\EE\left[p_{\btheta^*}(\bX)\{1-p_{\btheta^*}(\bX)\}\right]\leq \EE\left[p_{\btheta^*}(\bX)\right] =\delta$,
which vanishes as $\delta\rightarrow 0$. Under some regularity conditions, this implies the degeneracy of Fisher information under random sampling. In contrast, the scalar weight attains its maximum of $1/4$ on the Bayes decision boundary and remains bounded away from zero by a constant in a small neighborhood of the boundary. This observation provides an additional motivation for sampling observations near the Bayes decision boundary. We refer to Assumption~\ref{ass: RSC} and the  discussion for a more refined characterization of the Fisher information under active sampling.
\end{remark}

\begin{remark}[Model misspecification]
Our proposed active sampling estimator relies on the correct specification of the logistic regression model. To understand the implications of model misspecification, let $p^*(\bx)=\PP(Y=1\mid\bX=\bx)$ denote the true conditional probability, which need not follow a logistic regression model. Under random sampling, the population target $\btheta^\dagger$ of the MLE is the pseudo-true parameter satisfying
\[
    \EE\left[\{p^*(\bX)-p_{\btheta^\dagger}(\bX)\}
    \tilde{\bX}\right]=0.
\]
In contrast, the population target $\btheta_S^\dagger$ of the active sampling estimator satisfies
\[
    \EE\left[\{p^*(\bX)-p_{\btheta_S^\dagger}(\bX)\}
    \tilde{\bX}\mid\bX\in S\right]=0,
\]
where the expectation is taken conditional on the pilot estimator. When the logistic regression model is correctly specified, i.e., $p^*(\bx)=p_{\btheta^*}(\bx)$, both population targets coincide with $\btheta^*$ under suitable identifiability conditions. Under model misspecification, however, the pseudo-true parameter generally depends on the marginal distribution of the covariates. Consequently, restricting sampling to the active set may alter the population target, resulting in $\btheta_S^\dagger\neq\btheta^\dagger$. This distinction is particularly important in our setting, where the probability mass of the active set may vanish as $\delta\rightarrow 0$. In this regime, the active sampling estimator targets the best logistic approximation over a vanishingly small fraction of the population, which may differ substantially from its population-wide counterpart.

The primary objective of this paper is to characterize the statistical gains and fundamental limitations of active sampling for imbalanced data under a correctly specified logistic regression model. An interesting direction for future research is to investigate the extent to which these statistical gains can be retained under model misspecification.
\end{remark}

\begin{algorithm} 
    \caption{$\btheta \leftarrow$ Two-step Active Sampling Logistic Model}
    \label{algo: active}
 \begin{algorithmic}
     \STATE \textbf{input:} Unlabeled data pool $D = \{\bX_i\}_{i=1}^N$, label budget $n$
     \STATE \textbf{parameter:} Active set bandwidth $b$
     \STATE \textbf{Step 1:}
     \STATE \hspace*{5mm} Randomly split $D$ into 2 batches: $D_1,D_2$,  with batch sizes $N_1,N_2$ and label budgets $n_1, n_2$ with $N_1 + N_2 = N$ and $n_1 + n_2 = n$.
     \STATE \hspace*{5mm} Draw  data $\{\bX_i\}$ from $D_1$ with probability  $c_{n,1} = \frac{n_1}{N_1}$. Acquire the label $Y_i$ for each sampled data.  
     \STATE \hspace*{5mm} $\hat{\btheta}_1 \leftarrow \arg\min_{\btheta} L_{N_1}^{D_1}(\btheta)$. 

     \STATE \textbf{Step 2:}
     \STATE \hspace*{5mm} Compute the active set: $S \leftarrow \Big\{\bX: |\hat\btheta_1^T \tilde\bX| \leq b \Big\}$.
     \STATE \hspace*{5mm} Given $\bX_i \in S$, draw the data point $\bX_i$ from   $D_2$ with probability $c_{n,2} = \min(\frac{n_2}{N_2 P_S}, 1)$, where $P_S=\PP(\bX \in S|\hat\btheta_1)$. Acquire the label $Y_i$ for each sampled data.
     \STATE \hspace*{5mm} $\thact \leftarrow \arg\min_{\btheta} L_{N_2}^{D_2}(\btheta)$.
     \RETURN $\thact$
 \end{algorithmic}
\end{algorithm}

\section{Theoretical Results}\label{sec: upper bound}
In this section, we establish the convergence rates of the random sampling estimator $\thran$ and the active sampling estimator $\thact$ in the  regime where $n,N,d\rightarrow\infty$ and $\delta\rightarrow 0$. Throughout this section, all generic constants are independent of $n$, $N$, $d$, and $\delta$ and may vary from line to line.

\subsection{Assumptions}
\begin{assumption}[Coordinate Bound]\label{ass: coor bound} For $\bX = (X_1, \dots, X_d)^T \in \RR^d$, each coordinate is bounded by $|X_i| \leq M_n$, where $M_n$ is allowed to grow with $n$.
\end{assumption}

\begin{assumption}[Conditional Moments]\label{ass: moments} Let $\bmu_k = \EE[\bX \mid Y=k]$ and $\Sigma_k = \Var(\bX\mid Y=k)$ for $k = 0,1$. We assume $\norm{\bmu_1}_2 \leq C$ and $c_0 \mathbb{I} \preceq \Sigma_1 \preceq C_0 \mathbb{I}$ for some constants $c_0, C_0 > 0$. In addition, for any unit vector $\bv \in \RR^{d+1}$, $\EE[(\bv^T\tilde \bX)^4|Y=1] \leq C$.
\end{assumption}

\begin{assumption}[Model Parameters]\label{ass: par rate} 
The true parameters $\alpha^*$ and $\bbeta^*$ satisfies (\ref{eq_truth}) with $\alpha^* = \log \delta +O(1)$ and $\norm{\bbeta^*}_2 = O(1)$.
\end{assumption}

\begin{assumption}[Boundary Density]\label{ass: boundary density} Let $f_{\bbeta^{*T}\bX}(t)$ denote the density function of $\bbeta^{*T}\bX$. We assume that there exists a constant $h_0 > 0$ such that $f_{\bbeta^{*T}\bX}$ is continuous and positive on the interval $[-\alpha^* - h_0, -\alpha^*+h_0]$.
\end{assumption}

Define the following event $\mathcal G:=\{\norm{\hat\btheta_1-\btheta^{*}}_2\le r_1\}$, where $\hat \btheta_1$ is the pilot estimator in Algorithm \ref{algo: active} and $r_1=C M_n\sqrt{\frac{d\log d}{n_1\delta}}$ for some sufficiently large constant $C$.

\begin{assumption}[Curvature and Fisher Information under Active Sampling]\label{ass: RSC}
We assume there exists $\kappa_{\delta,b} > 0$ such that, under the event $\mathcal G$, 
\[
\lambda_{\min}\Big(\mathbb{E} \left[ p_{\btheta^*}(\bX)(1-p_{\btheta^*}(\bX))\tilde{\bX}\tilde{\bX}^T\Ract\mid \hat \btheta_1\right]\Big)\geq \rho_2^-,
\]
where $\rho_2^- = C \frac{n_2 \wedge (N_2 P_S)}{N_2}\kappa_{\delta,b}$ and $\kappa_{\delta,b}$ may depend on the minority proportion $\delta$ and the bandwidth $b$. 
\end{assumption}

Assumption \ref{ass: coor bound} is mainly used to simplify the analysis of our active sampling estimator $\thact$. This boundedness assumption is removed in Corollaries \ref{cor: random thm for gaussian} and \ref{cor: active thm for gaussian}, where we establish the convergence rate of the estimators when $\bX$ given $Y$ is Gaussian. The conditions in Assumption \ref{ass: moments} are imposed on the minority class only, because the Fisher information is dominated by the distribution of $\bX$ in the minority class. 
Assumption \ref{ass: par rate} ensures that the logistic model is correctly specified and $\norm{\bbeta^*}_2 = O(1)$ is a mild condition which holds when $\bX$ given $Y$ is Gaussian; see Corollaries \ref{cor: random thm for gaussian} and \ref{cor: active thm for gaussian}. Assumption \ref{ass: boundary density} implies that $\bX$ has positive probability mass around the Bayes decision boundary. Consequently, when the pilot estimator $\hat\btheta_1$ is sufficiently close to $\btheta^*$, the active set satisfies $\PP(\bX \in S|\hat\btheta_1)>0$ and the sampling probability $c_{n,2}$ is well defined.

Finally, Assumption \ref{ass: RSC} imposes a lower bound on the curvature of the population negative log-likelihood under active sampling at $\btheta^*$, conditional on the pilot estimator $\hat{\btheta}_1$. Compared to the balanced case, the verification of this assumption with imbalanced data is substantially more challenging. To see why, note that $\bX \in S$ is equivalent to $\hat\bbeta^T_1\bX \in [-\hat\alpha_1 -b, -\hat\alpha_1+b]$. Since $\alpha^* = \log \delta +O(1) \to -\infty$, the pilot estimator satisfies $\hat\alpha_1\rightarrow -\infty$. Therefore, the analysis relies on sharp bounds to control the mean and covariance of $\bX$, given that $\hat\bbeta^T_1\bX$ lies in a tail region. We verify Assumption \ref{ass: RSC} under the event $\mathcal G$ in Appendix~\ref{sec: Justify RSC}.

The curvature parameter $\rho_2^-$ can be decomposed, up to a constant factor, into two components, $\rho_2^-\asymp\frac{n_2\wedge(N_2P_S)}{N_2}\times \kappa_{\delta,b}$. The first component corresponds to the effective sampling rate, i.e., $\PP(\Ract_i=1\mid\hat{\btheta}_1)=c_{n,2}P_S$. The second component $\kappa_{\delta,b}$ characterizes the minimum eigenvalue of the Fisher information matrix per actively sampled observation. Define $\mathcal{I}^{\textrm{act}}(\btheta^*)=\EE[p_{\btheta^*}(\bX)\{1-p_{\btheta^*}(\bX)\}\tilde{\bX}\tilde{\bX}^T\mid\bX\in S,\hat{\btheta}_1]$. Then Assumption~\ref{ass: RSC} is equivalent to requiring that
$\lambda_{\min}(\mathcal{I}^{\mathrm{act}}(\btheta^*))\geq C\kappa_{\delta,b}$
on the event $\mathcal{G}$. Given the intuition in Remark \ref{rem_fisher}, it can be shown that the minimum eigenvalue of the Fisher information matrix per randomly sampled observation satisfies $\lambda_{\min}(\mathcal{I}(\btheta^*))\asymp \delta$. In contrast, under active sampling, $\kappa_{\delta,b}$ may decay only polynomially in $1/\log(1/\delta)$, which is substantially slower than the linear decay in $\delta$ under random sampling. In particular, we show that $\kappa_{\delta,b} \asymp (\log(1/\delta))^{-4}$ when $\bX$ given $Y$ is Gaussian in Appendix~\ref{sec: Justify RSC}. This comparison illustrates how active sampling alleviates the degeneracy of the Fisher information induced by increasing class imbalance.


\subsection{Convergence Rate for Random Sampling Estimators}
We first establish the convergence rate of the random sampling estimator $\thran$.

\begin{lemma}\label{thm: para bound for random}
    Under Assumptions \ref{ass: coor bound}-\ref{ass: par rate}, if $n \delta \gtrsim d^2M_n^4\log d$, then with probability greater than $1-\frac{C}{d}$, we have 
    \begin{equation}
        \norm{\thran - \btheta^*}_2 \lesssim M_n \sqrt{\frac{d \log d}{n\delta}}.
    \end{equation}
\end{lemma}

\begin{corollary}\label{cor: random thm for gaussian}
    Suppose $\bX \mid Y=k \sim N_d(\bmu_k, \Sigma)$ for $k=0,1$, where $\norm{\bmu_k}_2 \leq C$, $c_0 \mathbb{I} \preceq \Sigma \preceq C_0 \mathbb{I}$, and $\norm{\bmu_1 - \bmu_0}_2 \geq c$ for some constants $c, c_0, C, C_0 > 0$, so that the logistic model holds with
    \[
        \bbeta^* = \Sigma^{-1}(\bmu_1 - \bmu_0), \qquad \alpha^* = \log\frac{\delta}{1-\delta} - \frac{1}{2}\left(\bmu_1^T\Sigma^{-1}\bmu_1 - \bmu_0^T\Sigma^{-1}\bmu_0\right).
    \]
    If $n \delta \gtrsim d^2(\log n)^2\log d$, then with probability greater than $1-\frac{C}{d}$,
    \[
        \norm{\thran - \btheta^*}_2 \lesssim \sqrt{\frac{d \log d \log n}{n\delta}}.
    \]
\end{corollary}
Lemma \ref{thm: para bound for random} is established under Assumptions \ref{ass: coor bound}-\ref{ass: par rate}, which are not directly satisfied under the Gaussian model because of the boundedness requirement in Assumption \ref{ass: coor bound}. Corollary \ref{cor: random thm for gaussian} removes this condition by a truncation argument. In particular, we restrict the analysis to the event $\{\max_{R_i=1,j} |X_{ij}| \leq M_n\}$ with $M_n = C\sqrt{\log n}$, whose complement has negligible probability. Substituting this choice of $M_n$ into the bound in Lemma \ref{thm: para bound for random} yields the additional $\sqrt{\log n}$ factor in the corollary. See Appendix \ref{sec: main proof} for details.

The lemma and corollary show that, up to some logarithmic factors, the $L_2$ error of the random sampling estimator $\thran$ is $O_p(\sqrt{\frac{d}{n\delta}})$. This result provides a theoretical justification for regarding $n\delta$ as the effective sample size for this estimator. In particular, the estimation accuracy deteriorates as the minority class proportion $\delta$ decreases, regardless of the size of the unlabeled pool. This finding is consistent with existing results on logistic regression with imbalanced data. In particular, \cite{wang2020logistic} established that the MLE based on $n$ i.i.d data converges at the rate $O_p((n\delta)^{-1/2})$ when $d$ is fixed. Our results further characterize the dependence of the estimation error on the diverging dimension $d$ through a nonasymptotic error bound.

\subsection{Convergence Rate for Active Sampling Estimators}\label{subsec: active rate}
\begin{theorem}\label{thm: para bound for active}
    Under Assumptions \ref{ass: coor bound}-\ref{ass: RSC} and the event $\mathcal G$, conditional on the pilot estimator $\hat\btheta_1$, if $\min(n_2, N_2 P_S) \gtrsim \frac{d^4M_n^8 \log d}{\kappa_{\delta,b}^4}$ and $r_1 \sqrt{dM_n^2} \lesssim b$, then with probability greater than $1-\frac{C}{d}$, we have 
    \begin{equation}\label{eq_thm_act_1}
        \norm{\thact - \btheta^*}_2 \lesssim \frac{M_n}{\kappa_{\delta,b}} \sqrt{\frac{d\log d}{\min(n_2, N_2 P_S)}}.
    \end{equation}
\end{theorem}
\begin{remark}[Accuracy of the pilot estimator]\label{rmk: initial estimator}
    In Algorithm \ref{algo: active}, the initial estimator $\hat \btheta_1$ in Step 1 is obtained via random sampling on $D_1$. Thus, Lemma \ref{thm: para bound for random} applies directly and yields that the event $\mathcal G:=\{\norm{\hat\btheta_1-\btheta^{*}}_2\le r_1\}$ holds, with probability at least $1-\frac{C}{d}$ provided that $n_1\delta \gtrsim d^2M_n^4 \log d$. In addition, the condition $r_1 \sqrt{dM_n^2} \lesssim b$ guarantees that $P_S>0$ and the active set $S = \{\bX: |\hat\btheta_1^T\tilde\bX| \leq b\}$ is well-centered around the true decision boundary, which is critical for the improved convergence rate in Step 2. Interestingly, the pilot estimation error $r_1$ does not enter the final error bound~\eqref{eq_thm_act_1} explicitly. Consequently, the pilot estimator can converge at a substantially slower rate than the final active sampling estimator.
\end{remark}

\begin{remark}[Effective sample size under active sampling]
The quantity $\min(n_2, N_2 P_S)$ represents the  effective sample size in Step 2.  When $N_2/n_2> 1/P_S$, that is the active set $S$ contains more samples than the label budget $n_2$,  the  effective sample size in Step 2 reduces to $n_2$. Otherwise,  the  effective sample size becomes the expected number of samples in the active set $N_2 P_S$. Thus, the effective sample size is jointly determined by the label budget and the availability of observations near the estimated decision boundary. This interplay gives rise to a phase transition in the estimation rate, which we further characterize in Remark~\ref{rmk: regime boundary}.
\end{remark}

The convergence rate of $\thact$ in Theorem \ref{thm: para bound for active} is established conditional on the pilot estimator $\hat\btheta_1$. To derive an unconditional rate, the key is to characterize the exact order of $P_S=\PP(\bX \in S|\hat\btheta_1)$. The following corollary demonstrates the bound under the conditional Gaussian model.

\begin{corollary}\label{cor: active thm for gaussian}
    Under the model of Corollary \ref{cor: random thm for gaussian} and for any fixed bandwidth $b > 0$, if $n_1 \leq n_2$, $n_1\delta \gtrsim d^2 \log n_1 (\log n_2)^2\log d \, (\log \frac{1}{\delta})^2$ and $\min(n_2, N_2 P_b^*) \gtrsim d^4 (\log n_2)^8 \log d \, (\log \frac{1}{\delta})^{16}$, then with probability greater than $1-\frac{C}{d}$,
    \[
        \norm{\thact - \btheta^*}_2 \lesssim \Big(\log \frac{1}{\delta}\Big)^4 \log n_2 \sqrt{\frac{d\log d}{\min(n_2, N_2 P_b^*)}},
    \]
    where $P_b^* = \PP(|\btheta^{*T}\tilde\bX| \leq b)$ satisfies $P_b^* \asymp \delta^{\frac{1}{2} - \frac{b}{\Delta^2}} \exp\{-(\log \frac{1}{\delta})^2/(2\Delta^2)\}/\log \frac{1}{\delta}$ with $\Delta^2 = (\bmu_1 - \bmu_0)^T\Sigma^{-1}(\bmu_1 - \bmu_0)$.
\end{corollary}

Building on the upper bound in (\ref{eq_thm_act_1}) of Theorem \ref{thm: para bound for active}, the proof of Corollary \ref{cor: active thm for gaussian} proceeds in three steps. First, we establish the sharp order for the curvature factor $\kappa_{\delta,b} \asymp (\log(1/\delta))^{-4}$ under the Gaussian model. As noted in the discussion of Assumption \ref{ass: RSC}, one of the main challenges in the imbalanced setting is to quantify how quickly the curvature $\kappa_{\delta,b}$ may decay to 0 as $\delta\rightarrow 0$. Second, as in the proof of Corollary \ref{cor: random thm for gaussian}, the boundedness assumption is removed via truncation. In the active sampling setting, a larger truncation level $M_n = C\log n_2$ is needed because the sampling probability $c_{n,2} = \min(n_2/(N_2 P_S), 1)$ depends on $P_S$, which can be exponentially small. The choice $M_n = C\log n_2$ is necessary to ensure that the truncation error decays faster than $P_S$. Finally, to obtain the unconditional convergence rate, we show that $P_S\asymp P_b^*$ holds with high probability and characterize how $P_b^*$ depends on $\delta, b$ and model parameters. We refer to the proof in Appendix \ref{sec: Justify RSC} for details.  


\begin{remark}[Tuning parameters]\label{rmk_tuning}
Corollary \ref{cor: active thm for gaussian} allows for a range of allocations of the total budget $n=n_1+n_2$. From a theoretical perspective, choosing $n_1 \asymp n_2 \asymp n$ is preferable, as this choice leads to the weakest conditions on $n_1$ and $n_2$ in Corollary \ref{cor: active thm for gaussian}. In practice, we recommend an equal budget split, $n_1=n_2=n/2$. The sensitivity of the performance of our estimators to the budget allocation is investigated in our simulation studies. In addition, Corollary \ref{cor: active thm for gaussian} assumes that the bandwidth $b$ is a fixed constant. Theoretically, a larger fixed $b$ increases $P_b^*$ and improves the convergence rate. However, by the exact order of $P_b^*$, we have $\log P_b^*\sim -\frac{1}{2\Delta^2}(\log \frac{1}{\delta})^2+(\frac{b}{\Delta^2}-\frac{1}{2})\log \frac{1}{\delta}\sim -\frac{1}{2\Delta^2}(\log \frac{1}{\delta})^2$, which suggests that all fixed bandwidths yield the same leading logarithmic decay of $P_b^*$, with the effect of $b$ only appearing in the lower order term $\log(1/\delta)$. In practice, the choice of $b$ may affect the finite sample performance of our estimators. In our simulation studies, we provide a data-driven procedure for selecting $b$ and conduct the sensitivity analysis.
\end{remark}


\begin{remark}[Information degeneracy and scarcity of informative observations]\label{rem_act_infor}
Our results reveal that active sampling fundamentally changes how class imbalance affects estimation accuracy. Under random sampling, the minimum eigenvalue of the Fisher information matrix per labeled observation decays at the rate $\delta$. In contrast, under the Gaussian design, the minimum eigenvalue of the Fisher information matrix per actively sampled observation admits a lower bound of order $\{\log(1/\delta)\}^{-4}$. Thus, active sampling substantially alleviates the degeneracy of the Fisher information under severe class imbalance. However, this improvement comes at the cost of restricting sampling to an increasingly rare region of the covariate space. In particular, Corollary~\ref{cor: active thm for gaussian} shows that the probability mass of the oracle active set decays exponentially in $\log^2(1/\delta)$ to leading order, and hence faster than any polynomial in $\delta$. Consequently, while the information contributed by each actively sampled observation deteriorates relatively slowly, the availability of such observations diminishes rapidly as class imbalance becomes increasingly severe. The interplay between these two phenomena gives rise to the phase transition in estimation accuracy discussed below.
\end{remark}

\begin{remark}[Phase transition in estimation accuracy]\label{rmk: regime boundary}
We now compare the convergence rates of the active sampling estimator $\thact$ in Corollary \ref{cor: active thm for gaussian}  with the random sampling estimator $\thran$ in Corollary~\ref{cor: random thm for gaussian}. For simplicity, we set $n_1 \asymp n_2 \asymp n$ and $N_2 \asymp N$. The comparison is governed by the following two key quantities: $N/n$, the size of the unlabeled pool relative to the label budget; and $P_b^*$, the probability that $\bX$ belongs to the population active set, which depends on $\delta$ and model parameters. Based on the relative magnitude of these quantities, we identify three regimes.

\textbf{Regime 1} ($N/n \gtrsim 1/P_b^*$). In this case, the active set contains enough data points to use the full label budget. Thus, the effective sample size of the active sampling method is $n$ and the rate of $\thact$ becomes $O_p((\log \frac{1}{\delta})^4 \log n \sqrt{\frac{d \log d}{n}})$. This improves upon the rate of $\thran$ by a factor of order $\delta^{-1/2}$ up to logarithmic factors. The improvement can be substantial under severe class imbalance. For example, when $\delta=n^{-\gamma}$ for some $0<\gamma<1$ and $d \asymp \log n$, up to some logarithmic factors in $n$, our estimator $\thact$ attains the parametric rate $O_p(n^{-1/2})$, whereas the random sampling estimator achieves the  slower rate $O_p(n^{-(1-\gamma)/2})$.

\textbf{Regime 2} ($\delta(\log \frac{1}{\delta})^8/P_b^* \lesssim N/n \lesssim 1/P_b^*$). In this case, the active set does not contain enough data points to fully utilize the  label budget. Consequently, the effective sample size of the active sampling method reduces to $N_2 P_b^*\asymp N P_b^*$, and the rate of $\thact$ becomes $O_p((\log \frac{1}{\delta})^4 \log n \sqrt{\frac{d\log d}{N P_b^*}})$. 
Comparing the effective sample size $N P_b^*$ in active sampling and $n\delta$ in random sampling, the active sampling still outperforms random sampling, since $N P_b^* \gtrsim n\delta$ holds up to the $(\log \frac{1}{\delta})^8$ arising from $\kappa_{\delta,b}$ in this regime. However, the improvement diminishes as $N/n$ decreases. In particular, when $\delta(\log \frac{1}{\delta})^8/P_b^* \asymp N/n$ holds, the rates of the two estimators $\thact$ and $\thran$ are of the same order, up to logarithmic factors.

\textbf{Regime 3} ($N/n \lesssim \delta(\log \frac{1}{\delta})^8/P_b^*$). In this regime, the effective sample size of the active sampling procedure remains $NP_b^*$, yielding the same convergence rate as in Regime 2, $O_p((\log \frac{1}{\delta})^4 \log n \sqrt{\frac{d\log d}{N P_b^*}})$. However, the active set contains too few data points to fully exploit the potential benefits of active sampling (i.e., $N P_b^* \lesssim n\delta$ up to the $(\log \frac{1}{\delta})^8$ factor). Consequently, the resulting estimator no longer achieves a better convergence rate than the random sampling method. In this regime, random sampling is therefore preferable. This limitation motivates the budget-adaptive sampling procedure developed in Section~\ref{sec: budget-adaptive active}.
\end{remark}



\section{Budget-Adaptive Active Sampling}\label{sec: budget-adaptive active}

As discussed in Remark~\ref{rmk: regime boundary}, a potential limitation of Algorithm~\ref{algo: active} is that the effective sample size in Step~2 is restricted to $\min(n_2, N_2 P_S)$. When $N_2 P_S < n_2$, the algorithm labels all data points in the active set $S$ but uses only $N_2 P_S$ out of $n_2$ budget in expectation, leaving approximately $n_2 - N_2 P_S$ labels unused. A natural remedy is to increase the bandwidth $b$ until the active set contains sufficiently many observations to exhaust the label budget. However, such a data-dependent choice of $b$ may invalidate Assumption~\ref{ass: RSC}.

To address this limitation, we propose the following approach. The same sampling procedure is applied to the data points in the active set $S$. Provided $n_2 - N_2 P_S>0$, we allocate the remaining label budget to data points outside the active set. Specifically, we draw additional data points from $S^c$ with probability $c'_{n,2} = \frac{(n_2 - N_2 P_S)_+}{N_2(1-P_S)}$, so that the expected number of additional labels is $(n_2 - N_2 P_S)_+$. Although observations outside the active set generally contribute less information per observation due to class imbalance, their aggregate contribution can be substantial when the active set contains relatively few observations. This motivates the incorporation of these observations into the estimation procedure.

\begin{algorithm}
    \caption{$\btheta \leftarrow$ Budget-Adaptive Active Sampling Logistic Model}
    \label{algo: adaptive}
\begin{algorithmic}
    \STATE \textbf{input:} Unlabeled data pool $D = \{\bX_i\}_{i=1}^N$, label budget $n$
    \STATE \textbf{parameter:} Active set bandwidth $b$
    \STATE \textbf{Step 1:}
    \STATE \hspace*{5mm} Randomly split $D$ into 2 batches: $D_1, D_2$, each with batch size $N_1, N_2$ and label budget $n_1, n_2$ with $N_1 + N_2 = N$ and $n_1 + n_2 = n$.
    \STATE \hspace*{5mm} Draw data $\{\bX_i\}$ from $D_1$ with probability $c_{n,1} = \frac{n_1}{N_1}$. Acquire the label $Y_i$ for each sampled data.
    \STATE \hspace*{5mm} $\hat{\btheta}_1 \leftarrow \arg\min_{\btheta} L_{N_1}^{D_1}(\btheta)$.
    \STATE \textbf{Step 2:}
    \STATE \hspace*{5mm} Compute the active set: $S \leftarrow \Big\{\bX: |\hat\btheta_1^T \tilde\bX| \leq b \Big\}$.
    \STATE \hspace*{5mm} Draw data points from $D_2 \cap S$ with probability $c_{n,2} = \min\!\Big(\frac{n_2}{N_2 P_S},\, 1\Big)$. Acquire their labels to form $D_S = \{(\bX_i, Y_i) : \bX_i \in D_2 \cap S,\, \Rada_i = 1\}$.
    \STATE \hspace*{5mm} If $N_2 P_S < n_2$: draw data points from $D_2 \cap S^c$ with probability $c'_{n,2} = \frac{(n_2 - N_2 P_S)_+}{N_2(1-P_S)}$, acquire their labels, and form $D_{S^c}$. Otherwise set $D_{S^c} = \emptyset$.
    \STATE \hspace*{5mm} $\thada \leftarrow \arg\min_{\btheta} L(\btheta;\, D_S \cup D_{S^c})$.
    \RETURN $\thada$
\end{algorithmic}
\end{algorithm}
The budget-adaptive active sampling algorithm is shown in Algorithm \ref{algo: adaptive}. The sampling strategy in Step 1 is the same as in Algorithm \ref{algo: active}. In Step 2, let $\Rada_i$ be the indicator of whether the label of $\bX_i \in D_2$ is acquired. Conditional on the pilot estimator $\hat\btheta_1$, the sampling probability of $\Rada_i$ can be equivalently written as
\[
    \PP(\Rada_i = 1 \mid \bX_i, \hat\btheta_1) = c_{n,2}\ind(\bX_i \in S) + c_{n,2}'\ind(\bX_i \in S^c),
\]
where $c_{n,2} = \min\Big(\frac{n_2}{N_2 P_S},\, 1\Big)$ and $c_{n,2}' = \frac{(n_2 - N_2 P_S)_+}{N_2(1 - P_S)}$. The budget-adaptive active sampling estimator is defined as  
$$\thada= \arg\min_{\btheta} L(\btheta;\, D_S \cup D_{S^c}), 
$$ 
where
\[
    L(\btheta;\, D_S \cup D_{S^c}) = -\frac{1}{N_2}\sum_{\bX_i \in D_2}\left[Y_i\btheta^T\tilde\bX_i - \log(1+e^{\btheta^T\tilde\bX_i})\right] \Rada_i.
\]

In the following, we establish the convergence rate of $\thada$. 
\begin{proposition}\label{prop: adaptive}
    Under Assumptions~\ref{ass: coor bound}-\ref{ass: RSC} and the event $\mathcal G$, conditional on the pilot estimator $\hat\btheta_1$, if $\min(n_2, N_2 P_S + n_2 \delta) \gtrsim \frac{d^4 M_n^8 \log d}{\kappa_{\delta,b}^4}$ and $r_1 \sqrt{dM_n^2} \lesssim b$, then with probability greater than $1 - \frac{C}{d}$, we have
    \[
        \norm{\thada - \btheta^*}_2 \lesssim \frac{M_n}{\kappa_{\delta,b}} \sqrt{\frac{d\log d}{\min(n_2,\, N_2 P_S + n_2\delta)}}.
    \]
\end{proposition}

Compared with the active sampling estimator $\thact$, whose effective sample size is $\min(n_2, N_2 P_S)$, the budget-adaptive estimator $\thada$ has a larger effective sample size $\min(n_2, N_2 P_S + n_2 \delta)$. This improvement comes from combining the $N_2P_S$ effective observations contributed by sampling within the active set with the additional $(n_2-N_2P_S)\delta$ effective observations contributed by sampling outside the active set. Consequently, the effective sample size of the budget-adaptive estimator satisfies $\min\{n_2,N_2P_S+(n_2-N_2P_S)\delta\}\asymp\min\{n_2,N_2P_S+n_2\delta\}\asymp
    \max\{\min\{n_2,N_2P_S\},n_2\delta\}$,
which is of the same order as the larger of the effective sample sizes under active and random sampling.

\begin{corollary}\label{cor: adaptive-gaussian}
Under the model of Corollary \ref{cor: random thm for gaussian} and for any fixed bandwidth $b > 0$, if $n_1 \leq n_2$, $n_1\delta \gtrsim d^2 \log n_1 (\log n_2)^2\log d \, (\log \frac{1}{\delta})^2$ and $\min(n_2, N_2 P_b^* + n_2\delta) \gtrsim d^4 (\log n_2)^8 \log d \, (\log \frac{1}{\delta})^{16}$, then with probability greater than $1 - \frac{C}{d}$,
\[
  \big\| \thada - \btheta^* \big\|_2 \;\lesssim\; \Big(\log\tfrac{1}{\delta}\Big)^{4} \log n_2\, \sqrt{\frac{d \log d}{\min\big(n_2,\, N_2 P_b^* + n_2 \delta\big)}},
\]
where $P_b^*$ is defined in Corollary \ref{cor: active thm for gaussian}.
\end{corollary}

The proof is omitted, as it follows by combining the arguments in the proof of Corollary \ref{cor: active thm for gaussian} with the variance bounds established in the proof of Proposition \ref{prop: adaptive}. We now examine the convergence rates of $\thada$ across the three regimes identified in Remark \ref{rmk: regime boundary}. In Regimes 1 and 2, the rate of $\thada$ reduces to $O_p((\log \frac{1}{\delta})^4 \log n \sqrt{\frac{d \log d}{n}})$ and $O_p((\log \frac{1}{\delta})^4 \log n \sqrt{\frac{d\log d}{N P_b^*}})$, respectively, recovering the rate of the active sampling estimator $\thact$ in Corollary \ref{cor: active thm for gaussian}. In Regime 3, the rate of $\thada$ becomes $O_p((\log \frac{1}{\delta})^4 \log n \sqrt{\frac{d \log d}{n\delta}})$, as the contribution from random samples drawn outside the active set dominates. This rate matches that of the random sampling estimator up to logarithmic factors. Thus, the budget-adaptive estimator automatically interpolates between active and random sampling, retaining the statistical gains of active sampling in Regimes~1 and~2 while safeguarding against a deterioration in the convergence rate relative to random sampling in Regime~3. Importantly, this adaptation requires no prior knowledge of the underlying sampling regime.


\begin{remark}[Fisher information under budget-adaptive sampling]\label{rem_ada_infor}
The adaptivity of the proposed sampling procedure can also be understood from the perspective of Fisher information. Recall that $\mathcal{I}(\btheta^*)$ and $\mathcal{I}^{\mathrm{act}}(\btheta^*)$ denote the Fisher information matrices per labeled observation under random and active sampling, respectively. Conditional on the pilot estimator $\hat{\btheta}_1$, the Fisher information matrix per labeled observation under budget-adaptive sampling is given by
$\mathcal{I}^{\mathrm{ada}}(\btheta^*)
    =\EE[p_{\btheta^*}(\bX)\{1-p_{\btheta^*}(\bX)\}
    \tilde{\bX}\tilde{\bX}^T
    \mid\Rada=1,\hat{\btheta}_1].$
It can be shown that
\[
    \mathcal{I}^{\mathrm{ada}}(\btheta^*)
    =\omega\mathcal{I}(\btheta^*)
    +(1-\omega)\mathcal{I}^{\mathrm{act}}(\btheta^*),
    \qquad
    \omega=\frac{N_2c_{n,2}'}{n_2}
    =\frac{(n_2-N_2P_S)_+}{n_2(1-P_S)}.
\]
Thus, the Fisher information matrix under budget-adaptive sampling
is a convex combination of those under random and active sampling,
with the mixing weight automatically determined by the availability
of observations in the active set relative to the label budget.
When $N_2P_S\geq n_2$, we have $\omega=0$, recovering the Fisher
information under active sampling. As $N_2P_S$ decreases relative
to $n_2$, an increasing weight is assigned to the Fisher information
under random sampling, with $\omega\rightarrow 1$ as
$N_2P_S/n_2\rightarrow 0$. Interestingly, even when $\omega\rightarrow 1$, the contribution
from active sampling can still be substantial. Indeed, by the
concavity of the minimum eigenvalue, $\lambda_{\min}(\mathcal{I}^{\mathrm{ada}}(\btheta^*))
    \gtrsim \omega\delta+(1-\omega)\kappa_{\delta,b}$. Since $\delta\ll \kappa_{\delta,b}$, an interesting phenomenon arises when $\frac{\delta}{\kappa_{\delta,b}}\ll 1-\omega\ll 1$. In this regime, although the weight assigned to active sampling
vanishes asymptotically, we have
\[
    \frac{\lambda_{\min}(\mathcal{I}^{\mathrm{ada}}(\btheta^*))}
    {\lambda_{\min}(\mathcal{I}(\btheta^*))}
    \gtrsim \frac{(1-\omega)\kappa_{\delta,b}}{\delta}
    \rightarrow\infty.
\]
Thus, even a vanishing fraction of the label budget devoted to
active sampling can yield a diverging gain in the minimum
eigenvalue of the Fisher information matrix relative to random
sampling.

\end{remark}

\section{Minimax Lower Bound}\label{sec: lower-bound}

In this section, we establish a minimax lower bound for estimating
$\btheta^*$ over a broad class of sampling schemes, which shows that the budget-adaptive active sampling estimator in Section \ref{sec: budget-adaptive active} is minimax rate optimal up to logarithmic factors in all three regimes identified in
Section \ref{subsec: active rate}.


For $\btheta = (\alpha, \bbeta^T)^T \in \RR^{d+1}$, let $P_{\btheta}$ denote a joint distribution of $(\bX, Y)$ under which $Y$ given $\bX$ follows the logistic model with parameter $\btheta$, and let $\bmu_k(\btheta)$ and $\Sigma_k(\btheta)$ denote the mean and the covariance matrix of $\bX$ given $Y = k$ under $P_{\btheta}$ for $k = 0, 1$. We define the class of distributions
\begin{equation}\label{eq: dist-class}
\begin{aligned}
\mathcal P := \bigg\{ P_{\btheta} :\;
  &\text{(i)}\;\; \|\bmu_1(\btheta)\|_2 \le C, \;\; c_0 \mathbb{I} \preceq \Sigma_1(\btheta) \preceq C_0 \mathbb{I}, \\
  &\phantom{\text{(i)}\;\;} \text{and } \EE_{\btheta}\big[(\bv^T\tilde\bX)^4 \mid Y = 1\big] \le C \text{ for any unit vector } \bv \in \RR^{d+1}; \\
  &\text{(ii)}\;\; \log\frac{1}{\delta}-C' \le -\alpha \le \log\frac{1}{\delta}+C' \;\text{ and }\; \|\bbeta\|_2 \le C; \\
  &\text{(iii)}\; \text{the density of } \bbeta^T\bX \text{ is continuous and positive on } [-\alpha - h_0,\, -\alpha + h_0] \bigg\}
\end{aligned}
\end{equation}
where $C$, $C_0$ and $C'$ are sufficiently large constants and $c_0$ and $h_0$ are sufficiently small constants. Conditions (i), (ii) and (iii) correspond to Assumptions \ref{ass: moments}, \ref{ass: par rate} and \ref{ass: boundary density}, respectively. Therefore, $\mathcal P$ is the class of all distributions satisfying the logistic model and Assumptions \ref{ass: moments}-\ref{ass: boundary density}.

We consider the following observed data mechanism. Let $\{\bX_i\}_{i=1}^{N}$ be i.i.d.\ copies of $\bX$, all of which are observed before the sampling starts. The labels are then acquired sequentially. Recall that $R_i \in \{0,1\}$ indicates whether the label of the $i$th data point is acquired. For the $i$th data point, we observe $O_i = (\bX_i, R_i, Y_i^{\ind\{R_i = 1\}})$, where the superscript means that $Y_i$ is observed if and only if $R_i = 1$. Let $\bar{H}_{i-1} = \{(R_k, Y_k^{\ind\{R_k = 1\}})\}_{k=1}^{i-1}$ denote the sampling indicators and the acquired labels for the first $i-1$ data points, representing the label information available before the $i$th sampling decision, and set $\bar{H}_0 = \emptyset$. In terms of the sampling procedure, we allow $R_i$ to depend on all covariates $\bX_1, \dots, \bX_N$ as well as the sampling history $\bar{H}_{i-1}$. Denote $Q_i := \PP(R_i = 1 \mid \bX_1, \dots, \bX_N, \bar{H}_{i-1})$ and $Q = (Q_1, \dots, Q_N)$. This framework accommodates a considerably broader range of sampling strategies than the two-stage procedures in Algorithms~\ref{algo: active} and~\ref{algo: adaptive}. In particular, it allows the sampling probabilities to be updated sequentially as additional labels become available, thereby accommodating multiple rounds of adaptive sampling.

Given a label budget $n$, a pool size $N$, and two parameters $\rho^+_{\delta} \ge 1$ and $\bar P \in [0, 1]$, we define the class of sampling schemes
\begin{equation}\label{eq: sampling class}
\begin{aligned}
\mathcal Q_n(\btheta^*, \rho^+_{\delta}, \bar P) := \bigg\{ (Q_1, \dots, Q_N) :\;
  &\text{(a)}\;\; Y_i \perp_{(\btheta^*\!,\, Q)} \bar{H}_{i-1} \mid \bX_1, \dots, \bX_N \;\; \forall\, 1 \le i \le N; \\
  &\text{(b)}\;\; R_i \perp_{(\btheta^*\!,\, Q)} Y_i \mid \bX_1, \dots, \bX_N, \bar{H}_{i-1} \;\; \forall\, 1 \le i \le N; \\
  &\text{(c)}\;\; \sum_{i=1}^{N} \EE_{\btheta^*}[Q_i] \le n; \\
  &\text{(d)}\;\; \lambda_{\max}\Big( \sum_{i=1}^{N} \EE_{\btheta^*}[ Q_i p_{\btheta^*}(\bX_i) \bX_i \bX_i^T ] \Big) \le C \{ n \wedge (N \bar P + n\delta) \} \rho^+_{\delta} \bigg\},
\end{aligned}
\end{equation}
where $C > 0$ is some constant. Conditions (a) and (b) formalize the data generating process for $R_i$. More precisely, (a) requires that the sampling decisions made before the $i$th data point do not use the label $Y_i$, conditional on all the covariates. Condition (b) further requires that the decision to acquire the $i$th label does not depend on $Y_i$, conditional on the covariates and the sampling history. Condition (c) is our label budget constraint, since it is equivalent to $\sum_{i=1}^{N} \EE_{\btheta^*\!,\, Q} R_i \le n$, where $\EE_{\btheta^*,Q}$ denotes expectation under the joint distribution induced by $P_{\btheta^*}$ and the sampling scheme $Q$.

Condition (d) controls the maximum amount of statistical information that any sampling scheme in the class can collect.  To see this, note that the Fisher information under a sampling scheme $Q$ is given by $\mathcal I_Q(\bbeta^*)
    =\sum_{i=1}^N\EE_{\btheta^*}[
    Q_i p_{\btheta^*}(\bX_i)
    \{1-p_{\btheta^*}(\bX_i)\}\bX_i\bX_i^T]$. Condition~(d) implies that
$\lambda_{\max}(\mathcal I_Q(\bbeta^*)) \leq C\{n\wedge(N\bar P+n\delta)\}\rho_\delta^+$. In this sense, condition~(d) serves as a counterpart to Assumption~\ref{ass: RSC} in the lower bound analysis. While Assumption~\ref{ass: RSC} ensures sufficient curvature of the population negative log-likelihood by imposing a lower bound on the minimum eigenvalue of the Fisher information matrix, condition~(d) limits the information available to any sampling scheme in the class by imposing an upper bound on the maximum eigenvalue. The quantity $n\wedge(N\bar P+n\delta)$ plays the role of an effective sample size, reflecting the joint constraints imposed by the label budget, the size of the unlabeled pool, and the degree of class imbalance. The parameter $\rho^+_{\delta}$ accommodates distribution-specific factors and typically grows only polynomially in $\log(1/\delta)$. Further discussions of this condition are deferred to Appendix \ref{sec: verify-class}.


In Remarks \ref{rmk: bounded-prob example} and \ref{rmk: region-based example} below, we present two representative classes of sampling schemes in $\mathcal Q_n(\btheta^*, \rho^+_{\delta}, \bar P)$. The first is sampling with uniformly bounded probabilities, which includes random sampling. The second covers region-based sampling schemes that may exhaustively acquire labels within some data-driven slabs and in particular includes the sampling schemes in Algorithms \ref{algo: active} and \ref{algo: adaptive}.

\begin{remark}[Bounded-probability sampling example]\label{rmk: bounded-prob example} Consider an arbitrary sampling scheme $Q$ satisfying conditions (a)--(c) in \eqref{eq: sampling class} together with the bounded-probability condition
\begin{equation}\label{eq: bounded-prob}
  \max_{1\le i\le N} Q_i \le \frac{C_1 n}{N}
\end{equation}
for some constant $C_1 > 0$. Then, for any unit vector $\bv \in \RR^{d}$, by the Bayes formula \eqref{eq: bayes density},
$p_{\btheta^*}(\bx) f(\bx) = \delta f_1(\bx)$, so that condition \eqref{eq: bounded-prob} and (\ref{eq: dist-class}) yield
\[
  \sum_{i=1}^{N} \EE_{\btheta^*}\big[ Q_i\, p_{\btheta^*}(\bX_i) (\bv^T \bX_i)^2 \big] \le \frac{C_1 n}{N} \cdot N\delta\, \EE_1\big[(\bv^T \bX)^2\big] \lesssim n\delta.
\]
Hence (d) holds with $\rho^+_{\delta} = O(1)$ and $\bar P = 0$, and thus $Q \in \mathcal Q_n(\btheta, \rho^+_{\delta}, \bar P)$ for any $\bar P \in [0, 1]$ and for any $P_{\btheta}\in\mathcal P$. A special case is random sampling with $Q_i \equiv n/N$. Intuitively, a scheme that never oversamples any data point by more than a constant factor relative to random sampling cannot concentrate its budget on any particular region, and in particular not on the region where the rare class concentrates. Unlike the existing subsampling literature, we do not impose any lower bound on $Q_i$, so $Q_i = 0$ is allowed.
\end{remark}

\begin{remark}[Region-based sampling example]\label{rmk: region-based example}
Let $K \ge 1$ be a fixed integer. For each $i$, let $\bar O_{i-1} = \{O_1, \dots, O_{i-1}\}$ denote the observed data of the first $i-1$ data points. Let $\bw_i = \bw_i(\bar O_{i-1}) \in \RR^{d+1}$ be a direction and $-\infty = c_{i,0} \le c_{i,1} \le \cdots \le c_{i,K} = +\infty$ be thresholds, both determined by $\bar O_{i-1}$, which partition $\RR^{d}$ into $K$ parallel slabs
\begin{equation}\label{eq: regions}
  S_i^{(k)} := \big\{ \bx \in \RR^{d} :\,
    c_{i,k-1} < \bw_i^T \tilde\bx \le c_{i,k} \big\},
  \qquad k = 1, \dots, K.
\end{equation}
Consider the sampling scheme
\begin{equation}\label{eq: region-sampling}
  Q_i = \sum_{k=1}^{K} g_i^{(k)}\,
    \ind\big\{ \bX_i \in S_i^{(k)} \big\},
\end{equation}
where $g_i^{(k)} = g_i^{(k)}(\bar O_{i-1}) \in [0,1]$ is determined by $\bar O_{i-1}$ and the budget constraint (c) holds. Suppose that there exist a partition $\{1, \dots, K\} = \mathcal{A}_1 \cup \mathcal{A}_2$ and events $\mathcal{G}_i \in \sigma(\bar O_{i-1})$ with $\sum_{i=1}^{N} \PP(\mathcal{G}_i^c) \le C_2\, n$, such that for some constant
$C_2 > 0$,
\begin{itemize}
  \item[(A1)] on the event $\mathcal{G}_i$, $\displaystyle\sum_{k \in \mathcal{A}_1} \PP_{\btheta^*}\big( \bX_i \in S_i^{(k)} \,\big|\, \bar O_{i-1} \big) \le C_2\, \bar P$ for all $1 \le i \le N$;
  \item[(A2)] $g_i^{(k)} \le C_2\, n / N$ for all $1 \le i \le N$ and all $k \in \mathcal{A}_2$;
  \item[(A3)] on the event $\mathcal{G}_i$, $\displaystyle\max_{k \in \mathcal{A}_1}\, \lambda_{\max}\Big( \EE\big[ \bX \bX^T \,\big|\, \bX \in S_i^{(k)}, \bar O_{i-1} \big] \Big) \le \rho^+_{\delta}$ for all $1 \le i \le N$.
\end{itemize}
We refer to the slabs indexed by $\mathcal{A}_1$ as the \emph{active regions} and those indexed by $\mathcal{A}_2$ as the \emph{inactive regions}. Condition (A1) requires that, on the good events $\mathcal{G}_i$, the total mass of the active regions is at most of order $\bar P$. Within the active regions, the scheme may label the data aggressively. Condition (A2) ensures that, on the inactive regions, the sampling probability exceeds that of random sampling by at most a constant factor, so that the weighted information collected there is of order $n\,\EE[p_{\btheta^*}(\bX)] = n\delta$, matching the term $n\delta$ in (\ref{eq: sampling class}). Condition~(A3) controls the maximum conditional second moment of the covariates within the active regions, thereby limiting the amount of information contributed by each observation in these regions. The events $\mathcal{G}_i$ are high-probability events on which the data-driven regions are on target. Together, conditions~(A1)--(A3) allow the sampling scheme to concentrate its label budget on potentially informative regions while controlling the aggregate information available under the sampling scheme. Importantly, the active regions can be constructed adaptively using previously acquired labels and need not be centered around the estimated Bayes decision boundary. Indeed, conditions (A1) and (A3) characterize the role of two parameters $\bar P$ and $\rho^+_{\delta}$ in (\ref{eq: sampling class}). In Appendix~\ref{sec: verify-class}, we show that under conditions (A1)-(A3), this sampling scheme belongs to $\mathcal Q_n(\btheta^*, \rho^+_{\delta}, \bar P)$ (Proposition \ref{prop: ex2 belongs to sampling class}). 

The sampling scheme of Algorithm \ref{algo: adaptive} is a special case of \eqref{eq: regions}--\eqref{eq: region-sampling} with $K = 3$: for $\bX_i \in \mathcal{D}_2$, take $\bw_i = \hat\btheta_1$, $c_{i,1} = -b$ and $c_{i,2} = b$, so that the middle slab $S_i^{(2)}$ is the active set $S$, with $\mathcal{A}_1 = \{2\}$, $g_i^{(2)} = c_{n,2}$, and $\mathcal{A}_2 = \{1, 3\}$, $g_i^{(1)} = g_i^{(3)} = c'_{n,2} \le 2n_2/N_2$. In Appendix~\ref{sec: verify-class}, we show that under the conditional Gaussian model, the sampling schemes of Algorithms \ref{algo: active} and \ref{algo: adaptive} with bandwidth $b$ satisfy (A1)--(A3) with $\bar P \asymp P_b^*$ and $\rho^+_{\delta} \asymp (\log\frac{1}{\delta})^2$ (Proposition \ref{prop: algo in local class}), and therefore belong to $\mathcal Q_n(\btheta^*, \rho^+_{\delta}, \bar P)$. 
\end{remark}

The convergence rate of the budget-adaptive estimator $\thada$ established in Corollary~\ref{cor: adaptive-gaussian} exhibits a distinctive dependence on the underlying distribution through the probability mass of the oracle active set $P_b^*$. In particular, under the conditional Gaussian model, the leading term in the logarithmic decay of $P_b^*$ depends on the Mahalanobis distance
$\Delta^2=(\bmu_1-\bmu_0)^T\Sigma^{-1}(\bmu_1-\bmu_0)$
between the two classes. Consequently, even for the same label budget $n$, pool size $N$, and minority class proportion $\delta$, different underlying distributions may give rise to substantially different convergence rates. A global minimax lower bound over the entire distribution class $\mathcal P$ may therefore fail to capture this distribution-specific behavior. Motivated by this observation, we develop a local minimax framework that characterizes the fundamental limits of estimation in a neighborhood of a given conditional Gaussian model.

Specifically, let $P_{\btheta_0}$ be a reference distribution satisfying the Gaussian conditions in Corollary~\ref{cor: random thm for gaussian}, where $\btheta_0$ denotes the corresponding logistic regression parameter. Let $f$ denote the marginal density of $\bX$ under $P_{\btheta_0}$. For any $r>0$, define the local distribution class
\[
    \mathcal P(\btheta_0,r)
    :=\left\{
    P_{\btheta}\in\mathcal P:
    \bX\text{ has marginal density }f
    \text{ under }P_{\btheta},\;
    \norm{\btheta-\btheta_0}_2\leq r
    \right\},
\]
where $\mathcal P$ is defined in \eqref{eq: dist-class}. A key feature of this construction is that all distributions in the local neighborhood share the same marginal distribution of $\bX$ and differ only in the conditional distribution of $Y$ given $\bX$. Consequently, the unlabeled observations alone cannot distinguish between competing hypotheses, regardless of the pool size $N$. The statistical benefit of a larger unlabeled pool thus arises exclusively from the increased flexibility in selecting informative observations for labeling.

Since the class of sampling schemes in \eqref{eq: sampling class} depends on the underlying distribution, we further define
\[
    \mathcal Q_n(\mathcal P(\btheta_0,r),\rho_\delta^+,\bar P)
    :=
    \bigcap_{\btheta^*:P_{\btheta^*}\in\mathcal P(\btheta_0,r)}
    \mathcal Q_n(\btheta^*,\rho_\delta^+,\bar P).
\]
This class consists of sampling schemes that satisfy the requirements in \eqref{eq: sampling class} uniformly over the local neighborhood $\mathcal P(\btheta_0,r)$. We are now ready to establish the following local minimax lower bound.


\begin{theorem}[Minimax lower bound]\label{thm: lower-bound}
Suppose $n \wedge (N\bar P + n \delta) \gtrsim \frac{d \log N}{\rho^+_\delta}$ and $r \gtrsim \sqrt{\frac{d}{\rho^+_{\delta}\, \{ n \wedge ( N \bar P + n\delta ) \}}}$. Then there exist constants $c, c' > 0$ such that,
\[
  \inf_{Q \in \mathcal Q_n(\mathcal P(\btheta_0, r),\, \rho^+_{\delta},\, \bar P)}\; \inf_{\hat\btheta}\; \sup_{P_{\btheta^*} \in \mathcal P(\btheta_0, r)}\; \PP_{\btheta^*\!,\, Q}\left[ \big\| \hat\btheta - \btheta^* \big\|_2 \;\ge\; c\, \sqrt{\frac{d}{\rho^+_{\delta}\, \big\{ n \wedge ( N \bar P + n\delta ) \big\}}} \right] \;\ge\; c',
\]
where the infimum $\inf_{\hat\btheta}$ is over all estimators measurable with respect to the observed data $\{O_i\}_{i=1}^N$.
\end{theorem}

Theorem~\ref{thm: lower-bound} establishes a local minimax lower bound, as the supremum is taken over a neighborhood $\mathcal P(\btheta_0,r)$ of the reference distribution $P_{\btheta_0}$. The radius $r$ is only required to be at least of the same order as the lower bound itself, which vanishes under the stated sample size condition. Thus, the lower bound continues to hold over a shrinking neighborhood of the reference distribution.

We now compare the lower bound with the convergence rate of the budget-adaptive estimator $\thada$ in Algorithm \ref{algo: adaptive} over the local class $\mathcal P(\btheta_0, r)$. Let $b_0 > 0$ be a fixed constant and let $P_{b_0}^* = \PP(|\btheta_0^T\tilde\bX| \leq b_0)$. We consider the sampling class $\mathcal Q_n(\mathcal P(\btheta_0, r),\, \rho^+_{\delta},\, \bar P)$ with $\rho^+_{\delta}\asymp (\log\frac{1}{\delta})^2$ and $\bar P\asymp P_{b_0}^*$, and we choose the radius $r$ such that \[ \sqrt{\frac{d}{(\log\frac{1}{\delta})^2\, \big\{ n \wedge (N P_{b_0}^* + n\delta) \big\}}} \;\lesssim\; r \;\lesssim\; \min\bigg\{ \Big(\log\frac{1}{\delta}\Big)^{-2},\; \frac{1}{\sqrt{d}\, \log n} \bigg\}, \] which is feasible under the sample size condition of Corollary \ref{cor: adaptive-gaussian}. The constant $b_0$ is a parameter indexing the sampling class. It determines the mass $\bar P$ of the region in which a sampling scheme may label the data aggressively, and hence the effective sample size $n \wedge (N\bar P + n\delta)$ of the class. 

Theorem \ref{thm: lower-bound} implies that, for any sampling scheme $Q$ in this class and for any estimator $\hat\btheta$,  
\[
  \sup_{P_{\btheta^*} \in \mathcal P(\btheta_0, r)}\;
  \PP_{\btheta^*\!,\, Q}\left[
    \big\| \hat\btheta - \btheta^* \big\|_2
    \;\ge\; \frac{c}{\log\frac1\delta}
    \sqrt{\frac{d}{n \wedge (N P_{b_0}^* + n\delta)}}
  \right] \;\ge\; c'.
\]
On the other hand, consider Algorithm \ref{algo: adaptive} with bandwidth $b = b_0$. Under the conditions of Proposition \ref{prop: algo in local class}, its sampling probabilities satisfy $Q\in \mathcal Q_n(\mathcal P(\btheta_0, r),\, (\log\frac{1}{\delta})^2,\, P_{b_0}^*)$. Moreover, since all distributions in the local neighborhood share the same marginal distribution of $\bX$ and differ only through a sufficiently small perturbation of the logistic regression parameter, the upper bound in Corollary~\ref{cor: adaptive-gaussian} extends uniformly over $\mathcal P(\btheta_0,r)$; see Remark~\ref{rmk: local upper bound} in Appendix~\ref{sec: verify-class}. Specifically, taking $n_2\asymp n$ and $N_2\asymp N$, we have
\[
    \sup_{P_{\btheta^*}\in\mathcal P(\btheta_0,r)}
    \PP_{\btheta^*,Q}\left(
    \norm{\thada-\btheta^*}_2
    \geq
    C'\left(\log\frac{1}{\delta}\right)^4
    \log n\sqrt{\frac{d\log d}{n\wedge (N P_{b_0}^* + n \delta)}}
    \right)\leq\frac{C}{d},
\]
where $C$ and $C'$ are positive constants independent of $\btheta^*$. These results reveal that the effective sample size $n\wedge (N P_{b_0}^* + n \delta)$ governs both the minimax lower bound and the convergence rate of $\thada$. Consequently, the upper and lower bounds match in their dependence on $d$, $n$, $N$ and $\delta$ up to logarithmic factors, so that $\thada$ with bandwidth $b = b_0$ is minimax rate optimal over this sampling class in all three regimes identified in Section \ref{subsec: active rate}.

An important implication of this result is that the proposed
two-stage sampling procedure achieves the minimax rate even
when compared against a substantially broader class of sequential
sampling schemes that allow each sampling decision to depend on
the entire covariate pool and all previously acquired labels.
Thus, within the prescribed sampling class, allowing additional
rounds of adaptive sampling cannot improve the convergence rate
beyond logarithmic factors.

We finally discuss the gap between the upper and lower bounds in terms of $\delta$. This gap is polynomial in $\log(1/\delta)$ and arises from the different eigenvalue quantities governing the two bounds. Specifically, the upper bound is governed by the curvature parameter $\kappa_{\delta,b}$, which depends on $\lambda_{\min}(\EE_k[\tilde\bX \tilde\bX^\top \mid \bX \in S])$, whereas the lower bound is governed by the information cap $\rho^+_{\delta}$, which depends on $\lambda_{\max}(\EE_k[\bX \bX^\top \mid \bX \in S])$. Under increasing class imbalance, these two eigenvalues need not be of the same order. For example, under the Gaussian model, $\kappa_{\delta,b}\asymp\{\log(1/\delta)\}^{-4}$ and $\rho_\delta^+\asymp\{\log(1/\delta)\}^2$. 
However, the condition in Corollary \ref{cor: adaptive-gaussian} implies that $\delta\gtrsim n^{-1}$, and therefore $\log (1/\delta)\lesssim \log n$. Consequently, the gap between the upper and lower bounds can be written as the logarithmic factors of $d$ and $n$.


\section{Active Inference and Asymptotic Normality}\label{sec: inference}
In Sections \ref{sec: upper bound}--\ref{sec: lower-bound}, we establish the convergence rates of $\thact$ and $\thada$ and the minimax optimality of $\thada$. In this section, we show the asymptotic normality of both estimators, therefore enabling inference for linear functionals of $\btheta^{*}$. Throughout this section, we carry out the analysis conditionally on the pilot estimator $\hat\btheta_1$. Since the data batches $D_1$ and $D_2$ are disjoint, once $\hat\btheta_1$ is fixed, the active set
$S = S(\hat\btheta_1):= \{\bx:|\hat\btheta_1^T\tilde\bx|\le b\}$ is deterministic with respect to the second-stage samples. Consequently, the summands in the second-stage likelihood function are conditionally independent under the sampling rules in Algorithms \ref{algo: active} and \ref{algo: adaptive}. We first establish the asymptotic normality of $\thact$ conditional on $\hat\btheta_1$. The corresponding unconditional result then follows from the uniformity of the conditional asymptotic normality over the event $\mathcal G$ and the fact that $\PP(\mathcal G)\to1$, where $\mathcal G:=\{\norm{\hat\btheta_1-\btheta^{*}}_2\le r_1\}$ with $r_1:=C M_n\sqrt{\frac{d\log d}{n_1\delta}}$. 

\begin{theorem}[Asymptotic normality of $\thact$ in Algorithm \ref{algo: active}]\label{thm: CLT of Algo 1}
Under Assumptions \ref{ass: coor bound}--\ref{ass: RSC}, if $n_1\delta \gtrsim d^2 M_n^4 \log d$, $r_1 \sqrt{dM_n^2} \lesssim b$ and \begin{equation}\label{eq: sample size CLT} \sup_{\hat\btheta_1 \in \mathcal{G}} \frac{d^5 M_n^{10}(\log d)^2}{\kappa_{\delta,b}^5 \min(n_2, N_2 P_S)} = o(1), \end{equation}then for any nonzero vector $\ba \in\RR^{d+1}$, we have
\begin{equation}\label{eq: CLT algo 1}
\sqrt{\min(n_2,N_2P_S)}\;\frac{\ba^T(\thact-\btheta^{*})}{\sqrt{\,\ba^T (H_S^{*\prime})^{-1}\ba\,}} \ \xrightarrow{\ d\ }\ N(0,1),
\end{equation}
where $H_S^{*\prime} =\mathcal I^{\textrm{act}}(\btheta^*)= \EE[w_{\btheta^*}(\bX)\tilde \bX\tilde \bX^T \mid \bX \in S, \hat\btheta_1]$ is the conditional Fisher information matrix per actively sampled observation and $w_{\btheta^*}(\bX) = p_{\btheta^*}(\bX) (1- p_{\btheta^*}(\bX))$.
\end{theorem}

The limiting variance is well defined because $\lambda_{\min}(H_S^{*\prime})\ge\kappa_{\delta,b}>0$ under Assumption~\ref{ass: RSC}. The sample size condition (\ref{eq: sample size CLT}) is stronger than the one in Theorem \ref{thm: para bound for active}, reflecting the additional sample size needed to establish asymptotic normality.

The asymptotic normality established in Theorem~\ref{thm: CLT of Algo 1} involves the unknown conditional Fisher information matrix $H_S^{*\prime}$ and the effective sample size $\min(n_2,N_2P_S)$, both of which depend on the underlying covariate distribution. In the following corollary, we show that the unknown Fisher information matrix can be estimated by the observed Hessian matrix, which leads to valid statistical inference results.

\begin{corollary}\label{cor: CLT algo 1}
Under the same conditions as Theorem \ref{thm: CLT of Algo 1}, for any nonzero vector $\ba \in\RR^{d+1}$, 
\begin{equation}\label{eq_CLT_cor_1}
\frac{\ba^T(\thact-\btheta^{*})}{\sqrt{\,\frac{1}{N_2}\,\ba^T\Hact^{-1}\ba\,}} \ \xrightarrow{\ d\ }\ N(0,1),
\end{equation}
where $\Hact:=\nabla^{2}L^{D_2}_{N_2}(\thact) = \frac{1}{N_2} \sum_{i=1}^{N_2} w_{\thact}(\bX_i)\tilde \bX_i \tilde \bX_i^T \Ract_i$ is the observed Hessian. Consequently, an asymptotic $(1-\alpha)$ level confidence interval for $\ba^T\btheta^{*}$ is $\ba^T\thact \pm z_{1-\alpha/2}\sqrt{N_2^{-1}\ba^T\Hact^{-1}\ba}$.
\end{corollary}

Interestingly, the normalization in \eqref{eq_CLT_cor_1} does not explicitly involve the effective sample size. To see this, observe that
$\EE[
    \nabla^2L_{N_2}^{D_2}(\btheta^*)
    \mid\hat{\btheta}_1]
    =\frac{\min(n_2,N_2P_S)}{N_2}H_S^{*\prime}.$
Thus, the observed Hessian automatically accounts for both the effective sampling rate and the conditional Fisher information per labeled observation. An appealing feature of Corollary~\ref{cor: CLT algo 1} is that, although the convergence rate of the active sampling estimator
exhibits a phase transition depending on the relative magnitudes
of $n$, $N$, and $\delta$, the same studentized statistic remains
asymptotically pivotal across the different sampling regimes.



We next establish the asymptotic normality of the budget-adaptive estimator $\thada$ in Algorithm~\ref{algo: adaptive}.

\begin{theorem}[Asymptotic normality of $\thada$ in Algorithm \ref{algo: adaptive}]\label{thm: CLT of Algo 2}
Let $\neff = \min(n_2, N_2 P_S + n_2 \delta)$. Under Assumptions \ref{ass: coor bound}--\ref{ass: RSC}, if $n_1\delta \gtrsim d^2 M_n^4 \log d$, $r_1 \sqrt{dM_n^2} \lesssim b$ and \[ \sup_{\hat\btheta_1 \in \mathcal{G}} \frac{d^5 M_n^{10}(\log d)^2}{\kappa_{\delta,b}^5\, \neff} = o(1), \]then for any nonzero vector $\ba \in\RR^{d+1}$, we have
\begin{equation}\label{eq: CLT algo 2}
\sqrt{\neff}\;\frac{\ba^T(\thada-\btheta^{*})}{\sqrt{\,\ba^T H_{\textrm{eff}}^{-1} \ba\,}} \ \xrightarrow{\ d\ }\ N(0,1),
\end{equation}
where $H_{\textrm{eff}} = \frac{N_2}{\neff}\EE[w_{\btheta^*}(\bX) \tilde \bX \tilde \bX^T \left(c_{n,2} \ind (\bX \in S) + c_{n,2}' \ind(\bX \in S^c)\right) \mid \hat \btheta_1]$ is the normalized population Hessian, and the sampling probability $c_{n,2},c'_{n,2}$ are defined in Algorithm \ref{algo: adaptive}. 
\end{theorem}

Recall that the Fisher information matrix per labeled observation
$\mathcal I^{\mathrm{ada}}(\btheta^*)$ is introduced in
Remark \ref{rem_ada_infor}. By construction, $\neff H_{\mathrm{eff}}
    =n_2\mathcal I^{\mathrm{ada}}(\btheta^*).$ This identity provides two equivalent representations of the total Fisher information under budget-adaptive sampling. On the right hand side, the total Fisher information is expressed as the product of the Fisher information per labeled observation $\mathcal I^{\mathrm{ada}}(\btheta^*)$ and  the expected number of acquired labels $n_2$. However, the information contributed by each labeled observation varies across sampling regimes. The representation on the left hand side accounts for this variation through the effective sample size $\neff$, allowing $H_{\mathrm{eff}}$ to be interpreted as the Fisher information matrix per effective observation. The proof of this theorem follows similar arguments to those of Theorem~\ref{thm: CLT of Algo 1} and is omitted.



\begin{corollary}\label{cor: CLT algo 2}
Under the same conditions as Theorem \ref{thm: CLT of Algo 2}, for any nonzero vector $\ba \in\RR^{d+1}$, 
\[
\frac{\ba^T(\thada-\btheta^{*})}{\sqrt{\,\frac{1}{N_2}\,\ba^T\Hada^{-1}\ba\,}} \ \xrightarrow{\ d\ }\ N(0,1),
\]
where  $\Hada:=\nabla^{2}L^{D_2}_{N_2}(\thada) = \frac{1}{N_2} \sum_{i=1}^{N_2} w_{\thada}(\bX_i)\tilde \bX_i \tilde \bX_i^T \Rada_i$ is the observed Hessian. Consequently, an asymptotic $(1-\alpha)$ level confidence interval for $\ba^T\btheta^{*}$ is $\ba^T\thada \pm z_{1-\alpha/2}\sqrt{N_2^{-1}\ba^T\Hada^{-1}\ba}$.
\end{corollary}
The proof of Corollary \ref{cor: CLT algo 2} is similar to that of Corollary \ref{cor: CLT algo 1} and is omitted. 

\begin{remark}[Comparison of asymptotic variances]
The confidence intervals in Corollaries~\ref{cor: CLT algo 1} and~\ref{cor: CLT algo 2} share the same functional form, as both are constructed using the observed Hessian of the second-stage negative log-likelihood. Their widths, however, may differ substantially because $\Hact$ and $\Hada$ are generally computed from different sets of labeled observations. Specifically, for any unit vector $\ba\in\RR^{d+1}$, conditional on $\hat{\btheta}_1$, we have $\frac{1}{N_2}\ba^T\Hact^{-1}\ba=O_p(\frac{1}{\min\{n_2,N_2P_S\}})$ and $\frac{1}{N_2}\ba^T\Hada^{-1}\ba
    =O_p(\frac{1}{\neff})$, up to logarithmic factors. Thus, the widths of the two confidence intervals are governed by their respective effective sample sizes.

A closer examination of the asymptotic variances reveals a stronger efficiency ordering between the two estimators. Specifically, conditional on the same pilot estimator $\hat{\btheta}_1$, we have
\[
\begin{aligned}
    \neff H_{\mathrm{eff}}=\min\{n_2,N_2P_S\}H_S^{*\prime}+N_2c_{n,2}'\EE\left[
    w_{\btheta^*}(\bX)\tilde{\bX}\tilde{\bX}^T
    \ind(\bX\in S^c)\mid\hat{\btheta}_1
    \right]\succeq\min\{n_2,N_2P_S\}H_S^{*\prime}.
\end{aligned}
\]
Consequently, for any $\ba\in\RR^{d+1}$, we have $\frac{\ba^TH_{\mathrm{eff}}^{-1}\ba}{\neff}
    \leq
    \frac{\ba^T(H_S^{*\prime})^{-1}\ba}
    {\min\{n_2,N_2P_S\}}.$ Thus, the budget-adaptive estimator is asymptotically at least as efficient as the active sampling estimator for every linear functional of $\btheta^*$. Equality holds when $N_2P_S\geq n_2$, in which case the two sampling procedures coincide. When $N_2P_S<n_2$, the additional observations acquired outside the active set contribute further information, potentially leading to much narrower confidence intervals.
\end{remark}



\section{Simulation Studies}\label{sec: simulation}
\label{sec:simulation}

We assess the finite-sample behavior of Algorithms~\ref{algo: active} and~\ref{algo: adaptive} in terms of their estimation errors, the sensitivity of Algorithm~\ref{algo: adaptive} to the pilot budget fraction and active-set bandwidth, and the empirical coverage of the confidence intervals given in Corollaries~\ref{cor: CLT algo 1} and~\ref{cor: CLT algo 2}. We further propose and evaluate a sample-splitting procedure for data-driven bandwidth selection in Algorithm~\ref{algo: cv bandwidth}.

\subsection{Design}
\label{sec:sim-design}

We use a Gaussian LDA construction, under which the logistic model holds exactly.
Let $Y\sim\mathrm{Bernoulli}(\delta)$ and
\[
  \bX \mid Y=k \;\sim\; N_d\!\left(\bmu_k,\; c^2 I_d\right),
  \qquad \bmu_0=0,\quad \bmu_1=c^2 \bu,\quad \bu=\mathbf{1}_d/\sqrt{d}.
\]
The true parameter is $\bbeta^*=\bu$ with $\|\bbeta^*\|_2=1$ and $\alpha^*=\log\{\delta/(1-\delta)\}-c^2/2$. We set $d=10$ and $c=3$ throughout. Unless otherwise specified, we vary one of $(n,\delta,N,b,n_1/n)$ at a time around the reference configuration $n=20{,}000$, $\delta=0.01$, $N=10^7$, $b=2$ and $n_1/n=0.5$.

For each replication, we generate a pool $\{(\bX_i,Y_i)\}_{i=1}^N$, treating $Y_i$ as hidden until the point $\bX_i$ is sampled. 
To evaluate the estimation error, we run 200 Monte Carlo replications. Among replications with a successful pilot, we report the mean of $\norm{\widehat\btheta-\btheta^*}_2$, with error bars of $\pm2$ Monte Carlo standard errors. We declare the pilot unsuccessful if it contains fewer than two minority observations or if its maximum likelihood estimate does not exist because of complete separation \citep{albert1984existence}. In either case, the active set is undefined and the procedure returns no estimate. Pilot failures occur only at the two smallest Step-1 budget fractions in Figure~\ref{fig:tuning}\subref{fig:ratio}, reaching $19.5\%$ at $n_1/n=0.05$, and at $\delta=0.002$ in Figure~\ref{fig:cv}, where the failure rate is $13.5\%$. The reported results at these configurations are therefore conditional on pilot success. Finally, we run 500 replications to compute the coverage probability of the confidence intervals in Section~\ref{sec:sim-coverage}.

\subsection{Estimation error}
\label{sec:sim-error}

\begin{figure}[htbp]
\centering
\begin{subfigure}[b]{0.48\textwidth}
\includegraphics[width=\textwidth]{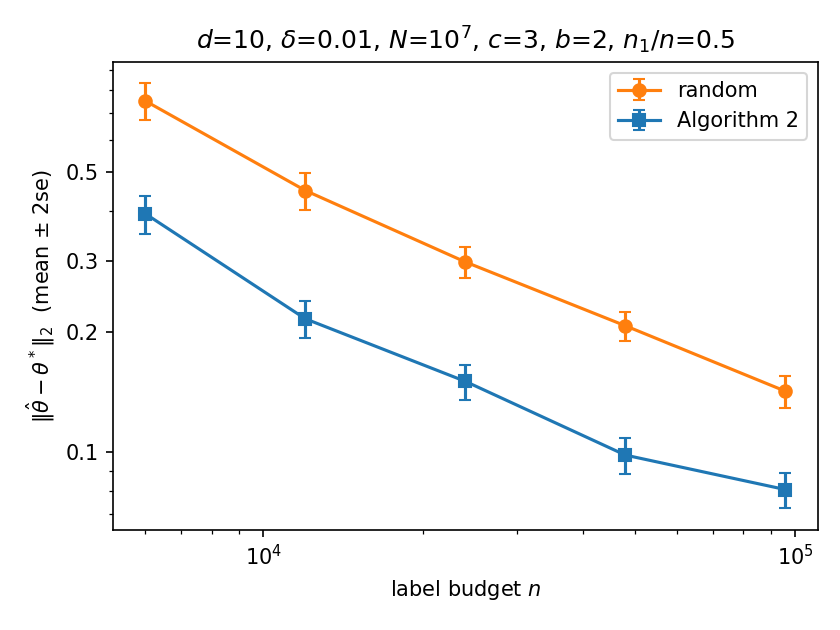}
\caption{}
\label{fig:varyn}
\end{subfigure}
\hfill
\begin{subfigure}[b]{0.48\textwidth}
\includegraphics[width=\textwidth]{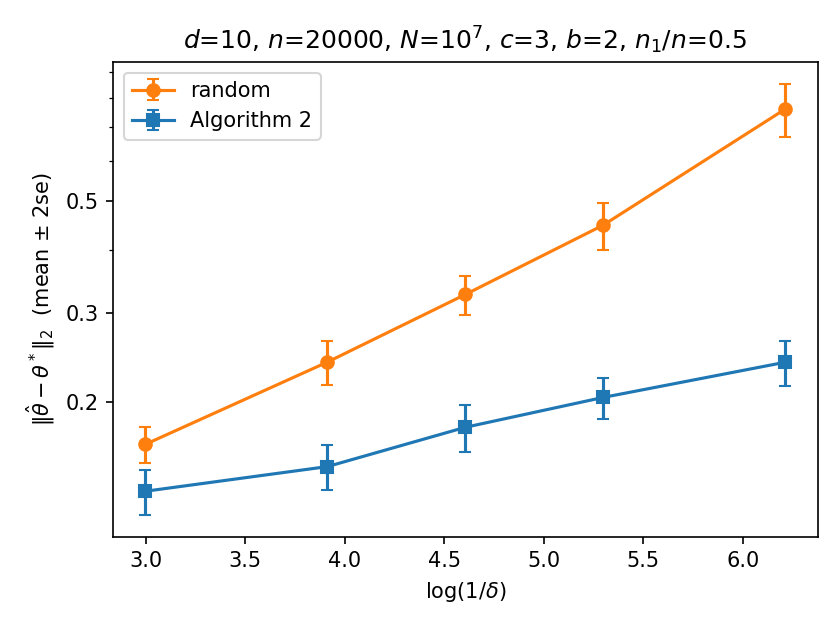}
\caption{}
\label{fig:varydelta}
\end{subfigure}
\caption{Estimation error of random sampling and Algorithm~\ref{algo: adaptive} in Regime~1. \subref{fig:varyn}~Error as the label budget $n$ varies. \subref{fig:varydelta}~Error as $\delta$ varies.}
\label{fig:rates}
\end{figure}

Figure~\ref{fig:rates} compares the random sampling  estimator with our estimator in Algorithm~\ref{algo: adaptive}, when we vary the label budget $n$ and minority proportion $\delta$, and fix the pool size at $N=10^7$. All configurations lie in Regime~1, where the active set is sufficiently large to use the full second-stage budget. In Figure~\ref{fig:rates}(\subref{fig:varyn}) for fixed $\delta$, the  errors of both estimators scale with $n^{-1/2}$ consistent with our theory, while Algorithm~\ref{algo: adaptive} achieves uniformly smaller errors. The ratio of the random-sampling error to the active-sampling error remains between $1.8$ and $2.1$, suggesting that active sampling improves the multiplicative constant without changing the dependence on $n$ in this regime. In Figure~\ref{fig:rates}(\subref{fig:varydelta}) for fixed $n$, as $\delta$ decreases from $0.05$ to $0.002$, the error of random sampling  estimator increases much more rapidly than that of Algorithm~\ref{algo: adaptive}, and the improvement from active sampling grows from a factor of $1.24$ to $3.18$. This pattern is consistent with the theoretical distinction between the $\delta^{-1/2}$ dependence of random sampling  estimators and the weaker, logarithmic dependence of active sampling  estimator.

\begin{figure}[htbp]
  \centering
  \includegraphics[width=0.62\textwidth]{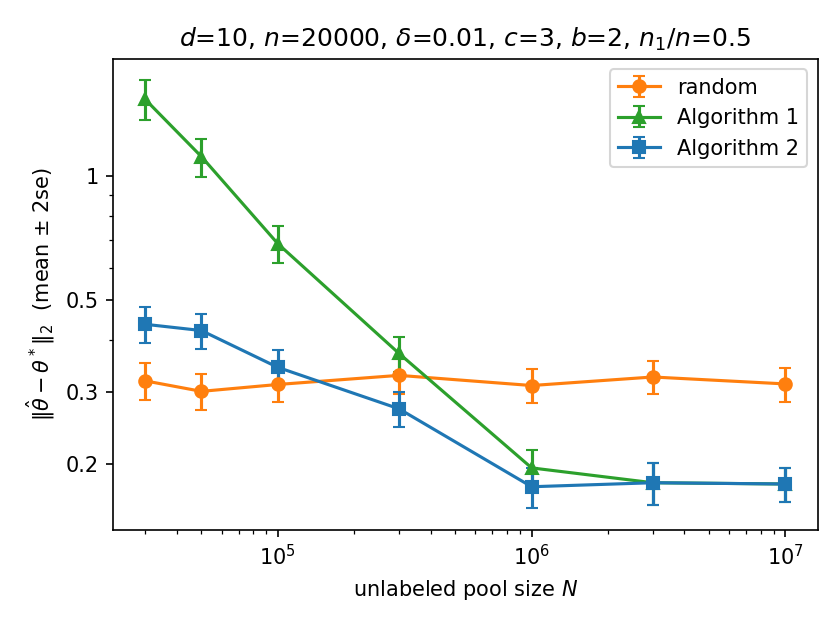}
  \caption{Estimation error of random sampling and Algorithms~\ref{algo: active} and~\ref{algo: adaptive} as the unlabeled pool size $N$ varies.}
\label{fig:pool}
\end{figure}

Figure~\ref{fig:pool} examines the effect of the unlabeled pool size $N$, with $n=20{,}000$, $\delta=0.01$, and $b=2$ fixed. As $N$ decreases, the active set contains fewer observations and eventually becomes too small to accommodate the full second-stage budget.
The error of random sampling  estimator remains nearly constant because it does not use the additional unlabeled observations. Algorithm~\ref{algo: active} performs well for large $N$, but its estimation error increases sharply as the pool shrinks. Once the active set contains fewer than $n_2$ observations, it labels all points in the active set and leaves part of the second-stage budget unused. Algorithm~\ref{algo: adaptive} avoids this problem by spending the remaining budget outside the active set. The two active sampling methods perform similarly for large pools, while Algorithm~\ref{algo: adaptive} remains comparable to random sampling for small pools. This demonstrates that Algorithm~\ref{algo: adaptive} is preferred, when the unlabeled pool is limited.

\subsection{Sensitivity to the tuning parameters}
\label{sec:sim-tuning}

\begin{figure}[htbp]
  \centering
  \begin{subfigure}[b]{0.48\textwidth}
    \includegraphics[width=\textwidth]{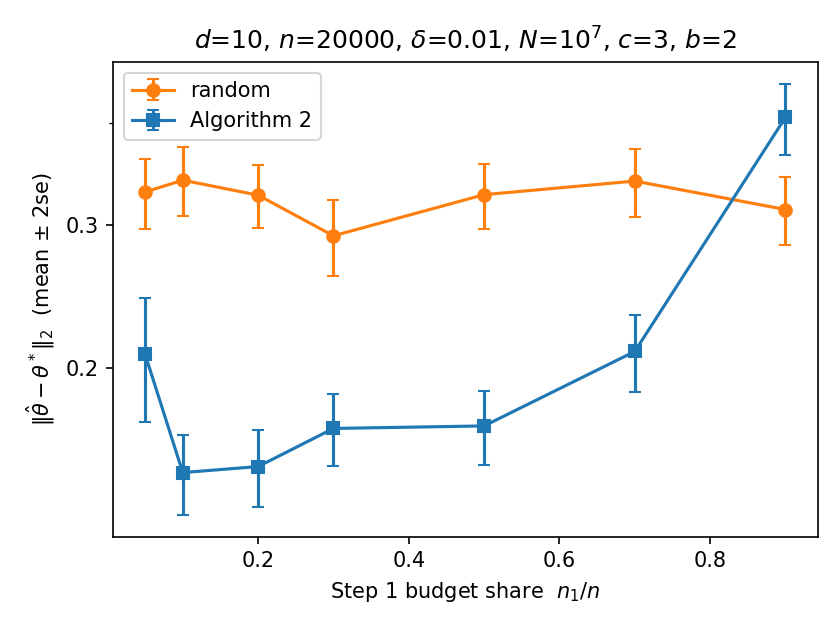}
    \caption{}
    \label{fig:ratio}
  \end{subfigure}
  \hfill
  \begin{subfigure}[b]{0.48\textwidth}
    \includegraphics[width=\textwidth]{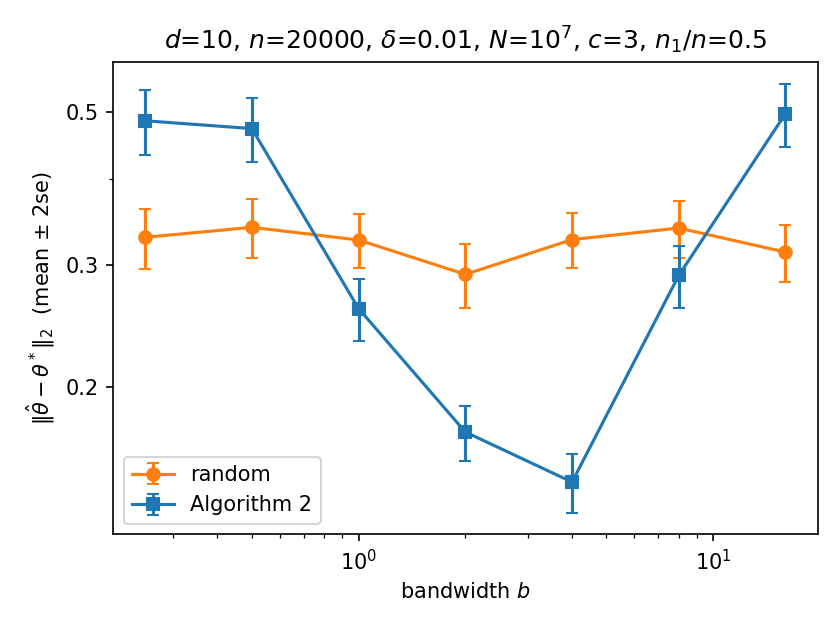}
    \caption{}
    \label{fig:b}
  \end{subfigure}
  \caption{Sensitivity of Algorithm~\ref{algo: adaptive} to the tuning parameters, with random sampling shown as a reference. \subref{fig:ratio}~Estimation error as the Step~1 budget fraction $n_1/n$ varies. \subref{fig:b}~Estimation error as the active-set bandwidth $b$ varies.}
  \label{fig:tuning}
\end{figure}

Figure~\ref{fig:tuning}(\subref{fig:ratio}) varies the Step~1 budget fraction $n_1/n$ while holding the total label budget fixed. The estimation error is U-shaped, with the minimum around $n_1/n=0.1$--$0.2$. When the pilot fraction is too small, the pilot may contain too few minority observations to locate the decision boundary reliably. When the pilot fraction is too large, fewer labels remain for Step~2, which increases the error of the final estimator. Overall, the results suggest that a pilot fraction between $0.1$ and $0.6$ yields reasonably good performance in this example, indicating that the proposed method is relatively robust to the choice of pilot fraction.

Figure~\ref{fig:tuning}(\subref{fig:b}) varies the active-set bandwidth $b$. The estimation error is again U-shaped and is minimized at $b=4$. When $b$ is too small, the active set may be too narrow to account for the uncertainty in the pilot estimator and therefore fail to cover the true decision boundary. When $b$ is too large, the active set includes most data points in $D_2$, and the method approaches random sampling using only the Step~2 budget $n_2$. A moderate bandwidth therefore balances concentration near the decision boundary with a sufficiently large set of candidate observations. This sensitivity analysis suggests that the proposed method performs well over a reasonable range of bandwidth choices and maintains its advantage over random sampling.

\subsection{Data-driven choice of the bandwidth}
\label{sec:sim-cv}

In this section, we develop a fully data-driven procedure to choose the bandwidth parameter $b$. In Algorithm~\ref{algo: cv bandwidth}, we further divide the second-stage budget $n_2$ into exploration, validation, and final sampling. During exploration, the candidate bandwidths in $\mathcal B=\{0.5,1,2,4,8\}$ receive equal shares of $n_E=0.15n_2$, producing an estimate for each candidate. A common validation sample is then drawn uniformly from $D_2$ using $n_V=0.25n_2$, and $\widehat b$ is chosen by minimizing the validation negative log-likelihood. The remaining budget $n_F=0.60n_2$ is used for a fresh draw with bandwidth $\widehat b$. Finally, all distinct observations labeled during exploration, validation, and final sampling are pooled to compute the final estimator. Since whether an observation is labeled is determined before its own response is observed, pooling these observations preserves the sampling protocol. We use $n_1/n=0.2$ in this experiment to leave a larger share of the budget for bandwidth selection and final sampling.

\begin{figure}[htbp]
  \centering
  \includegraphics[width=0.62\textwidth]{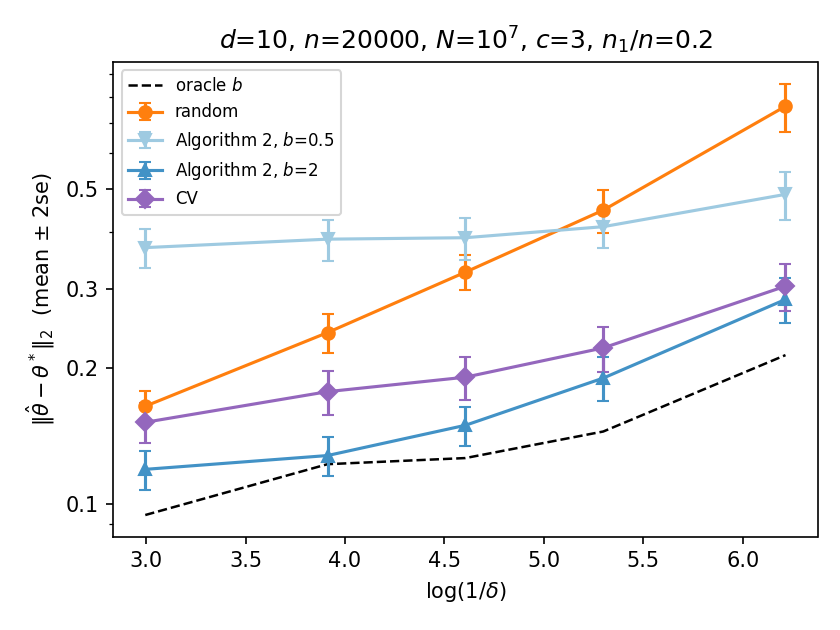}
  \caption{Comparison of the data-driven bandwidth selection procedure with random sampling, two fixed bandwidths, and the oracle bandwidth.}
  \label{fig:cv}
\end{figure}

Figure~\ref{fig:cv} compares the data-driven estimator in Algorithm~\ref{algo: cv bandwidth} with the random sampling  estimator, the estimators in Algorithm~\ref{algo: adaptive} with two fixed bandwidths, and that with an oracle bandwidth. The estimator with the oracle bandwidth is the estimator in Algorithm~\ref{algo: adaptive} that achieves the smallest mean estimation error over a grid of bandwidths at each $\delta$ and is not attainable because it uses knowledge of $\btheta^*$ to compute the mean estimation error. It is seen that the data-driven estimator has lower error than random sampling at every imbalance level, with the largest gain occurring under severe imbalance. At $\delta=0.002$, the error of random sampling is approximately $2.5$ times that of the data-driven estimator. The data-driven estimator remains within a factor of $1.4$ to $1.6$ of the oracle. It also avoids the poor performance of the fixed bandwidth choice $b=0.5$ for moderate imbalance. These results suggest that the proposed Algorithm~\ref{algo: cv bandwidth} provides a practical safeguard against a poorly chosen bandwidth.

\begin{algorithm}[!ht]
\caption{$(\widehat b,\widehat{\btheta}) \leftarrow$ Data-Driven Bandwidth Selection}
\label{algo: cv bandwidth}
\begin{algorithmic}
\STATE \textbf{input:} Unlabeled data $D=\{\bX_i\}_{i=1}^N$, label budget $n$, pilot budget $n_1$, and candidate set $\mathcal B$
\STATE \textbf{parameters:} Exploration and validation fractions $\rho_E$ and $\rho_V$
\STATE Run Step~1 of Algorithm~\ref{algo: adaptive} once to obtain the split $(D_1,D_2)$, the pilot estimator $\widehat{\btheta}_1$, and the remaining budget $n_2=n-n_1$.
\STATE Set $n_E=\rho_E n_2$, $n_V=\rho_V n_2$, and $n_F=n_2-n_E-n_V$.

\STATE \textbf{Exploration:}
\FOR{$b\in\mathcal B$}
    \STATE Apply the sampling rule in Step~2 of Algorithm~\ref{algo: adaptive} to $D_2$ using the shared pilot $\widehat{\btheta}_1$, bandwidth $b$, and budget $\frac{n_E}{|\mathcal B|}$.
    \STATE Denote the resulting labeled set and estimator by $D_{E,b}$ and $\widehat{\btheta}_b$.
\ENDFOR

\STATE \textbf{Validation:}
\STATE Draw points uniformly from $D_2$ with probability $n_V/N_2$, acquire their labels, and denote the resulting validation set by $D_V$.
\STATE Select
$\widehat b\leftarrow\arg\min_{b\in\mathcal B}L(\widehat{\btheta}_b;D_V)$.

\STATE \textbf{Final sampling and estimation:}
\STATE Apply the sampling rule in Step~2 of Algorithm~\ref{algo: adaptive} to $D_2$ using $\widehat{\btheta}_1$, bandwidth $\widehat b$, and budget $n_F$, and denote the resulting labeled set by $D_F$.
\STATE Set $D_2^*=\big(\bigcup_{b\in\mathcal B}D_{E,b}\big)\cup D_V\cup D_F$, counting repeated observations only once.
\STATE $\widehat{\btheta}\leftarrow\arg\min_{\btheta}L(\btheta;D_2^*)$.
\RETURN $(\widehat b,\widehat{\btheta})$

\end{algorithmic}
\end{algorithm}

\subsection{Coverage of the confidence intervals}
\label{sec:sim-coverage}

\begin{figure}[htbp]
  \centering
  \includegraphics[width=\textwidth]{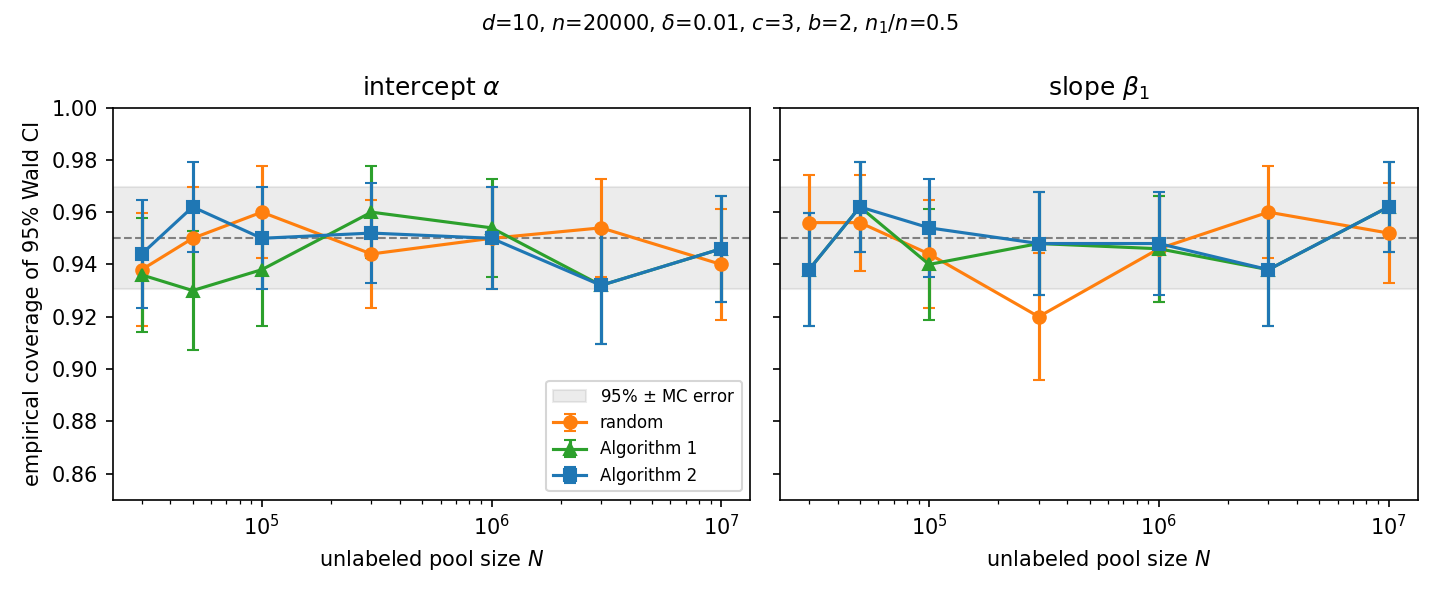}
  \caption{Empirical coverage of the $95\%$ confidence intervals for the intercept $\alpha^*$ (left) and the slope coordinate $\bbeta_1^*$ (right) as the unlabeled pool size varies, based on $500$ replications. Error bars are $\pm2$ Monte Carlo standard errors, and the shaded band is the approximate $95\%$ Monte Carlo confidence interval centered at $0.95$.}
  \label{fig:coverage}
\end{figure}

We finally assess the finite sample coverage of the confidence intervals in Corollaries~\ref{cor: CLT algo 1} and~\ref{cor: CLT algo 2}. We focus on the intervals for the intercept $\alpha^*$ and the first slope coordinate $\beta_1^*$. We vary the unlabeled pool size $N$ over the same range as in Figure~\ref{fig:pool} and estimate the coverage probability using $500$ replications. Figure~\ref{fig:coverage} shows that the empirical coverage is generally close to the nominal $95\%$ level for both coordinates and all three sampling methods across the pool sizes considered. Thus, the confidence intervals provide reasonably accurate finite sample coverage, including when the active set is too small to accommodate the full second-stage budget.

\section{Real Data Analysis}\label{sec: real data}
We apply the proposed procedures to the EMNIST handwritten digit dataset \citep{cohen2017emnist}, which contains 280,000 images of digits 0--9, with 28,000 images per digit. We consider distinguishing the digit ``5'' ($Y=1$) from the digit ``3'' ($Y=0$), a digit pair also studied by \cite{duan2024active} using MNIST \citep{lecun1998gradient}. To construct an imbalanced dataset, we keep all images of ``3'' and randomly select images of ``5'' to obtain a target minority proportion $\delta$. To reduce the dimensionality, we keep the first $d=10$ principal components of the 784 pixel intensities as covariates for the  logistic regression. Each constructed dataset is split into an $80\%$ sampling pool and a $20\%$ test set, preserving the class proportions, and the component scores are standardized using the pool means and standard deviations.

Since the true parameter is unknown, we use the logistic maximum likelihood estimate $\hat{\btheta}_{\mathrm{full}}$ based on all labels in the sampling pool as a reference and report $\|\hat{\btheta}-\hat{\btheta}_{\mathrm{full}}\|_2$. Unless otherwise specified, we set $n=2{,}000$, $\delta=0.1$, $n_1/n=0.3$, and $b=6$, and use the full available pool. Each configuration is repeated 200 times, with the minority subset, pool/test split, and sampling draws regenerated in each replication. We report mean errors with error bars of $\pm2$ Monte Carlo standard errors.

\begin{figure}[htbp]
  \centering
  \begin{subfigure}[b]{0.48\textwidth}
    \includegraphics[width=\textwidth]{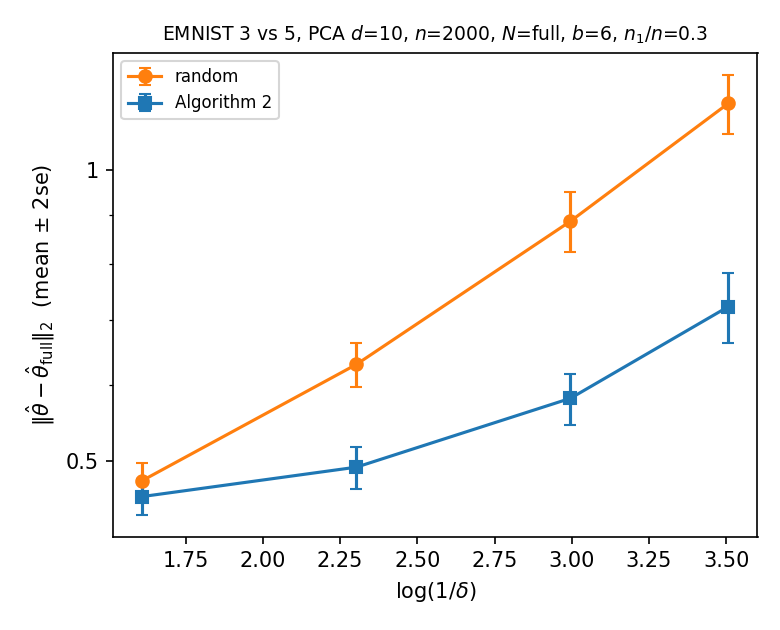}
    \caption{}\label{fig:real-a}
  \end{subfigure}
  \hfill
  \begin{subfigure}[b]{0.48\textwidth}
    \includegraphics[width=\textwidth]{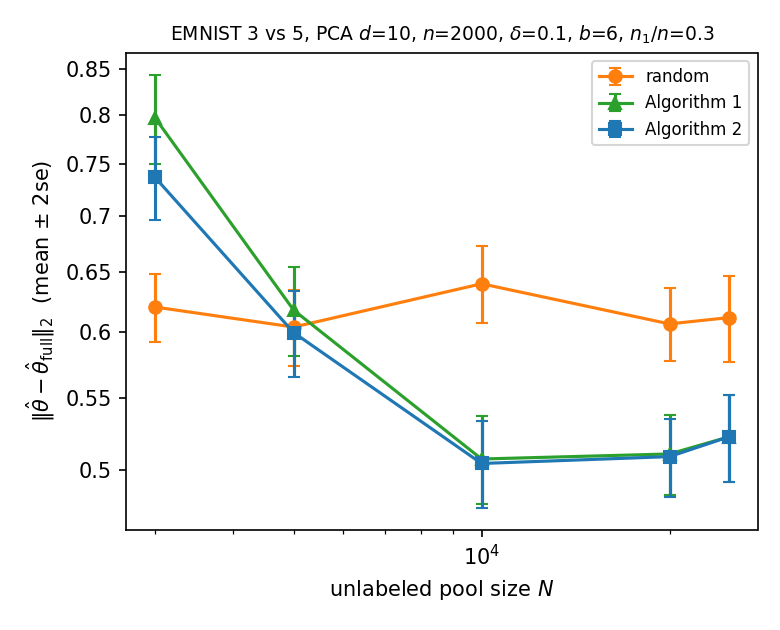}
    \caption{}\label{fig:real-b}
  \end{subfigure}
  \caption{Estimation error on the EMNIST data. \subref{fig:real-a} Error of random sampling and Algorithm~\ref{algo: adaptive} as $\delta$ varies. \subref{fig:real-b} Error of random sampling and Algorithms~\ref{algo: active} and~\ref{algo: adaptive} as the pool size $N$ varies.}
  \label{fig:real}
\end{figure}

Figure~\ref{fig:real-a} compares the random sampling estimator with Algorithm~\ref{algo: adaptive} as the minority proportion $\delta$ varies. The two methods perform similarly at $\delta=0.2$. As $\delta$ decreases, the error of the random sampling  estimator increases more rapidly, and the advantage of Algorithm~\ref{algo: adaptive} becomes more pronounced. At $\delta=0.1$, the mean error decreases from $0.630$ under random sampling to $0.493$ under Algorithm~\ref{algo: adaptive}, a reduction of approximately $22\%$. At $\delta=0.03$, the reduction increases to about 38\%. As in the simulation studies, the improvement over random sampling is larger when the class imbalance is more severe. At $\delta=0.05$ and $0.03$, pilot failures occur in $1.5\%$ and $10.5\%$ of replications, respectively. The reported errors for Algorithm~\ref{algo: adaptive} exclude these replications, while those for random sampling use all replications.

Figure~\ref{fig:real-b} examines the effect of the unlabeled pool size $N$, with the label budget fixed at $n=2{,}000$. For each $N$, we draw a uniform random subset of size $N$ from the original pool for the sampling algorithms, while computing $\hat{\btheta}_{\mathrm{full}}$ using all labels in the original pool. When the pool is small, the active set contains too few observations to use the full second-stage budget, and Algorithm~\ref{algo: active} leaves part of the budget unused. Algorithm~\ref{algo: adaptive} spends the remaining budget outside the active set and achieves a smaller error than Algorithm~\ref{algo: active}. At $N=3{,}000$, its mean error is $0.736$, compared with $0.797$ for Algorithm~\ref{algo: active}. As $N$ increases, the errors of both active sampling based methods initially decrease and then remain approximately stable, while that of random sampling does not decrease. At $N=5{,}000$, Algorithm~\ref{algo: adaptive} performs comparably to random sampling. For $N\geq10{,}000$, the two active sampling based methods perform similarly and both have smaller errors than random sampling. These results show that a larger unlabeled pool supports more accurate active sampling, while sampling outside the active set helps reduce the error when the pool is small.

Additional results on the label budget, pilot budget fraction, bandwidth sensitivity, and data-driven bandwidth selection are provided in Appendix~\ref{sec: additional_real_data}. We also report the empirical coverage of the confidence intervals with $\hat{\theta}_{\mathrm{full}}$ as the reference target.

\section{Conclusion}\label{sec: conclusion}
We studied active sampling for logistic regression when the minority class is rare and labels are costly. Our two-stage algorithm uses a pilot estimator to locate the decision boundary and uses the remaining budget to sample in the active set near the decision boundary. When the active set is too small, the budget-adaptive algorithm also samples data outside the active set. Our theory characterizes how the estimation error depends on label budget $n$, minority proportion $\delta$ and unlabeled pool size $N$. Within a broad class of sampling strategies, the budget-adaptive algorithm is minimax optimal up to logarithmic factors. We also establish asymptotic normality and statistical inference for the parameters. 

Although the data-driven algorithm performs well in our simulation studies and EMNIST data analysis, its theoretical properties remain to be studied. Establishing the theoretical guarantees for bandwidth selection and extending the methods to multiclass logistic regression \citep{han2020local} and metric learning \citep{deng2023query} are directions for future work.

\EndOfMainText

\bibliographystyle{plainnat}
\bibliography{ref}

\clearpage

\appendix
\section{Appendix}
\subsection{Proof of Main Results}\label{sec: main proof}
We first prove Theorem \ref{thm: para bound for active}. The proofs of Lemma \ref{thm: para bound for random}, Corollary \ref{cor: random thm for gaussian} and Proposition \ref{prop: adaptive} follow the same steps and are given afterwards. The proof of Corollary \ref{cor: active thm for gaussian} is deferred to the end of Appendix \ref{sec: Justify RSC}, since it uses the bound on $\kappa_{\delta,b}$ derived there.

Throughout the appendix, $R_i$ denotes the sampling indicator of the algorithm under consideration. It stands for $\Ract_i$ unless otherwise stated, for $\Rran_i$ in the proofs of Lemma \ref{thm: para bound for random} and Corollary \ref{cor: random thm for gaussian}, for $\Rada_i$ in the proof of Proposition \ref{prop: adaptive}, and for the indicator of a general sampling scheme in the proof of Theorem \ref{thm: lower-bound}.

\begin{lemma}[Matrix Bernstein, Thm 6.1.1 in \cite{tropp2015introduction}]\label{lem: matrix bernstein}
Let $\bS_1, \dots, \bS_n$ be independent random matrices of dimension $d_1 \times d_2$ with $\EE \bS_i = 0$ and $\norm{\bS_i}_{op} \leq L$ for all $i$. Let $\bZ = \sum_{i=1}^n \bS_i$ and $v(\bZ) = \max\{\norm{\EE \bZ\bZ^T}_{op}, \norm{\EE\bZ^T\bZ}_{op} \}$. Then for any $t > 0$,
\[
\PP(\norm{\bZ}_{op}\geq t) \leq (d_1 + d_2) \exp\left(-\frac{t^2/2}{v(\bZ) + Lt/3}\right).
\]
\end{lemma}

\begin{proof}[\textbf{\upshape Proof of Theorem \ref{thm: para bound for active}}]
For simplicity, we prove the case $n_2 \leq N_2 P_S$, so that $c_{n,2} = n_2/(N_2 P_S) \leq 1$. The case $N_2 P_S < n_2$ follows identically with $n_2$ replaced by $N_2 P_S$ throughout.
The following argument is conditional on the pilot estimator $\hat\btheta_1$.
Since $\thact$ is the minimizer of $L_{N_2}^{D_2}(\btheta)$, by optimality we have $\nabla L_{N_2}^{D_2}(\thact) = 0$. Applying the mean value theorem to the function $g(t) = (\thact - \btheta^*)^T \nabla L_{N_2}^{D_2}(\btheta^* + t(\thact - \btheta^*))$ on $[0,1]$, we have
\[
- (\thact - \btheta^*)^T \nabla L_{N_2}^{D_2}(\btheta^*) = g(1) - g(0) = (\thact - \btheta^*)^T \nabla^2 L_{N_2}^{D_2}(\tilde\btheta)(\thact - \btheta^*),
\]
where $\tilde\btheta = t \thact+ (1-t)\btheta^*$ for some constant $0 \leq t \leq 1$. Let $\lambda_{\min}(\nabla^2 L_{N_2}^{D_2}(\tilde\btheta))$ denote the smallest eigenvalue of the matrix $\nabla^2 L_{N_2}^{D_2}(\tilde\btheta)$. The left-hand side is at most $\norm{\thact - \btheta^*}_2 \norm{\nabla L_{N_2}^{D_2}(\btheta^*)}_2$, and the right-hand side is at least $\lambda_{\min}(\nabla^2 L_{N_2}^{D_2}(\tilde\btheta)) \norm{\thact - \btheta^*}_2^2$. Hence, when $\lambda_{\min}(\nabla^2 L_{N_2}^{D_2}(\tilde\btheta)) > 0$,
\begin{equation}\label{eq: gradient/hessian active}
    \norm{\thact - \btheta^*}_2 \leq \frac{\norm{\nabla L_{N_2}^{D_2}(\btheta^*)}_2}{\lambda_{\min}(\nabla^2 L_{N_2}^{D_2}(\tilde\btheta))}.
\end{equation}

\medskip\noindent\textit{Step 0 (Positivity of $P_S$).} We first show that $P_S > 0$, so that the sampling probability $c_{n,2}$ is well defined. By Assumption \ref{ass: coor bound}, $\|\tilde\bX\|_2 \leq \sqrt{1+dM_n^2}$. Under the event $\mathcal G$, we have $\|\hat\btheta_1 - \btheta^*\|_2 \leq r_1$, so that the condition $r_1 \sqrt{dM_n^2} \lesssim b$ with a sufficiently small constant gives
\[
|(\hat\btheta_1 - \btheta^*)^T\tilde\bX| \leq r_1\sqrt{1+dM_n^2} \leq \frac{b}{2}.
\]
Hence $\{|\btheta^{*T}\tilde\bX| \leq b/2\} \subseteq \{|\hat\btheta_1^T\tilde\bX| \leq b\}$, and
\[
P_S = \PP\big(|\hat\btheta_1^T\tilde\bX| \leq b \mid \hat\btheta_1\big) \geq \PP\big(|\alpha^* + \bbeta^{*T}\bX| \leq b/2\big) \geq \PP\big(|\alpha^* + \bbeta^{*T}\bX| \leq \min(b/2, h_0)\big) > 0,
\]
where the last step holds by Assumption \ref{ass: boundary density}.

\medskip\noindent\textit{Step 1 (Gradient).} By definition, $$\nabla L_{N_2}^{D_2}(\btheta) = -\frac{1}{N_2} \sum_{\bX_i \in D_2} (Y_i - p_{\btheta}(\bX_i)) \tilde\bX_i R_i.$$
Denote $\epsilon_i = Y_i - p_{\btheta^*}(\bX_i)$, which satisfies that $\EE[\epsilon_i \mid \bX_i] = 0$ and $\Var(\epsilon_i \mid \bX_i) = p_{\btheta^*}(\bX_i) (1-p_{\btheta^*}(\bX_i))$. Let $\tilde \bX_i = (X_{i0}, X_{i1}, \dots, X_{id})^T$, where $X_{i0} = 1$. Then, $\left(\nabla L_{N_2}^{D_2}(\btheta^*)\right)_j = -\frac{1}{N_2} \sum_{\bX_i \in D_2} \epsilon_i X_{ij}R_i$ for any $j = 0, \dots, d$. Note that $|\epsilon_i X_{ij}R_i| \leq M_n$ by Assumption \ref{ass: coor bound} and $\epsilon_i$ is independent of $R_i$ given $\bX_i$,
\[
\EE(\epsilon_i X_{ij}R_i \mid \hat\btheta_1) = \EE[\EE(\epsilon_i X_{ij}R_i \mid X_{ij}, \hat\btheta_1)\mid \hat\btheta_1] = 0,
\]
\begin{align*}
\Var(\epsilon_i X_{ij}R_i \mid \hat\btheta_1) &= \EE(\epsilon_i^2 X_{ij}^2 R_i \mid \hat\btheta_1) = \EE[\EE(\epsilon_i^2 X_{ij}^2 R_i \mid \bX_i, \hat\btheta_1) \mid \hat\btheta_1] \\
&= c_{n,2}\EE[p_{\btheta^*}(\bX_i) (1-p_{\btheta^*}(\bX_i))X_{ij}^2 \ind(\bX_i \in S) \mid \hat\btheta_1]\\
&\leq c_{n,2} M_n^2 \EE[\ind(\bX_i \in S)\mid \hat\btheta_1] = c_{n,2}M_n^2P_S.
\end{align*}
By Bernstein's inequality, we have
\[
\PP(|\frac{1}{N_2} \sum_{\bX_i \in D_2} \epsilon_i X_{ij} R_i| > t \mid \hat\btheta_1) \leq 2 \exp\left(- \frac{\frac{1}{2}N_2 t^2}{c_{n,2}P_S M_n^2 + \frac{1}{3}M_nt} \right).
\]
Let $t = C' M_n \sqrt{\frac{c_{n,2}P_S \log{d}}{N_2}}$, we have $\left[|\frac{1}{N_2} \sum_{\bX_i \in D_2} \epsilon_i X_{ij} R_i| \mid \hat\btheta_1\right] \leq C' M_n \sqrt{\frac{c_{n,2}P_S \log{d}}{N_2}} = C' M_n\sqrt{\frac{n_2 \log d}{N_2^2}}$ with probability greater than $1-\frac{1}{d^2}$. Thus, union bound gives
\begin{equation}\label{ineq: gradient bound active}
    \norm{\nabla L_{N_2}^{D_2}(\btheta^*)}_2 \leq \sqrt{d+1} \norm{\nabla L_{N_2}^{D_2}(\btheta^*)}_\infty \leq C'M_n \sqrt{\frac{n_2 d\log d}{N_2^2}}
\end{equation} holds with probability at least $1-\frac{1}{d}$, conditional on the pilot estimator $\hat\btheta_1$. 

\medskip\noindent\textit{Step 2 (Population Hessian).} To bound the smallest eigenvalue of the sample Hessian matrix $\nabla^2 L_{N_2}^{D_2}(\tilde\btheta)$, we decompose it into the following three terms:
\begin{equation}\label{eq: Hessian decomposition active}
    \nabla^2 L_{N_2}^{D_2}(\tilde\btheta) = H_S^* + (\nabla^2 L_{N_2}^{D_2}(\btheta^*) - H_S^*) + (\nabla^2 L_{N_2}^{D_2}(\tilde\btheta) - \nabla^2 L_{N_2}^{D_2}(\btheta^*)),
\end{equation}
where $H_S^* = \EE[p_{\btheta^*}(\bX)(1-p_{\btheta^*}(\bX)) \tilde \bX \tilde \bX^T R \mid \hat\btheta_1]$ is the population Hessian matrix given $\hat\btheta_1$. Assumption \ref{ass: RSC} gives $\lambda_{\min}(H_S^*) \geq \rho_2^- = C \frac{n_2}{N_2}\kappa_{\delta,b}$. It remains to bound the last two terms in (\ref{eq: Hessian decomposition active}).

\medskip\noindent\textit{Step 3 (Concentration).}
We apply the matrix Bernstein inequality in Lemma \ref{lem: matrix bernstein}. By definition,
\[
\nabla^2 L_{N_2}^{D_2}(\btheta^*) - H_S^* = \frac{1}{N_2}\sum_{\bX_i \in D_2} \big[w_{\btheta^*}(\bX_i)\tilde \bX_i \tilde\bX_i^T R_i - \EE(w_{\btheta^*}(\bX)\tilde \bX \tilde\bX^TR_i) \big],
\]
where $w_{\btheta^*}(\bx) = p_{\btheta^*}(\bx)(1-p_{\btheta^*}(\bx))$. Denote $\bS_i = w_{\btheta^*}(\bX_i)\tilde \bX_i \tilde\bX_i^TR_i$ and $\bZ = \sum_{\bX_i \in D_2} (\bS_i - \EE \bS_i)$. Note that
\begin{align*}
&\norm{\bS_i - \EE \bS_i}_{op} \leq \norm{\bS_i}_{op} + \norm{\EE \bS_i}_{op} \leq \norm{\bS_i}_{op} + \EE \norm{\bS_i}_{op} \\
&\norm{\bS_i}_{op} = \norm{w_{\btheta^*}(\bX_i)\tilde \bX_i \tilde\bX_i^TR_i}_{op} \leq \frac{1}{4} \norm{\tilde\bX_i \tilde\bX_i^T}_{op} = \frac{1}{4} \norm{\tilde\bX_i}_2^2 \leq \frac{dM_n^2 + 1}{4},
\end{align*}
which gives $\norm{\bS_i - \EE \bS_i}_{op} \leq C'dM_n^2$. Now we calculate the second moment. Since $\bZ$ is symmetric, $\EE \bZ\bZ^T = \EE\bZ^T\bZ = \EE \bZ^2$. Note that
\begin{align*}
    &v(\bZ) = \norm{\EE\bZ^2}_{op} = \bnorm{\sum_{\bX_i \in D_2} \EE(\bS_i - \EE\bS_i)^2}_{op} \leq N_2 \norm{\EE (\bS_i - \EE \bS_i)^2}_{op}\\
    &\EE(\bS_i - \EE \bS_i)^2 = \EE \bS_i^2 - (\EE \bS_i)^2 = \EE\bS_i^2 - (H_S^*)^2 \preceq \EE\bS_i^2.
\end{align*}
We obtain
\begin{align*}
    v(\bZ \mid \hat\btheta_1) &\leq N_2\left\| \EE\left[\left(w_{\btheta^*}(\bX)\tilde \bX \tilde\bX^T R_i\right)^2 \mid \hat\btheta_1\right] \right\|_{op} = N_2\left\|\EE\left[ w^2_{\btheta^*}(\bX) \norm{\tilde\bX}_2^2 \tilde\bX \tilde\bX^TR_i \mid \hat\btheta_1 \right]\right\|_{op}\\
    &= N_2 \left\| \EE\left[ \EE\left(w^2_{\btheta^*}(\bX) \norm{\tilde\bX}_2^2 \tilde\bX \tilde\bX^TR_i\mid \hat\btheta_1, \bX_i \right) \mid \hat\btheta_1 \right] \right\|_{op}\\
    &= N_2 c_{n,2}\left\|\EE\left[w^2_{\btheta^*}(\bX) \norm{\tilde\bX}_2^2 \tilde\bX \tilde\bX^T \ind(\bX_i \in S) \mid \hat\btheta_1\right] \right\|_{op} \\
    &\leq N_2 c_{n,2} \left\|\EE\left[\norm{\tilde\bX}_2^2 \tilde\bX \tilde\bX^T \ind(\bX_i \in S) \mid \hat \btheta_1 \right] \right\|_{op}\\
    &\leq N_2 c_{n,2} \EE\left[\norm{\tilde\bX}_2^2 \norm{\tilde\bX \tilde\bX^T}_{op} \ind(\bX_i \in S) \mid \hat\btheta_1\right]\\
    &\leq N_2 c_{n,2} P_S (1+dM_n^2)^2 \leq C'' n_2 d^2 M_n^4
\end{align*}
for some constant $C''>0$.
By Lemma \ref{lem: matrix bernstein}, we get
\[
\PP(|\frac{1}{N_2}\sum_{\bX_i \in D_2} \bS_i - \EE\bS_i| > t\mid \hat\btheta_1) \leq 2(d+1) \exp\left(- \frac{\frac{1}{2}N_2^2 t^2}{C'' n_2 d^2M_n^4 + \frac{C'}{3}dM_n^2N_2 t} \right).
\]
Let $C$ be the constant in Assumption \ref{ass: RSC} and $t = \frac{C n_2 \kappa_{\delta,b}}{2N_2}$, then
\[
\PP(|\frac{1}{N_2}\sum_{\bX_i \in D_2} \bS_i - \EE\bS_i| > \frac{C n_2 \kappa_{\delta,b}}{2N_2} \mid \hat\btheta_1) \leq 2(d+1) \exp\left(- \frac{\frac{1}{8}C^2 n_2^2 \kappa_{\delta,b}^2}{C'' n_2 d^2M_n^4 + \frac{1}{6}C' CdM_n^2 n_2 \kappa_{\delta,b}} \right) \leq \frac{1}{d}.
\]
under condition $n_2 \gtrsim \frac{d^2M_n^4\log d}{\kappa_{\delta,b}^2}$.
In conclusion, if $n_2 \gtrsim \frac{d^2M_n^4\log d}{\kappa_{\delta,b}^2}$, conditional on $\hat\btheta_1$, with probability greater than $1-\frac{1}{d}$, we have
\begin{equation}\label{ineq: sample hessian - pop hessian active}
\norm{\nabla^2 L_{N_2}^{D_2}(\btheta^*) - H_{S}^*}_{op} \leq \frac{C n_2 \kappa_{\delta,b}}{2N_2}
\end{equation}
where $C$ is the same constant as Assumption \ref{ass: RSC}.

\medskip\noindent\textit{Step 4 (Perturbation).} 
For $\btheta \in B(\btheta^*,r)$ and any unit vector $\bv \in \RR^{d+1}$, we have
\[
|\bv^T(\nabla^2 L_{N_2}^{D_2}(\btheta) - \nabla^2 L_{N_2}^{D_2}(\btheta^*))\bv| = \frac{1}{N_2} |\sum_{\bX_i \in D_2} (w_{\btheta}(\bX_i) - w_{\btheta^*}(\bX_i))(\bv^T \tilde\bX_i)^2R_i|.
\]
Let $w(t) = \sigma(t)(1-\sigma(t))$, so that $w_{\btheta}(\bx) = w(\btheta^T\tilde\bx)$ and $|w'(t)| = \sigma(t)(1-\sigma(t))|1-2\sigma(t)| \leq 1/4$. By the mean value theorem,
\[
|w_{\btheta}(\bX_i) - w_{\btheta^*}(\bX_i)| \leq \frac{1}{4}|(\btheta-\btheta^*)^T\tilde\bX_i| \leq \frac{1}{4}\, r \norm{\tilde\bX_i}_2 \lesssim r\sqrt{dM_n^2}.
\]
Hence,
\begin{align*}
    |\bv^T(\nabla^2 L_{N_2}^{D_2}(\btheta) - \nabla^2 L_{N_2}^{D_2}(\btheta^*))\bv| &\lesssim \frac{r}{N_2}\sqrt{dM_n^2} \sum_{\bX_i \in D_2} (\bv^T \tilde\bX_i)^2R_i \\
    &\leq \frac{r}{N_2}\sqrt{dM_n^2} \sum_{\bX_i \in D_2} \norm{\bv}_2^2 \norm{{\tilde\bX_i}}_2^2 R_i\\
    &\lesssim \frac{r}{N_2}(dM_n^2)^{\frac{3}{2}} \sum_{\bX_i \in D2} R_i
\end{align*}
Note that $\sum_{\bX_i \in D_2} \EE (R_i \mid \hat\btheta_1)=\sum_{\bX_i \in D_2} \EE (\frac{n_2}{N_2P_S}\ind(\bX_i \in S)  \mid \hat\btheta_1)= n_2$ and by Bernstein's inequality, we have $$\PP(\sum_{\bX_i\in D_2} R_i - n_2 \geq t \mid \hat\btheta_1) \leq \exp\left(-\frac{\frac{1}{2}t^2}{n_2+\frac{t}{3}}\right).$$ Thus, conditional on $\hat\btheta_1$, with probability greater than $1-\frac{1}{d}$, we have $\sum_{\bX_i \in D_2} R_i \leq 2n_2$, which implies $$\norm{\nabla^2 L_{N_2}^{D_2}(\btheta) - \nabla^2 L_{N_2}^{D_2}(\btheta^*)}_{op} \leq C' \frac{n_2}{N_2} r (dM_n^2)^{\frac{3}{2}}$$ holds with high probability. 

As a corollary, conditional on $\hat\btheta_1$, if we taking $r_0 = \frac{C \kappa_{\delta,b}}{4 C'(dM_n^2)^{\frac{3}{2}}}$, then for any $\btheta \in B(\btheta^*, r_0)$,
\begin{equation}\label{eq: cor of sample hessian active}
\lambda_{\min}(\nabla^2 L_{N_2}^{D_2}(\btheta)) \geq \frac{C n_2 \kappa_{\delta,b}}{N_2} - \frac{C n_2 \kappa_{\delta,b}}{2N_2} - \frac{C n_2 \kappa_{\delta,b}}{4N_2} = \frac{C n_2 \kappa_{\delta,b}}{4N_2}
\end{equation}
holds with probability greater than $1 - \frac{2}{d}$, where $C$ is the same constant as Assumption (\ref{ass: RSC}).

\medskip\noindent\textit{Step 5 (Localization).} 
Now it suffices to verify $\tilde\btheta \in B(\btheta^*, r_0)$. Let $a' = \frac{C n_2 \kappa_{\delta,b}}{4N_2}$, then by the corollary (\ref{eq: cor of sample hessian active}) in the perturbation step, we know that for any $\btheta \in B(\btheta^*, r_0)$,
    \[
    L_{N_2}^{D_2}(\btheta) \geq L_{N_2}^{D_2}(\btheta^*) + \nabla L_{N_2}^{D_2}(\btheta^*)^T(\btheta - \btheta^*) + \frac{a'}{2}\norm{\btheta - \btheta^*}_2^2.
    \]
    On the boundary $\{\btheta: \norm{\btheta - \btheta^*}_2 = r_0\}$, we have
    \begin{align*}
    L_{N_2}^{D_2}(\btheta) &\geq L_{N_2}^{D_2}(\btheta^*) - \norm{\nabla L_{N_2}^{D_2}(\btheta^*)} r_0 + \frac{a'}{2} r_0^2\\
    &\geq L_{N_2}^{D_2}(\btheta^*) - g_n' r_0 + \frac{a'}{2} r_0^2,
    \end{align*}
    where $g_n' = C'M_n \sqrt{\frac{n_2d\log d}{N_2^2}}$ is the bound for gradient shown in (\ref{ineq: gradient bound active}). Since $n_2 \gtrsim \frac{d^4M_n^8 \log d}{\kappa_{\delta,b}^4}$, we know $g_n' \leq \frac{a'}{2}r_0$, and thus $L_{N_2}^{D_2}(\btheta) \geq L_{N_2}^{D_2}(\btheta^*)$ on the boundary. Now we show $\thact \in B(\btheta^*, r_0)$ by contradiction. If this does not hold, then there exists $$\btheta' = t_1\thact + (1-t_1)\btheta^*$$ for some $0<t_1<1$ s.t. $\norm{\btheta' - \btheta^*}_2 = r_0$. By convexity,
    \begin{align*}
        L_{N_2}^{D_2}(\btheta') \leq t_1 L_{N_2}^{D_2}(\thact) + (1-t_1)L_{N_2}^{D_2}(\btheta^*) < t_1 L_{N_2}^{D_2}(\thact) + (1-t_1)L_{N_2}^{D_2}(\btheta'),
    \end{align*}
    which implies $L_{N_2}^{D_2}(\btheta') < L_{N_2}^{D_2}(\thact)$ and contradicts with the optimality $\thact \in \arg\min_{\btheta} L_{N_2}^{D_2}(\btheta)$. Therefore, $\thact \in B(\btheta^*, r_0)$ and thus $\tilde\btheta \in B(\btheta^*, r_0)$.

Combining Steps 1--5, we conclude that, conditional on $\hat\btheta_1$, if $n_2 \gtrsim \frac{d^4M_n^8 \log d}{\kappa_{\delta,b}^4}$, then with probability greater than $1-\frac{C}{d}$, 
\[
    \norm{\thact - \btheta^*}_2 \leq \frac{\norm{\nabla L_{N_2}^{D_2}(\btheta^*)}_2}{\lambda_{\min}(\nabla^2 L_{N_2}^{D_2}(\tilde\btheta))} \lesssim \frac{M_n \sqrt{\frac{n_2d\log d}{N_2^2}}}{\frac{C n_2 \kappa_{\delta,b}}{4N_2}} \asymp \frac{M_n}{\kappa_{\delta,b}} \sqrt{\frac{d\log d}{n_2}}.
\]
\end{proof}

\begin{proof}[\textbf{\upshape Proof of Lemma \ref{thm: para bound for random}}]
The proof follows the same steps as that of Theorem \ref{thm: para bound for active}. Although Theorem \ref{thm: para bound for active} relies on Lemma \ref{thm: para bound for random} through the pilot estimator, the steps of its proof that we refer to below do not involve the pilot estimator. Under random sampling, each label is acquired independently with probability $c_n = n/N$, that is, $\PP(R_i = 1 \mid \bX_i) = c_n$ for $i = 1, \dots, N$, and $\thran$ minimizes
\[
L_n(\btheta) = -\frac{1}{N} \sum_{i=1}^N \left[Y_i \btheta^T \tilde\bX_i - \log(1+e^{\btheta^T\tilde\bX_i})\right] R_i.
\]
As in (\ref{eq: gradient/hessian active}), we have
\[
    \norm{\thran - \btheta^*}_2 \leq \frac{\norm{\nabla L_n(\btheta^*)}_2}{\lambda_{\min}(\nabla^2 L_n(\tilde \btheta))},
\]
where $\tilde \btheta = t \thran+ (1-t)\btheta^*$ for some $0 \leq t \leq 1$.

\medskip\noindent\textit{Step 1 (Gradient).} With the same notation of Step 1 in the proof of Theorem \ref{thm: para bound for active}, denote $\epsilon_i = Y_i - p_{\btheta^*}(\bX_i)$, then $\left(\nabla L_n(\btheta^*)\right)_j = -\frac{1}{N} \sum_{i=1}^N \epsilon_i X_{ij} R_i$, where $|\epsilon_i X_{ij} R_i| \leq M_n$ and $\EE(\epsilon_i X_{ij} R_i) = 0$. Since $R_i$ is independent of $(\bX_i, Y_i)$,
\[
\Var(\epsilon_i X_{ij} R_i) = c_n \EE\left[p_{\btheta^*}(\bX_i)(1-p_{\btheta^*}(\bX_i)) X_{ij}^2\right] \leq c_n M_n^2\, \EE[p_{\btheta^*}(\bX_i)] = c_n M_n^2 \delta.
\]
By Bernstein's inequality and a union bound, with probability at least $1-\frac{1}{d}$,
\begin{equation}\label{ineq: gradient bound random}
\norm{\nabla L_n(\btheta^*)}_2 \leq C M_n \sqrt{\frac{c_n \delta\, d\log d}{N}}.
\end{equation}

\medskip\noindent\textit{Step 2 (Population Hessian).} We decompose
\[
    \nabla^2 L_n(\tilde \btheta) = c_n H^* + (\nabla^2 L_n(\btheta^*) - c_n H^*) + (\nabla^2 L_n(\tilde \btheta) - \nabla^2 L_n(\btheta^*)),
\]
where $H^* = \EE[p_{\btheta^*}(\bX)(1-p_{\btheta^*}(\bX)) \tilde \bX \tilde \bX^T]$. We first lower bound $\lambda_{\min}(H^*)$. By (\ref{eq: bayes density}),
\begin{equation}\label{eq: pf=delta f1}
    p_{\btheta^*}(\bx) f(\bx) = \delta f_1(\bx),
\end{equation}
so $H^* = \delta \EE_1\left[(1-p_{\btheta^*}(\bX))\tilde\bX \tilde\bX^T\right]$, and for any unit vector $\bv = (v_1, \bv_2^T)^T$ with $v_1 \in \RR$ and $\bv_2 \in \RR^d$,
\[
    \bv^T H^* \bv = \delta\left(\EE_1\left[(\bv^T\tilde\bX)^2\right] - \EE_1\left[p_{\btheta^*}(\bX)(\bv^T\tilde\bX)^2\right] \right).
\]
For the first term, by Assumption \ref{ass: moments} and Young's inequality, for any $\epsilon \in (0,1)$,
\[
\EE_1\big[(\bv^T \tilde\bX)^2 \big] = (v_1 + \bv_2^T\bmu_1)^2 + \bv_2^T \Sigma_1 \bv_2 \geq (1-\epsilon)v_1^2 - \Big(\frac{1}{\epsilon} - 1\Big)\norm{\bmu_1}_2^2 \norm{\bv_2}_2^2 + c_0 \norm{\bv_2}_2^2.
\]
Taking $\epsilon = \frac{2\norm{\bmu_1}_2^2}{2\norm{\bmu_1}_2^2 + c_0}$ gives $\EE_1\big[(\bv^T \tilde\bX)^2 \big] \geq \min\left(\frac{c_0}{2\norm{\bmu_1}_2^2 + c_0}, \frac{c_0}{2} \right)$, which is bounded below by a positive constant. For the second term, by the Cauchy--Schwarz inequality and Assumption \ref{ass: moments},
\[
\EE_1\left[p_{\btheta^*}(\bX)(\bv^T\tilde\bX)^2\right] \leq \sqrt{\EE_1\left[p_{\btheta^*}^2(\bX) \right]} \sqrt{\EE_1\left[(\bv^T\tilde\bX)^4 \right]} \lesssim \sqrt{\EE_1\left[p_{\btheta^*}^2(\bX) \right]},
\]
and for any $t > 0$,
\begin{align*}
    \EE_1\left[p_{\btheta^*}^2(\bX) \right] &\leq \EE_1[p_{\btheta^*} (\bX)] = \EE_1[\sigma(\alpha^* + \bbeta^{*T}\bX)]\\
    &= \EE_1[\sigma(\alpha^* + \bbeta^{*T}\bX)\ind(\bbeta^{*T}\bX \leq t)] + \EE_1[\sigma(\alpha^* + \bbeta^{*T}\bX)\ind(\bbeta^{*T}\bX > t)]\\
    &\leq \sigma(\alpha^* + t) + \PP_1(\bbeta^{*T}\bX > t).
\end{align*}
Let $t = \frac{|\alpha^*|}{2} \asymp \log\frac{1}{\delta}$. By Chebyshev's inequality,
\begin{align*}
    \EE_1\left[p_{\btheta^*}^2(\bX) \right] &\leq \sigma\Big(-\frac{|\alpha^*|}{2}\Big) + \frac{\Var_1(\bbeta^{*T}\bX)}{(\frac{|\alpha^*|}{2}-\bbeta^{*T}\bmu_1)^2} \\
    &\leq \sigma\Big(-\frac{|\alpha^*|}{2}\Big) + \frac{C_0 \norm{\bbeta^*}_2^2}{(\frac{|\alpha^*|}{2}-\bbeta^{*T}\bmu_1)^2} \to 0.
\end{align*}
Thus $\bv^T H^* \bv \gtrsim \delta$, and there exists a constant $C_1 > 0$ such that
\begin{equation}\label{eq: pop hessian C1}
    \lambda_{\min}(H^*) \geq C_1 \delta.
\end{equation}

\medskip\noindent\textit{Step 3 (Concentration).} Let $\bS_i = w_{\btheta^*}(\bX_i)\tilde \bX_i \tilde\bX_i^T R_i$, so that $\nabla^2 L_n(\btheta^*) - c_n H^* = \frac{1}{N}\sum_{i=1}^N (\bS_i - \EE \bS_i)$. Similar to Step 3 of the proof of Theorem \ref{thm: para bound for active}, $\norm{\bS_i - \EE \bS_i}_{op} \lesssim dM_n^2$. Since $w_{\btheta^*} \leq p_{\btheta^*}$,
\[
\norm{\EE \bS_i^2}_{op} \leq c_n \EE\big[w^2_{\btheta^*}(\bX) \norm{\tilde\bX}_2^4\big] \leq c_n (1+dM_n^2)^2\, \EE[p_{\btheta^*}(\bX)] \lesssim c_n \delta\, d^2M_n^4.
\]
Applying Lemma \ref{lem: matrix bernstein} with $t = C_1 c_n\delta/2$, under the condition $n \delta \gtrsim d^2M_n^4\log d$, with probability at least $1-\frac{1}{d}$,
\begin{equation}\label{ineq: sample hessian - pop hessian random}
\norm{\nabla^2 L_n(\btheta^*) - c_n H^*}_{op} \leq \frac{C_1 c_n\delta}{2}.
\end{equation}

\medskip\noindent\textit{Step 4 (Perturbation).} For $\btheta \in B(\btheta^*, r)$, where $r \leq c_1/\sqrt{dM_n^2}$ for some small constant $c_1 > 0$, and any unit vector $\bv \in \RR^{d+1}$, we have
\begin{equation}\label{eq: sample hessian diff}
\left|\bv^T\left(\nabla^2 L_n(\btheta) - \nabla^2 L_n(\btheta^*)\right)\bv\right| = \frac{1}{N} \left|\sum_{i=1}^N (w_{\btheta}(\bX_i) - w_{\btheta^*}(\bX_i))(\bv^T \tilde\bX_i)^2 R_i \right|.
\end{equation}
Let $a = \btheta^{*T}\tilde\bx$ and $b = (\btheta-\btheta^*)^T\tilde\bx$, so that $\btheta^T\tilde\bx = a + b$ with $|b| \leq r \sqrt{d M_n^2} \leq c_1$. By the mean value theorem,
\[
|w_{\btheta}(\bx) - w_{\btheta^*}(\bx)| \leq \sup_{|s| \leq |b|} |w'(a+s)| \cdot |b|,
\]
where $w(t) = \sigma(t)(1-\sigma(t))$ and $w'(t) = \sigma(t) (1-\sigma(t))(1-2\sigma(t))$, so that $|w'(t)| \leq \sigma(t)$ for all $t$. Hence
\[
\sup_{|s| \leq |b|} |w'(a+s)| \leq \sup_{|s| \leq c_1} \sigma(a+s) = \sigma(a+c_1).
\]
Since
\[
\frac{\sigma(a+c_1)}{\sigma(a)} = e^{c_1} \frac{1+e^a}{1+e^{a+c_1}} \leq e^{c_1},
\]
we get $\sigma(a+c_1) \leq e^{c_1}\sigma(a) = e^{c_1}p_{\btheta^*}(\bx)$. Therefore,
\begin{equation}\label{ineq: w-w sharp}
|w_{\btheta}(\bX_i) - w_{\btheta^*}(\bX_i)| \leq e^{c_1}p_{\btheta^*}(\bX_i) |(\btheta-\btheta^*)^T\tilde\bX_i| \lesssim p_{\btheta^*}(\bX_i)\, r \sqrt{d M_n^2}.
\end{equation}
Substituting this into (\ref{eq: sample hessian diff}), we have
\[
\norm{\nabla^2 L_n(\btheta) - \nabla^2 L_n(\btheta^*)}_{op} \lesssim r\sqrt{dM_n^2}\, \bnorm{\frac{1}{N} \sum_{i=1}^N A_i}_{op}, \qquad A_i = p_{\btheta^*}(\bX_i)\tilde\bX_i\tilde\bX_i^T R_i.
\]
To bound this random matrix, we apply Lemma \ref{lem: matrix bernstein} again. Its expectation is
\begin{equation}\label{eq: EAi}
    \EE A_i = c_n \EE [p_{\btheta^*}(\bX)\tilde\bX\tilde\bX^T] = c_n \EE[\EE(Y \mid \bX)\tilde\bX \tilde\bX^T] = c_n \EE[Y\tilde\bX\tilde\bX^T] = c_n \delta\, \EE_1[\tilde\bX \tilde\bX^T],
\end{equation}
so $\norm{\EE A_i}_{op} \lesssim c_n\delta$ by Assumption \ref{ass: moments}. Note that
\[
\norm{A_i - \EE A_i}_{op} \leq \norm{A_i}_{op} + \norm{\EE A_i}_{op} \leq \norm{\tilde\bX_i}_2^2 + C c_n\delta \lesssim dM_n^2,
\]
and $\EE A_i^2 = \EE[p^2_{\btheta^*}(\bX) \norm{\tilde\bX}_2^2 \tilde\bX \tilde\bX^T R_i] \preceq c_n \EE[p_{\btheta^*}(\bX) \norm{\tilde\bX}_2^2 \tilde\bX \tilde\bX^T]$, so
\begin{equation}\label{eq: E Ai^2}
    \norm{\EE A_i^2}_{op} \leq c_n \EE[p_{\btheta^*}(\bX) \norm{\tilde\bX}_2^4] \leq c_n (1+dM_n^2)^2\, \EE[p_{\btheta^*}(\bX)] \lesssim c_n \delta\, d^2M_n^4.
\end{equation}
Hence by Lemma \ref{lem: matrix bernstein},
\[
\PP\left(\bnorm{\frac{1}{N}\sum_{i=1}^N (A_i - \EE A_i)}_{op} > t\right) \leq 2(d+1) \exp\left(-\frac{\frac{1}{2}Nt^2}{C c_n\delta\, d^2M_n^4 + \frac{C}{3}dM_n^2 t} \right).
\]
Setting $t = C c_n\delta$ and using the condition $n\delta \gtrsim d^2M_n^4\log d$, we get with probability at least $1-\frac{1}{d}$,
\[
\bnorm{\frac{1}{N}\sum_{i=1}^N A_i}_{op} \leq \norm{\EE A_i}_{op} + C c_n\delta \lesssim c_n\delta.
\]
In conclusion, for all $\btheta \in B(\btheta^*, r)$,
\[
\norm{\nabla^2 L_n(\btheta) - \nabla^2 L_n(\btheta^*)}_{op} \leq C' c_n \delta\, r \sqrt{dM_n^2}
\]
holds with probability at least $1-\frac{1}{d}$. Taking $r_0 = \frac{C_1}{4C' \sqrt{dM_n^2}}$, for any $\btheta \in B(\btheta^*, r_0)$,
\begin{equation}\label{eq: cor of sample hessian}
\lambda_{\min}(\nabla^2 L_n(\btheta)) \geq C_1 c_n\delta - \frac{C_1 c_n\delta}{2} - \frac{C_1 c_n\delta}{4} = \frac{C_1 c_n\delta}{4}
\end{equation}
holds with probability at least $1 - \frac{2}{d}$, where $C_1$ is the same constant as in Step 2.

\medskip\noindent\textit{Step 5 (Localization).} This step is the same as Step 5 in the proof of Theorem \ref{thm: para bound for active}, with $a' = C_1 c_n\delta/4$, the radius $r_0$ above, and the gradient bound $g_n = C M_n \sqrt{c_n\delta\, d\log d/N}$ from Step 1. The condition $g_n \leq \frac{a'}{2} r_0$ holds since $n \delta \gtrsim d^2M_n^4\log d$. Hence $\thran \in B(\btheta^*, r_0)$ and thus $\tilde \btheta \in B(\btheta^*, r_0)$.

Combining Steps 1--5 and using $N c_n = n$, with probability at least $1-\frac{C}{d}$,
\[
\norm{\thran - \btheta^*}_2 \leq \frac{\norm{\nabla L_n(\btheta^*)}_2}{\lambda_{\min}(\nabla^2 L_n(\tilde \btheta))} \lesssim \frac{M_n\sqrt{c_n\delta\, d \log d/N}}{c_n\delta} = M_n\sqrt{\frac{d\log d}{n\delta}}.
\]
\end{proof}

\begin{proof}[\textbf{\upshape Proof of Corollary \ref{cor: random thm for gaussian}}]
Under the model of Corollary \ref{cor: random thm for gaussian}, Bayes' formula gives
\[
\log\frac{f_1(\bx)}{f_0(\bx)} = (\bmu_1 - \bmu_0)^T\Sigma^{-1}\bx - \frac{1}{2}\left(\bmu_1^T\Sigma^{-1}\bmu_1 - \bmu_0^T\Sigma^{-1}\bmu_0\right),
\]
so the logistic model holds with $\bbeta^*$ and $\alpha^*$ as displayed in the corollary. Since $\bmu_0, \bmu_1$ are bounded with $\norm{\bmu_1 - \bmu_0}_2 \geq c$ and the eigenvalues of $\Sigma$ lie in $[c_0, C_0]$, we have $\norm{\bbeta^*}_2 \asymp 1$ and $\alpha^* = \log\delta + O(1)$, which implies Assumption \ref{ass: par rate}. For any unit vector $\bv \in \RR^{d+1}$, $\bv^T\tilde\bX$ is Gaussian under $Y=1$ with bounded mean and variance, so Assumption \ref{ass: moments} holds as well. Assumption \ref{ass: coor bound} fails for Gaussian covariates, so we replace it by a truncation argument and otherwise follow the proof of Lemma \ref{thm: para bound for random}.

Let $M_n = C\sqrt{\log n}$ for a constant $C > 0$ to be chosen, and define
\[
\mathcal{E}_i = \big\{\|\bX_i\|_\infty \leq M_n\big\}, \quad \mathcal{E} = \bigcap_{i:\, R_i = 1} \mathcal{E}_i,
\]
i.e., $\mathcal{E}$ is the event that all labeled observations satisfy the coordinate bound. Each coordinate $X_{ij}$ is a two-component Gaussian mixture with bounded means and variances at most $C_0$, so $\PP(|X_{ij}| > M_n) \leq 2e^{-cC^2\log n}$ for $n$ large. Since $R_i$ is independent of $\bX_i$, a union bound gives
\[
\PP(\mathcal{E}^c) \leq \sum_{i=1}^N \PP\big(R_i = 1,\, \|\bX_i\|_\infty > M_n\big) = N c_n\, \PP(\|\bX\|_\infty > M_n) \leq 2nd \, e^{-cC^2 \log n} = 2d \, n^{1 - cC^2} \leq \frac{1}{d}
\]
for $C$ large enough.

\medskip\noindent\textit{Step 1 (Gradient).}
Define $Z_{ij} = \epsilon_i X_{ij} R_i \cdot \mathbf{1}(\mathcal{E}_i)$, where $\epsilon_i = Y_i - p_{\btheta^*}(\bX_i)$. Since each $Z_{ij}$ depends only on $(\bX_i, Y_i, R_i)$, the collection $\{Z_{ij}\}_{i=1}^N$ is i.i.d.\ with $|Z_{ij}| \leq M_n$ and $\EE[Z_{ij}] = 0$ (since $\EE[\epsilon_i \mid \bX_i, R_i] = 0$ and $\mathbf{1}(\mathcal{E}_i)$ is $\bX_i$-measurable). Moreover,
\[
\mathrm{Var}(Z_{ij}) \leq \EE[\epsilon_i^2 X_{ij}^2 R_i \mathbf{1}(\mathcal{E}_i)] \leq c_n M_n^2 \, \delta.
\]
On $\mathcal{E}$, $Z_{ij} = \epsilon_i X_{ij} R_i$ for all $i$, so by event inclusion,
\[
\Big\{\|\nabla L_n(\btheta^*)\|_\infty > t\Big\} \cap \mathcal{E} \subseteq \bigcup_{j=0}^d \Big\{\Big|\frac{1}{N}\sum_{i=1}^N Z_{ij}\Big| > t\Big\},
\]
and thus,
\begin{align*}
    \PP\big(\|\nabla L_n(\btheta^*)\|_\infty > t\big) & \leq \PP\Big(\Big\{\|\nabla L_n(\btheta^*)\|_\infty > t\Big\} \cap \mathcal{E} \Big) + \PP\Big(\Big\{\|\nabla L_n(\btheta^*)\|_\infty > t\Big\} \cap \mathcal{E}^c \Big)\\
    &\leq \sum_{j=0}^d \PP\Big(\Big|\frac{1}{N}\sum_{i=1}^N Z_{ij}\Big| > t\Big) + \PP(\mathcal{E}^c).
\end{align*}
The first term is bounded by Bernstein's inequality as in Step 1 of the proof of Lemma \ref{thm: para bound for random}, yielding
\[
\|\nabla L_n(\btheta^*)\|_2 \leq C' M_n \sqrt{\frac{c_n \delta \, d \log d}{N}}
\]
with probability at least $1 - 1/d$. Together with $\PP(\mathcal{E}^c) \leq 1/d$, the gradient bound holds with probability at least $1 - 2/d$.

\medskip\noindent\textit{Step 2 (Population Hessian).}
The lower bound $\lambda_{\min}(H^*) \geq C_1 \delta$ follows from the same argument as in Step 2 of the proof of Lemma \ref{thm: para bound for random}, which uses only the moment and parameter conditions verified above and not the boundedness of the covariates.

\medskip\noindent\textit{Step 3 (Concentration).}
Define $\bS_i = w_{\btheta^*}(\bX_i) \tilde{\bX}_i \tilde{\bX}_i^T R_i$ and $\bS_i' = \bS_i \cdot \mathbf{1}(\mathcal{E}_i)$. Then $\{\bS_i'\}$ are i.i.d.\ with $\|\bS_i'\|_{\mathrm{op}} \leq C' d M_n^2$. On $\mathcal{E}$, $\bS_i' = \bS_i$, so
\[
\nabla^2 L_n(\btheta^*) - c_n H^* = \frac{1}{N}\sum_{i=1}^N (\bS_i' - \EE \bS_i') + (\EE \bS_i' - \EE \bS_i).
\]
The bias term satisfies
\[
\|\EE\bS_i - \EE\bS_i'\|_{\mathrm{op}} = \|\EE[\bS_i \cdot \mathbf{1}(\mathcal{E}_i^c)]\|_{\mathrm{op}} \leq c_n \sqrt{\EE[\|\tilde{\bX}\|^4]} \cdot \sqrt{\PP(\mathcal{E}_i^c)} \lesssim c_n\, d \cdot n^{-cC^2/2},
\]
which is negligible compared to $t = C_1 c_n\delta/2$ for $C$ large enough.
The centered term $\big\|\frac{1}{N}\sum_{i=1}^N (\bS_i' - \EE\bS_i')\big\|_{\mathrm{op}}$ is bounded by Matrix Bernstein (Lemma \ref{lem: matrix bernstein}) as in Step 3 of the proof of Lemma \ref{thm: para bound for random}, since $\{\bS_i'\}$ are i.i.d.\ with the same variance and boundedness parameters. On $\mathcal{E}$, $\bS_i' = \bS_i$ for all $i$, so by event inclusion,
\[
\PP\Big(\big\|\nabla^2 L_n(\btheta^*) - c_n H^*\big\|_{\mathrm{op}} > t\Big) \leq \PP\bigg(\bigg\|\frac{1}{N}\sum_{i=1}^N (\bS_i' - \EE\bS_i')\bigg\|_{\mathrm{op}} > t - \|\EE\bS_i - \EE\bS_i'\|_{\mathrm{op}}\bigg) + \PP(\mathcal{E}^c).
\]
Since the bias is negligible, taking $t = C_1 c_n\delta/2$ gives $\big\|\nabla^2 L_n(\btheta^*) - c_n H^*\big\|_{\mathrm{op}} \leq C_1 c_n\delta/2$ with probability at least $1 - 2/d$.

\medskip\noindent\textit{Step 4 (Perturbation).}
For $\btheta \in B(\btheta^*, r)$, the pointwise bound
\[
|w_{\btheta}(\bX_i) - w_{\btheta^*}(\bX_i)| \lesssim p_{\btheta^*}(\bX_i) \cdot r\sqrt{d} \, M_n
\]
holds on $\mathcal{E}$ for all $i$ with $R_i = 1$, by the same mean value theorem argument as in Step 4 of the proof of Lemma \ref{thm: para bound for random}. This gives, on $\mathcal{E}$,
\begin{equation}\label{ineq: perturb random}
    \|\nabla^2 L_n(\btheta) - \nabla^2 L_n(\btheta^*)\|_{\mathrm{op}} \lesssim r\sqrt{d} \, M_n \cdot \Big\|\frac{1}{N}\sum_{i=1}^N p_{\btheta^*}(\bX_i) \tilde{\bX}_i \tilde{\bX}_i^T R_i \Big\|_{\mathrm{op}}.
\end{equation}
Define $A_i = p_{\btheta^*}(\bX_i) \tilde{\bX}_i \tilde{\bX}_i^T R_i$ and $A_i' = A_i \cdot \mathbf{1}(\mathcal{E}_i)$. On $\mathcal{E}$, $A_i' = A_i$. Since each $A_i'$ depends only on $(\bX_i, R_i)$, the collection $\{A_i'\}_{i=1}^N$ is i.i.d.\ with $\|A_i'\|_{\mathrm{op}} \leq dM_n^2$. By the triangle inequality,
\begin{equation}\label{eq: sum of Ai'}
    \bigg\|\frac{1}{N}\sum_{i=1}^N A_i'\bigg\|_{\mathrm{op}} \leq \bigg\|\frac{1}{N}\sum_{i=1}^N (A_i' - \EE A_i')\bigg\|_{\mathrm{op}} + \|\EE A_i'\|_{\mathrm{op}}.
\end{equation}
For the expectation term in (\ref{eq: sum of Ai'}),
\[
\|\EE A_i'\|_{\mathrm{op}} \leq \|\EE A_i\|_{\mathrm{op}} + \big\|\EE\big[A_i\mathbf{1}(\mathcal{E}_i^c)\big]\big\|_{\mathrm{op}}.
\]
The first part satisfies $\|\EE A_i\|_{\mathrm{op}} \lesssim c_n\delta$ as shown in (\ref{eq: EAi}). For the second part, using $\|A_i\|_{\mathrm{op}} \leq \|\tilde{\bX}_i\|^2 R_i$, the independence of $R_i$ and $\bX_i$, and the Cauchy--Schwarz inequality,
\[
\big\|\EE\big[A_i\mathbf{1}(\mathcal{E}_i^c)\big]\big\|_{\mathrm{op}} \leq c_n \EE\big[\|\tilde{\bX}\|^2 \mathbf{1}(\|\bX\|_\infty > M_n)\big] \leq c_n \sqrt{\EE[\|\tilde{\bX}\|^4]} \cdot \sqrt{\PP(\|\bX\|_\infty > M_n)}.
\]
Under the model of Corollary \ref{cor: random thm for gaussian}, $\EE[\|\tilde{\bX}\|^4] \lesssim d^2$. For Gaussian $\bX$, $\PP(\|\bX\|_\infty > M_n) \leq 2d\,e^{-cC^2\log n} = 2d\,n^{-cC^2}$. Taking $C$ large enough so that $cC^2 > 4$, this gives $\big\|\EE\big[A_i\mathbf{1}(\mathcal{E}_i^c)\big]\big\|_{\mathrm{op}} \lesssim c_n\, d \cdot n^{-cC^2/2} \ll c_n\delta$, where the last inequality uses $\delta \gtrsim d^2 M_n^4 \log d / n$. Therefore $\|\EE A_i'\|_{\mathrm{op}} \lesssim c_n\delta$.

For the centered term in (\ref{eq: sum of Ai'}), Matrix Bernstein (Lemma \ref{lem: matrix bernstein}) with operator bound $L = 2dM_n^2$ and variance bound $v(A_i') \leq v(A_i) \leq n\delta d^2 M_n^4$ (computed as in (\ref{eq: E Ai^2})) gives, under condition $n\delta \gtrsim d^2 M_n^4 \log d$,
\[
\PP\bigg(\bigg\|\frac{1}{N}\sum_{i=1}^N (A_i' - \EE A_i')\bigg\|_{\mathrm{op}} > C''c_n\delta\bigg) \leq \frac{1}{d}.
\]
Define $\mathcal{F} = \Big\{\big\|\frac{1}{N}\sum_{i=1}^N A_i'\big\|_{\mathrm{op}} \leq C'''c_n\delta\Big\}$, so that $\PP(\mathcal{F}^c) \leq 1/d$.

Since $A_i' = A_i$ on $\mathcal{E}$, equation \eqref{ineq: perturb random} gives, on $\mathcal{E} \cap \mathcal{F}$,
\[
\big\|\nabla^2 L_n(\btheta) - \nabla^2 L_n(\btheta^*)\big\|_{\mathrm{op}} \leq C_2\, r\sqrt{d}\,M_n\,c_n\delta
\]
for some constant $C_2 > 0$. By event inclusion,
\[
\PP\Big(\big\|\nabla^2 L_n(\btheta) - \nabla^2 L_n(\btheta^*)\big\|_{\mathrm{op}} > C_2\, r\sqrt{d}\,M_n\,c_n\delta\Big) \leq \PP(\mathcal{E}^c) + \PP(\mathcal{F}^c) \leq \frac{2}{d}.
\]

\medskip\noindent\textit{Step 5 (Localization).}
This step is the same as Step 5 in the proof of Lemma \ref{thm: para bound for random}. On the boundary $\{\btheta : \|\btheta - \btheta^*\|_2 = r_0\}$, the strong convexity bound gives $L_n(\btheta) > L_n(\btheta^*)$, which contradicts $\thran \notin B(\btheta^*, r_0)$ by convexity of $L_n$. Therefore $\thran \in B(\btheta^*, r_0)$ and
\[
\|\thran - \btheta^*\|_2 \leq \frac{\|\nabla L_n(\btheta^*)\|_2}{\lambda_{\min}(\nabla^2 L_n(\tilde{\btheta}))} \lesssim \frac{M_n\sqrt{c_n\delta\,d\log d / N}}{c_n\delta} = M_n\sqrt{\frac{d\log d}{n\delta}}
\]
with probability at least $1 - C/d$. Substituting $M_n = C\sqrt{\log n}$ yields the stated rate.
\end{proof}

\begin{proof}[\textbf{\upshape Proof of Proposition \ref{prop: adaptive}}]
We follow the proof of Theorem \ref{thm: para bound for active}, with the key modification being that the sampling indicator $R_i = \Rada_i$ now includes contributions from both $S$ and $S^c$. As in Step 0 of that proof, $P_S > 0$ under the condition $r_1 \sqrt{dM_n^2} \lesssim b$, so that the sampling probabilities in Algorithm \ref{algo: adaptive} are well defined. Without loss of generality, we assume $P_S \le 1/2$ and $\kappa_{\delta,b} < 1$, both of which hold automatically when $\delta$ is sufficiently small. For example, under the Gaussian model with a fixed bandwidth $b$, $\log P_S \asymp -(\log \tfrac{1}{\delta})^2$ and $\kappa_{\delta,b} \asymp (\log \tfrac{1}{\delta})^{-4}$. We prove only the case $N_2 P_S < n_2$, since when $N_2 P_S \geq n_2$ no data is drawn from $S^c$ and Algorithm \ref{algo: adaptive} reduces to Algorithm \ref{algo: active}, for which Theorem \ref{thm: para bound for active} applies directly.
When $N_2 P_S < n_2$, in Algorithm \ref{algo: adaptive}, the sampling probability is
\[
\PP(R_i = 1 \mid \bX_i, \hat\btheta_1) = \,\mathbf{1}(\bX_i \in S) + c'_{n,2}\,\mathbf{1}(\bX_i \in S^c),
\]
where $c_{n,2} = 1$ and $c'_{n,2} = \frac{n_2 - N_2 P_S}{N_2(1-P_S)}$, and the negative log-likelihood function is
\[
L_{N_2}^{D_2}(\btheta) = -\frac{1}{N_2}\sum_{\bX_i \in D_2}\bigl[Y_i \btheta^T \tilde \bX_i - \log(1+e^{\btheta^T \tilde \bX_i})\bigr]R_i.
\]
Since $\thada$ minimizes $L_{N_2}^{D_2}(\btheta)$, by the same argument as in the proof of Theorem \ref{thm: para bound for active}, we have
\[
\|\thada - \btheta^*\|_2 \le \frac{\|\nabla L_{N_2}^{D_2}(\btheta^*)\|_2}{\lambda_{\min}(\nabla^2 L_{N_2}^{D_2}(\tilde\btheta))},
\]
where $\tilde\btheta = t\thada + (1-t)\btheta^*$ for some $t \in [0,1]$. It remains to upper bound the gradient and lower bound the smallest eigenvalue of the Hessian.

\medskip\noindent\textit{Step 1 (Gradient).} By definition,
\[
\nabla L_{N_2}^{D_2}(\btheta) = -\frac{1}{N_2} \sum_{\bX_i \in D_2} (Y_i - p_{\btheta}(\bX_i)) \tilde\bX_i R_i.
\]
Denote $\epsilon_i = Y_i - p_{\btheta^*}(\bX_i)$. Apply the same argument, we still have $\EE[\epsilon_i \mid \bX_i] = 0$, $\Var(\epsilon_i \mid \bX_i) = p_{\btheta^*}(\bX_i)(1 - p_{\btheta^*}(\bX_i))$, $|\epsilon_i X_{ij} R_i| \leq M_n$, $\EE[\epsilon_i X_{ij} R_i \mid \hat\btheta_1] = 0$ and 
\begin{align*}
\Var(\epsilon_i X_{ij}R_i \mid \hat\btheta_1) &= \EE(\epsilon_i^2 X_{ij}^2 R_i \mid \hat\btheta_1) = \EE[\EE(\epsilon_i^2 X_{ij}^2 R_i \mid \bX_i, \hat\btheta_1) \mid \hat\btheta_1] \\
&=\EE[p_{\btheta^*}(\bX_i) (1-p_{\btheta^*}(\bX_i))X_{ij}^2 (\ind(\bX_i \in S) + c_{n,2}' \ind(\bX_i \in S^c)) \mid \hat\btheta_1]\\
&\leq M_n^2 P_S + c_{n,2}' M_n^2 \EE[p_{\btheta^*}(\bX_i)\ind(\bX_i \in S^c)]\\
&\leq M_n^2 (P_S + c_{n,2}' \delta) = M_n^2 (P_S + \frac{n_2 - N_2 P_S}{N_2(1-P_S)}\delta)\\
&\lesssim M_n^2(P_S + \frac{n_2 - N_2 P_S}{N_2} \delta) = \frac{M_n^2}{N_2}(N_2 P_S + (n_2 - N_2 P_S)\delta) \asymp\frac{M_n^2}{N_2}(N_2 P_S + n_2 \delta),
\end{align*}
where the last inequality is due to $P_S \leq \frac{1}{2}$.
By Bernstein's inequality, we have
\[
\PP(|\frac{1}{N_2} \sum_{\bX_i \in D_2} \epsilon_i X_{ij} R_i| > t \mid \hat\btheta_1) \leq 2 \exp\left(- \frac{\frac{1}{2}N_2 t^2}{C \frac{M_n^2}{N_2}(N_2 P_S + n_2 \delta) + \frac{1}{3}M_nt} \right).
\]
Let $t = C' M_n \sqrt{\frac{(N_2P_S + n_2 \delta)\log{d}}{N_2^2}}$, we have $\left[|\frac{1}{N_2} \sum_{\bX_i \in D_2} \epsilon_i X_{ij} R_i| \mid \hat\btheta_1\right] \leq C' M_n\sqrt{\frac{(N_2P_S + n_2\delta) \log d}{N_2^2}}$ with probability greater than $1-\frac{1}{d^2}$.  Thus, union bound gives
\begin{equation}\label{ineq: gradient bound adaptive budget}
    \norm{\nabla L_{N_2}^{D_2}(\btheta^*)}_2 \leq \sqrt{d+1} \norm{\nabla L_{N_2}^{D_2}(\btheta^*)}_\infty \leq C'M_n \sqrt{\frac{(N_2 P_S + n_2\delta) d\log d}{N_2^2}}
\end{equation} holds with probability at least $1-\frac{1}{d}$, conditional on $\hat\btheta_1$. 

\medskip\noindent\textit{Step 2 (Population Hessian).} As in (\ref{eq: Hessian decomposition active}), we decompose the Hessian matrix into the following three terms:
\begin{equation}\label{eq: Hessian decomposition adaptive budget}
    \nabla^2 L_{N_2}^{D_2}(\tilde\btheta) = H_A^* + (\nabla^2 L_{N_2}^{D_2}(\btheta^*) - H_A^*) + (\nabla^2 L_{N_2}^{D_2}(\tilde\btheta) - \nabla^2 L_{N_2}^{D_2}(\btheta^*)),
\end{equation}
where $H_A^* = \EE[p_{\btheta^*}(\bX)(1-p_{\btheta^*}(\bX)) \tilde \bX \tilde \bX^T R\mid \hat\btheta_1]$ is the population Hessian matrix. Define $H_1^* = \EE[p_{\btheta^*}(\bX)(1-p_{\btheta^*}(\bX)) \tilde \bX \tilde \bX^T \ind(\bX \in S)\mid \hat\btheta_1]$, $H_2^* = \EE[p_{\btheta^*}(\bX)(1-p_{\btheta^*}(\bX)) \tilde \bX \tilde \bX^T \ind(\bX \in S^c)\mid \hat\btheta_1]$ and $H^* = H_1^*+H_2^*$, then
\begin{align*}
    H_A^* &= \EE[p_{\btheta^*}(\bX)(1-p_{\btheta^*}(\bX)) \tilde \bX \tilde \bX^T R\mid \hat\btheta_1] \\
    &= \EE\left[ \EE(p_{\btheta^*}(\bX)(1-p_{\btheta^*}(\bX)) \tilde \bX \tilde \bX^T R \mid \bX, \hat\btheta_1 )\mid \hat\btheta_1\right] = H_1^* + c_{n,2}' H_2^*.
\end{align*}
Assumption \ref{ass: RSC} gives $\lambda_{\min}(H_1^*) \gtrsim P_S \kappa_{\delta,b}$.
Recall in (\ref{eq: pop hessian C1}), we have shown that $\lambda_{\min}(H^*) \gtrsim \delta$. Therefore,
\begin{equation}\label{ineq: lower bound HA* 1}
    \lambda_{\min}(H_A^*) = \lambda_{\min}(H_1^* + c_{n,2}'H_2^*) \geq \lambda_{\min}(H_1^*) \gtrsim P_S \kappa_{\delta,b}
\end{equation}
Also,
\begin{equation}\label{ineq: lower bound HA* 2}
    \lambda_{\min}(H_A^*) = \lambda_{\min}(c_{n,2}'H^*+(1-c_{n,2}')H_1^*) \geq \lambda_{\min}(c_{n,2}' H^*) \geq C_1 c_{n,2}' \delta.
\end{equation}
Combining (\ref{ineq: lower bound HA* 1}) and (\ref{ineq: lower bound HA* 2}), we obtain
\begin{align*}
    \lambda_{\min}(H_A^*) &\gtrsim P_S \kappa_{\delta,b} + c_{n,2}' \delta \geq \kappa_{\delta,b}(P_S + c_{n,2}' \delta) = \frac{\kappa_{\delta,b}}{N_2}(N_2 P_S + \frac{n_2 - N_2 P_S}{1-P_S}\delta)\\
    &\geq \frac{\kappa_{\delta,b}}{N_2}(N_2 P_S + (n_2 - N_2 P_S)\delta) \asymp \frac{\kappa_{\delta,b}}{N_2}(N_2 P_S + n_2 \delta).
\end{align*}
Thus, we get 
\begin{equation}\label{ineq: lower bound for HA*}
    \lambda_{\min}(H_A^*) \geq C \frac{\kappa_{\delta,b}}{N_2}(N_2 P_S + n_2 \delta)
\end{equation}
for some constant $C > 0$.

\medskip\noindent\textit{Step 3 (Concentration).} By definition,
\[
\nabla^2 L_{N_2}^{D_2}(\btheta^*) - H_A^* = \frac{1}{N_2}\sum_{\bX_i \in D_2} \big[w_{\btheta^*}(\bX_i)\tilde \bX_i \tilde\bX_i^T R_i - \EE(w_{\btheta^*}(\bX)\tilde \bX \tilde\bX^TR_i) \big],
\]
where $w_{\btheta^*}(\bx) = p_{\btheta^*}(\bx)(1-p_{\btheta^*}(\bx))$. Denote $\bS_i = w_{\btheta^*}(\bX_i)\tilde \bX_i \tilde\bX_i^TR_i$ and $\bZ = \sum_{\bX_i \in D_2} (\bS_i - \EE \bS_i)$. As in Step 3 of the proof of Theorem \ref{thm: para bound for active}, $\norm{\bS_i - \EE \bS_i}_{op} \leq C'dM_n^2$ and $v(\bZ \mid \hat\btheta_1) \leq N_2 \bnorm{\EE[\bS_i^2 \mid \hat\btheta_1]}_{op}$. We obtain
\begin{align*}
    v(\bZ \mid \hat\btheta_1) &\leq N_2\left\| \EE\left[\left(w_{\btheta^*}(\bX)\tilde \bX \tilde\bX^T R_i\right)^2 \mid \hat\btheta_1\right] \right\|_{op} = N_2\left\|\EE\left[ w^2_{\btheta^*}(\bX) \norm{\tilde\bX}_2^2 \tilde\bX \tilde\bX^TR_i \mid \hat\btheta_1 \right]\right\|\\
    &= N_2 \left\| \EE\left[ \EE\left(w^2_{\btheta^*}(\bX) \norm{\tilde\bX}_2^2 \tilde\bX \tilde\bX^TR_i\mid \hat\btheta_1, \bX_i \right) \mid \hat\btheta_1 \right] \right\|\\
    &= N_2 \left\|\EE\left[w^2_{\btheta^*}(\bX) \norm{\tilde\bX}_2^2 \tilde\bX \tilde\bX^T (\ind(\bX \in S) + c_{n,2}' \ind(\bX \in S^c)) \mid \hat\btheta_1\right] \right\|\\
    &\leq N_2 d^2 M_n^4 \EE[p_{\btheta^*}(\bX)(\ind(\bX \in S) + c_{n,2}' \ind(\bX \in S^c))]\\
    &\leq N_2 d^2 M_n^4(P_S + c_{n,2}'\delta) \lesssim d^2 M_n^4[N_2 P_S + n_2 \delta].
\end{align*}
By Lemma \ref{lem: matrix bernstein}, we have
\[
\PP(|\frac{1}{N_2}\sum_{\bX_i \in D_2} \bS_i - \EE\bS_i| > t\mid \hat\btheta_1) \leq 2(d+1) \exp\left(- \frac{\frac{1}{2}N_2^2 t^2}{C'' d^2M_n^4(N_2 P_S + n_2 \delta) + \frac{C'}{3}dM_n^2N_2 t} \right).
\]
Let $C$ be the constant in (\ref{ineq: lower bound for HA*}) and $t = \frac{C \kappa_{\delta, b}}{2N_2}(N_2P_S + n_2 \delta)$. Under condition $N_2 P_S + n_2\delta \gtrsim \frac{d^2 M_n^4 \log d}{\kappa_{\delta,b}^2}$, we obtain
\begin{equation}\label{ineq: sample hessian - pop hessian HA*}
    \norm{\nabla^2 L_{N_2}^{D_2}(\btheta^*) - H_{A}^*}_{op} \leq \frac{C \kappa_{\delta,b}}{2N_2}(N_2 P_S + n_2\delta)
\end{equation}

\medskip\noindent\textit{Step 4 (Perturbation).} By the same argument as in Step 4 of the proof of Lemma \ref{thm: para bound for random}, see (\ref{ineq: w-w sharp}), we have
\[
|w_{\btheta}(\bX_i) - w_{\btheta^*}(\bX_i)| \lesssim p_{\btheta^*}(\bX_i) r \sqrt{d M_n^2}.
\]
As a result,
\begin{align*}
\norm{\nabla^2 L_{N_2}^{D_2}(\btheta) - \nabla^2 L_{N_2}^{D_2}(\btheta^*)}_{op} &\lesssim r \sqrt{d M_n^2} \bnorm{\frac{1}{N_2} \sum_{\bX_i \in D_2} p_{\btheta^*}(\bX_i)\tilde\bX_i \tilde\bX_i^T R_i}_{op}\\
&\leq \frac{r(dM_n^2)^{\frac{3}{2}}}{N_2} \sum_{\bX_i \in D_2} p_{\btheta^*}(\bX_i) R_i.
\end{align*}
Since $\EE[p_{\btheta^*}(\bX)R] = \EE[p_{\btheta^*}(\bX)\ind(\bX \in S) + p_{\btheta^*}(\bX)c_{n,2}' \ind(\bX \in S^c)] \leq P_S + c_{n,2}' \delta$, by Bernstein's inequality we have $\sum_{\bX_i \in D_2} p_{\btheta^*}(\bX_i) R_i \leq 2N_2(P_S + \delta c_{n,2}')$ holds with probability greater than $1-\frac{1}{d}$. Consequently,
\[
\norm{\nabla^2 L_{N_2}^{D_2}(\btheta) - \nabla^2 L_{N_2}^{D_2}(\btheta^*)}_{op} \lesssim \frac{r(dM_n^2)^{\frac{3}{2}}}{N_2}N_2(P_S + \delta c_{n,2}') \leq C'\frac{r(dM_n^2)^{\frac{3}{2}}}{N_2}(N_2 P_S + n_2 \delta).
\]
As a corollary, conditional on $\hat\btheta_1$, if we taking $r_0 = \frac{C \kappa_{\delta,b}}{4 C'(dM_n^2)^{\frac{3}{2}}}$, then for any $\btheta \in B(\btheta^*, r_0)$,
\begin{align}\label{eq: cor of sample hessian adaptive budget}
\lambda_{\min}(\nabla^2 L_{N_2}^{D_2}(\btheta)) &\geq \lambda_{\min}(H_A^*) - \bnorm{\nabla^2 L_{N_2}^{D_2}(\btheta^*) - H_A^*}_{op} - \bnorm{\nabla^2 L_{N_2}^{D_2}(\btheta) - \nabla^2 L_{N_2}^{D_2}(\btheta^*)}_{op}\\
&= \frac{C \kappa_{\delta,b}(N_2 P_S + n_2 \delta)}{4N_2}
\end{align}
holds with probability greater than $1 - \frac{2}{d}$, where $C$ is the same constant as (\ref{ineq: lower bound for HA*}).

\medskip\noindent\textit{Step 5 (Localization).} This step is the same as Step 5 in the proof of Theorem \ref{thm: para bound for active}, with $a' = \frac{C \kappa_{\delta,b}(N_2 P_S + n_2\delta)}{4N_2}$, the radius $r_0$ above, and the gradient bound from Step 1. Under the condition $N_2 P_S + n_2\delta \gtrsim \frac{d^4 M_n^8 \log d}{\kappa_{\delta,b}^4}$, we have $\thada \in B(\btheta^*, r_0)$, and thus $\tilde\btheta \in B(\btheta^*, r_0)$.

Combining Steps 1--5, we conclude that, conditional on $\hat\btheta_1$, if $N_2 P_S + n_2\delta \gtrsim \frac{d^4M_n^8 \log d}{\kappa_{\delta,b}^4}$, then with probability greater than $1-\frac{C}{d}$, 
\[
    \norm{\thada - \btheta^*}_2 \leq \frac{\norm{\nabla L_{N_2}^{D_2}(\btheta^*)}_2}{\lambda_{\min}(\nabla^2 L_{N_2}^{D_2}(\tilde\btheta))} \lesssim \frac{M_n \sqrt{\frac{d\log d}{N_2^2}(N_2 P_S + n_2\delta)}}{\frac{C \kappa_{\delta,b}}{4N_2}(N_2 P_S + n_2\delta)} \asymp \frac{M_n}{\kappa_{\delta,b}} \sqrt{\frac{d\log d}{N_2 P_S + n_2\delta}}.
\]
\end{proof}

\begin{proof}[\textbf{\upshape Proof of Theorem \ref{thm: lower-bound}}]
The proof consists of the following two steps.

\begin{itemize}
\item For any sampling scheme $Q \in \mathcal Q_n(\mathcal P(\btheta_0, r), \rho^+_{\delta}, \bar P)$, construct a set of hypotheses $\mathcal H = \{\btheta_j\}_{j=0}^{M}$ such that $P_{\btheta_j} \in \mathcal P(\btheta_0, r)$ for all $j$.

\item Apply Theorem 2.7 in \cite{Tsybakov2008Introduction} by checking the following two conditions:
    \begin{enumerate}
    \item $\mathrm{KL}(f_j \,\|\, f_0) \le \gamma \log |\mathcal H|$ for some $\gamma \in (0, 1/8)$, where $\mathrm{KL}(f_j \,\|\, f_0)$ is the Kullback--Leibler divergence between the probability measures $f_j$ and $f_0$, and $f_j$ is the probability measure of the observed data $\{O_i\}_{i=1}^{N}$ under hypothesis $\btheta_j$ and the sampling scheme $Q$;
    
    \item for all $j \ne k$, $\|\btheta_j - \btheta_k\|_2 \ge 2t$, where $t \asymp \big( d / (\rho^+_{\delta}\, \{ n \wedge (N \bar P + n\delta) \}) \big)^{1/2}$.
\end{enumerate}
\end{itemize}

We construct the hypotheses as follows. By the Varshamov--Gilbert bound (Lemma 2.9 in \cite{Tsybakov2008Introduction}), there exist $\bomega_0 = \mathbf{0},\, \bomega_1, \dots, \bomega_M \in \{0,1\}^d$
such that
\begin{equation}\label{eq: def of omega}
  M \ge 2^{d/8}
  \qquad \text{and} \qquad
  \rho_H(\bomega_j, \bomega_k) \ge \frac{d}{8}
  \quad \text{for all } 0 \le j < k \le M,
\end{equation}
where $\rho_H(\bomega_j, \bomega_k) := \sum_{l=1}^{d}
\ind\{\omega_{jl} \ne \omega_{kl}\}$ denotes the Hamming distance. Recall that $\btheta_0 = (\alpha_0, \bbeta_0^T)^T$ is the parameter of the Gaussian model $P_{\btheta_0}$ and $f$ is the marginal density of $\bX$, where
\[
    \bbeta_0 = \Sigma^{-1}(\bmu_1 - \bmu_0), \qquad \alpha_0 = \log\frac{\delta}{1-\delta} - \frac{1}{2}\left(\bmu_1^T\Sigma^{-1}\bmu_1 - \bmu_0^T\Sigma^{-1}\bmu_0\right).
\]
Throughout the proof, for $\btheta \in \RR^{d+1}$, $P_{\btheta}$ denotes the joint distribution of $(\bX, Y)$ under which $\bX$ has density $f$ and $Y$ given $\bX$ follows the logistic model with parameter $\btheta$. With this notation, $\mathcal P(\btheta_0, r) = \{P_{\btheta} : \norm{\btheta - \btheta_0}_2 \leq r\} \cap \mathcal P$. For each $j \in \{0, \dots, M\}$, define
\[
\btheta_j = \begin{pmatrix}
    \alpha_0\\
    \bbeta_j
\end{pmatrix}, \; \bbeta_j = \bbeta_0 + \frac{\epsilon}{\sqrt{d}}\bomega_j,
\]
where $\epsilon = c\sqrt{\frac{d}{\rho^+_\delta \{ n \wedge (N \bar P + n\delta) \}}}$ and $c > 0$ is a sufficiently small constant. Since $\bomega_0 = \mathbf{0}$, the hypothesis with $j = 0$ is $\btheta_0$ itself. Since $\norm{\btheta_j - \btheta_0}_2 = \frac{\epsilon}{\sqrt{d}} \norm{\bomega_j}_2 \leq \epsilon$ and $\epsilon \leq r$ when $c$ is sufficiently small by the condition on $r$, we have $\norm{\btheta_j - \btheta_0}_2 \leq r$. In addition, the sample size condition implies $\frac{d}{\rho^+_\delta \{ n \wedge (N \bar P + n\delta) \}} \lesssim 1$, so that $\epsilon \leq c_1$ when $c$ is sufficiently small, where $c_1$ is the constant in Lemma \ref{lem: local class}. Hence $P_{\btheta_j} \in \mathcal P$ by Lemma \ref{lem: local class}, and thus $P_{\btheta_j} \in \mathcal P(\btheta_0, r)$ for all $j$. For each hypothesis $j \in \{0, \dots, M\}$, the data are generated as follows: the covariates $\{\bX_i\}_{i=1}^N$ are i.i.d.\ from the marginal density $f$, and the labels are generated from the logistic model
\[
  \PP_j(Y_i = 1 \mid \bX_i = \bx) = p_{\btheta_j}(\bx)
  = \sigma(\btheta_j^T \tilde\bx),
\]
while the sampling indicators $R_i$ are generated according to the given scheme $Q$, whose conditional distribution $\PP(R_i = 1 \mid \bX_1, \dots, \bX_N, \bar H_{i-1}) = Q_i$ does not depend on $j$ by conditions (a) and (b) in \eqref{eq: sampling class}. We denote by $f_j$ the joint distribution of the observed data $\{O_i\}_{i=1}^N$ under hypothesis $j$.

Now we check the K-L divergence condition. Recall that $O_i = (\bX_i, R_i, Y_i^{\ind\{R_i = 1\}})$, $\bar H_{i-1} = \{(R_k, Y_k^{\ind\{R_k = 1\}})\}_{k=1}^{i-1}$, and $f_j$ is the probability measure of the observed data $\{O_i\}_{i=1}^{N}$ under hypothesis $j$. We have
\begin{align*}
  f_j\big(\{O_i\}_{i=1}^{N}\big)
  &= f_j\big(\bX_1, \dots, \bX_N, \{(R_i, Y_i^{\ind\{R_i = 1\}})\}_{i=1}^{N}\big)\\
  &= f_j(\bX_1, \dots, \bX_N) \prod_{i=1}^{N} f_j\big(R_i, Y_i^{\ind\{R_i = 1\}} \mid \bX_1, \dots, \bX_N, \bar H_{i-1}\big)\\
  &= \prod_{i=1}^{N} f(\bX_i)\, \PP\big(R_i \mid \bX_1, \dots, \bX_N, \bar H_{i-1}\big)\, f_j\big(Y_i \mid \bX_1, \dots, \bX_N, \bar H_{i-1}\big)^{\ind\{R_i = 1\}}\\
  &= \prod_{i=1}^{N} f(\bX_i)\,
     \PP\big(R_i \mid \bX_1, \dots, \bX_N, \bar H_{i-1}\big)\,
     f_j(Y_i \mid \bX_i)^{\ind\{R_i = 1\}},
\end{align*}
where the last equality follows from conditions (a) and (b) in \eqref{eq: sampling class}. Note that only the last factor depends on the hypothesis $j$. Therefore, we have
\begin{align*}
  \mathrm{KL}(f_j \,\|\, f_0)
  &= \EE_j \left[\log \frac{\prod_{i=1}^N f(\bX_i) \PP(R_i \mid \bX_1, \dots, \bX_N, \bar H_{i-1}) f_j(Y_i \mid \bX_i)^{\ind\{R_i = 1\}}}{\prod_{i=1}^N f(\bX_i) \PP(R_i \mid \bX_1, \dots, \bX_N, \bar H_{i-1}) f_0(Y_i \mid \bX_i)^{\ind\{R_i = 1\}}} \right]\\
  &= \sum_{i=1}^N \EE_j \left[\ind\{R_i = 1\} \log \frac{f_j(Y_i \mid \bX_i)}{f_0(Y_i \mid \bX_i)}\right] \\
  &= \sum_{i=1}^N \EE_j \left[\EE_j\left(\ind\{R_i = 1\} \log \frac{f_j(Y_i \mid \bX_i)}{f_0(Y_i \mid \bX_i)} \mid \bX_1, \dots, \bX_N, \bar H_{i-1} \right)\right] \\
  &= \sum_{i=1}^N \EE_j \left[Q_i\, \EE_j\left(\log \frac{f_j(Y_i \mid \bX_i)}{f_0(Y_i \mid \bX_i)} \mid \bX_1, \dots, \bX_N, \bar H_{i-1} \right)\right] \\
  &= \sum_{i=1}^{N} \EE_j\Big[Q_i \EE_j \left[\log \frac{f_j(Y_i \mid \bX_i)}{f_0(Y_i \mid \bX_i)} \mid \bX_i \right]\Big],
\end{align*}
where the last two equalities follow from conditions (a) and (b) in \eqref{eq: sampling class}, and all expectations are taken with respect to $f_j$. Note that $\EE_j \left[\log \frac{f_j(Y_i \mid \bX_i)}{f_0(Y_i \mid \bX_i)} \mid \bX_i \right]$ is the K-L divergence between two Bernoulli distributions $f_j(Y_i \mid \bX_i)$ and $f_0(Y_i \mid \bX_i)$. Let $a = \btheta_0^T \tilde \bX_i,\; \Delta = (\bbeta_j - \bbeta_0)^T \bX_i$, so that $a + \Delta = \btheta_j^T \tilde \bX_i$. Define $L(t) = \log(1+e^t)$, then $L'(t) = \sigma(t)$ and $L''(t) = \sigma'(t) = \sigma(t)(1-\sigma(t))$. Therefore,
\begin{equation}
\begin{aligned}\label{eq: KL}
    \EE_j \left[\log \frac{f_j(Y_i \mid \bX_i)}{f_0(Y_i \mid \bX_i)} \mid \bX_i \right] &= \mathrm{KL}\Big(\mathrm{Ber}(\sigma(a+\Delta)) \,\|\, \mathrm{Ber}(\sigma(a))\Big)\\
    &= \sigma(a+\Delta) \log\frac{\sigma(a+\Delta)}{\sigma(a)} + (1-\sigma(a+\Delta)) \log\frac{1-\sigma(a+\Delta)}{1-\sigma(a)}\\
    &= \sigma(a+\Delta)\Big(a+\Delta - L(a+\Delta) - a + L(a)\Big) + (1-\sigma(a+\Delta))\Big(-L(a+\Delta) + L(a)\Big)\\
    &= \sigma(a+\Delta)\Delta - (L(a+\Delta) - L(a)).
\end{aligned}
\end{equation}
Apply Taylor's expansion,
\[
L(a+\Delta) - L(a) = L'(a)\Delta + \int_0^\Delta (\Delta-t) L''(a+t) \; dt.
\]
Thus,
\begin{equation}
\begin{aligned}
\eqref{eq: KL} &= \sigma(a+\Delta)\Delta - \sigma(a)\Delta - \int_0^\Delta (\Delta-t) \sigma'(a+t) \; dt\\
&=\int_0^\Delta \Delta\sigma'(a+t) \; dt - \int_0^\Delta (\Delta-t) \sigma'(a+t) \; dt\\
&=\int_0^\Delta t\sigma'(a+t) \; dt.
\end{aligned}
\end{equation}
Since $\bX_i$ is not bounded under the Gaussian design, $\Delta$ is not bounded either, and we split the K-L divergence according to whether $|\Delta| \leq 1$, that is,
\begin{equation}\label{eq: KL split}
\begin{aligned}
\mathrm{KL}(f_j \,\|\, f_0) &= \sum_{i=1}^N \EE_j\left[Q_i\, \ind\{|\Delta| \leq 1\} \int_0^\Delta t \sigma'(a+t) \; dt\right]\\
&\quad + \sum_{i=1}^N \EE_j\left[Q_i\, \ind\{|\Delta| > 1\} \int_0^\Delta t \sigma'(a+t) \; dt\right].
\end{aligned}
\end{equation}
For the first term in \eqref{eq: KL split}, we consider the cases $\Delta \geq 0$ and $\Delta < 0$ separately. When $\Delta \geq 0$, for any $t \in [0, \Delta]$, $\sigma'(a+t) = \sigma(a+t)(1-\sigma(a+t)) \leq \sigma(a+t)$. In addition,
\[
\frac{\sigma(a+t)}{\sigma(a)} = \frac{\frac{e^{a+t}}{1+e^{a+t}}}{\frac{e^a}{1+e^a}} = e^t \frac{1+e^a}{1+e^{a+t}} \leq e^t,
\]
which implies $\sigma'(a+t) \leq \sigma(a+t) \leq e^t \sigma(a) \leq e^\Delta \sigma(a)$ and thus
\[
\int_0^\Delta t \sigma'(a+t) \; dt \leq \int_0^\Delta t e^\Delta \sigma(a) \; dt = \frac{1}{2} \Delta^2 e^\Delta \sigma(a).
\]
When $\Delta < 0$, for any $t \in [\Delta, 0]$, $\sigma'(a+t) \leq \sigma(a+t) \leq \sigma(a)$, and thus
\[
\int_0^\Delta t \sigma'(a+t) \; dt = \int_\Delta^0 |t| \sigma'(a+t) \; dt \leq \frac{1}{2} \Delta^2 \sigma(a).
\]
Moreover, since $(\log \sigma(t))' = 1 - \sigma(t) \in (0, 1)$, we have $|\log \sigma(a) - \log \sigma(a+\Delta)| \leq |\Delta|$, and thus $\sigma(a) \leq e^{|\Delta|} \sigma(a+\Delta) = e^{|\Delta|} p_{\btheta_j}(\bX_i)$. Hence, in both cases,
\[
\ind\{|\Delta| \leq 1\} \int_0^\Delta t \sigma'(a+t) \; dt \leq \frac{1}{2} \Delta^2 e^{2|\Delta|} p_{\btheta_j}(\bX_i)\, \ind\{|\Delta| \leq 1\} \leq \frac{e^2}{2} \Delta^2 p_{\btheta_j}(\bX_i).
\]
Therefore, the first term in \eqref{eq: KL split} is at most
\begin{align*}
    \frac{e^2}{2}\sum_{i=1}^N \EE_j \left[Q_i \left((\bbeta_j-\bbeta_0)^T\bX_i\right)^2 p_{\btheta_j}(\bX_i) \right] &= \frac{e^2}{2} (\bbeta_j - \bbeta_0)^T \sum_{i=1}^N \EE_j[Q_i \bX_i \bX_i^T p_{\btheta_j}(\bX_i)] (\bbeta_j - \bbeta_0)\\
    &\lesssim \{ n \wedge (N \bar P + n \delta) \}\rho^+_\delta \norm{\bbeta_j - \bbeta_0}_2^2\\
    &= \{ n \wedge (N \bar P + n \delta) \}\rho^+_\delta \frac{\epsilon^2}{d} \norm{\bomega_j}_2^2\\
    &\leq \{ n \wedge (N \bar P + n \delta) \}\rho^+_\delta \epsilon^2 = c^2 d,
\end{align*}
where the first inequality follows from condition (d) at $\btheta_j$, which holds since $P_{\btheta_j} \in \mathcal P(\btheta_0, r)$ and $Q \in \mathcal Q_n(\mathcal P(\btheta_0, r), \rho^+_{\delta}, \bar P)$.

For the second term in \eqref{eq: KL split}, since $\sigma'(t) = \sigma(t)(1-\sigma(t)) \leq \frac{1}{4}$, we have
\[
\int_0^\Delta t \sigma'(a+t) \; dt \leq \int_0^\Delta \frac{t}{4} \; dt = \frac{\Delta^2}{8}.
\]
Together with $Q_i \leq 1$ and the Cauchy--Schwarz inequality, this gives
\begin{equation}\label{eq: KL tail}
\begin{aligned}
\sum_{i=1}^N \EE_j\left[Q_i\, \ind\{|\Delta| > 1\} \int_0^\Delta t \sigma'(a+t) \; dt\right] &\leq \frac{1}{8} \sum_{i=1}^N \EE_j\big[\Delta^2\, \ind\{|\Delta| > 1\}\big]\\
&\leq \frac{1}{8} \sum_{i=1}^N \big(\EE_j[\Delta^4]\big)^{1/2} \big(\PP_j(|\Delta| > 1)\big)^{1/2}.
\end{aligned}
\end{equation}
Under every hypothesis, $\bX_i$ has density $f$, which is the mixture of $N_d(\bmu_1, \Sigma)$ and $N_d(\bmu_0, \Sigma)$ with weights $\delta$ and $1 - \delta$. Hence the distribution of $\Delta = (\bbeta_j - \bbeta_0)^T\bX_i$ is the mixture of $N(m_1, s^2)$ and $N(m_0, s^2)$ with the same weights, where
\[
m_k = (\bbeta_j - \bbeta_0)^T\bmu_k, \qquad s^2 = (\bbeta_j - \bbeta_0)^T\Sigma(\bbeta_j - \bbeta_0), \qquad k = 0, 1.
\]
Since $\norm{\bbeta_j - \bbeta_0}_2 \leq \epsilon$ and $\norm{\bmu_k}_2$ and $\norm{\Sigma}_{op}$ are bounded,
\[
|m_k| \leq \norm{\bbeta_j - \bbeta_0}_2 \norm{\bmu_k}_2 \lesssim \epsilon, \qquad s^2 \leq \norm{\Sigma}_{op} \norm{\bbeta_j - \bbeta_0}_2^2 \lesssim \epsilon^2.
\]
Let $Z \sim N(0, 1)$. Then
\begin{align*}
\EE_j[\Delta^4] &= \delta \big(m_1^4 + 6 m_1^2 s^2 + 3 s^4\big) + (1 - \delta) \big(m_0^4 + 6 m_0^2 s^2 + 3 s^4\big) \lesssim \epsilon^4,\\
\PP_j(|\Delta| > 1) &\leq \max_{k = 0, 1} \PP(|m_k + s Z| > 1) \leq \PP\Big(|Z| > \frac{1}{2s}\Big) \leq 2\exp\Big(-\frac{1}{8 s^2}\Big),
\end{align*}
where the second inequality in the last line uses $|m_k| \leq 1/2$, which holds when $c$ is sufficiently small since $\epsilon \lesssim c$ under the sample size condition. Plugging these two bounds into \eqref{eq: KL tail}, the second term in \eqref{eq: KL split} is at most of order
\[
N \epsilon^2 \exp\Big(-\frac{1}{16 s^2}\Big) \leq \epsilon^2 \lesssim c^2 \leq c^2 d,
\]
where the first inequality holds when $c$ is sufficiently small, since $s^{-2} \gtrsim \epsilon^{-2} = \rho^+_\delta \{ n \wedge (N\bar P + n\delta) \}/(c^2 d) \gtrsim c^{-2}\log N$ under the condition $n \wedge (N\bar P + n\delta) \gtrsim \frac{d \log N}{\rho^+_\delta}$. Combining the two terms in \eqref{eq: KL split}, we obtain $\mathrm{KL}(f_j \,\|\, f_0) \lesssim c^2 d$, which is at most $\gamma \log M$ for some $\gamma \in (0, 1/8)$ when $c$ is sufficiently small, since $\log M \geq (d \log 2)/8$ by \eqref{eq: def of omega}.
Note that for any $0 \le j < k \le M$, by the Varshamov--Gilbert bound,
\[
  \|\btheta_j - \btheta_k\|_2
  = \|\bbeta_j - \bbeta_k\|_2
  = \frac{\epsilon}{\sqrt{d}}\,
    \sqrt{\rho_H(\bomega_j, \bomega_k)}
  \ge \frac{\epsilon}{\sqrt{8}}.
\]
This verifies the second condition and completes the proof.
\end{proof}

\begin{proof}[\textbf{\upshape Proof of Theorem \ref{thm: CLT of Algo 1}}]
Re-index the data in $D_2$ as $1, \dots, N_2$. By definition $\thact \in \arg\min L_{N_2}^{D_2}(\btheta)$, the first order condition and Taylor's expansion gives
\[
    0 = \nabla L_{N_2}^{D_2}(\thact) = \nabla L_{N_2}^{D_2}(\btheta^*) + \bar H(\thact - \btheta^*),
\]
where $\bar H = \int_0^1 \nabla^2 L_{N_2}^{D_2}(\btheta^*+t(\thact - \btheta^*)) \, dt$. From the perturbation and localization step in proof of Theorem \ref{thm: para bound for active}, we know that $\lambda_{\min}(\nabla^2 L_{N_2}^{D_2}(\btheta)) \gtrsim \frac{\min(n_2, N_2 P_S)\kappa_{\delta,b}}{N_2}$ for any $\btheta \in B(\btheta^*, r_0)$, and $\thact \in B(\btheta^*, r_0)$, where $r_0 = \frac{C \kappa_{\delta,b}}{4C' (dM_n^2)^{\frac{3}{2}}}$. Thus, for any $t \in [0,1]$, $\lambda_{\min}(\nabla^2 L_{N_2}^{D_2}(\btheta^*+t(\thact - \btheta^*))) \gtrsim \frac{\min(n_2, N_2 P_S)\kappa_{\delta,b}}{N_2} > 0$ and $\bar H$ is invertible. Denote $G = \nabla L_{N_2}^{D_2}(\btheta^*)$ and $H = \EE[w_{\btheta^*}(\bX)\tilde \bX \tilde \bX^T R \mid \hat\btheta_1]$, we have
\[
\thact - \btheta^* = -\bar H^{-1} G
\]
and
\begin{align*}
H &= c_{n,2} \EE[w_{\btheta^*}(\bX)\tilde \bX \tilde \bX^T \ind(\bX \in S) \mid \hat\btheta_1] \\
&= \frac{\min(n_2, N_2P_S)}{N_2P_S} P_S \EE[w_{\btheta^*}(\bX)\tilde \bX \tilde \bX^T \mid \bX \in S, \hat\btheta_1]\\
&= \frac{\min(n_2, N_2 P_S)}{N_2} H_S^{*\prime}.
\end{align*}
Note that $\bar H^{-1} - H^{-1} = -H^{-1}(\bar H - H)\bar H^{-1}$ and $\bar H^{-1}G = -(\thact - \btheta^*)$, we have
\begin{equation}
\begin{aligned}
    \ba^T(\thact - \btheta^*) &= -\ba^T H^{-1}G + \ba^T H^{-1}(\bar H - H)\bar H^{-1}G\\
    &= \underbrace{-\ba^T H^{-1}G}_{=:\,T_n} \;\underbrace{-\, \ba^T H^{-1}(\bar H - H)(\thact - \btheta^*)}_{=:\,\mathrm{Rem}_n},
\end{aligned}
\end{equation}
where $T_n$ is the leading term and $\mathrm{Rem}_n$ the remainder.

We first show the asymptotic normality of $T_n$. Set $\bu = H^{-1}\ba$. By definition, $G = \nabla L_{N_2}^{D_2}(\btheta^*) = - \frac{1}{N_2} \sum_{i=1}^{N_2} \epsilon_i \tilde\bX_i R_i$ for $\epsilon_i = Y_i - p_{\btheta^*}(\bX_i)$. Then $-\ba^T H^{-1}G = -\bu^T G = \frac{1}{N_2} \sum_{i=1}^{N_2} \bu^T \tilde\bX_i \epsilon_i R_i$. Let $\xi_i = \bu^T \tilde\bX_i \epsilon_i R_i$, we have mean
\begin{align*}
\EE[\xi_i \mid \hat\btheta_1] &= \EE\left[\EE\left(\bu^T \tilde\bX_i \epsilon_i R_i \mid \bX_i, \hat\btheta_1 \right) \mid \hat\btheta_1\right]\\
&=\EE\left[\bu^T \tilde\bX_i \EE(\epsilon_i \mid \bX_i, \hat\btheta_1) \EE(R_i \mid \bX_i, \hat\btheta_1) \mid \hat\btheta_1 \right] = 0,
\end{align*}
and variance
\begin{align*}
\sigma^2_n &= \Var(\xi_i \mid \hat\btheta_1) = \EE(\xi_i^2 \mid \hat \btheta_1) = \EE[(\bu^T\tilde \bX_i)^2 \epsilon_i^2 R_i \mid \hat\btheta_1]\\
&= \bu^T \EE\left[\tilde \bX_i \tilde \bX_i^T \EE(\epsilon_i^2 \mid \bX_i, \hat \btheta_1) \EE(R_i \mid \bX_i, \hat\btheta_1) \mid \hat\btheta_1 \right] \bu\\
&= \bu^T \EE\left[w_{\btheta^*}(\bX) \tilde\bX \tilde\bX^T R \mid \hat\btheta_1 \right] \bu\\
&= \bu^T H \bu = \ba^T H^{-1} H H^{-1} \ba = \ba^T H^{-1} \ba\\
&= \frac{N_2}{\min(n_2, N_2 P_S)} \ba^T (H_S^{*\prime})^{-1} \ba.
\end{align*}
Thus, we get
\[
\sd = \sqrt{\Var(T_n \mid \hat \btheta_1)} = \sqrt{\frac{\sigma_n^2}{N_2}} = \sqrt{\frac{\ba^T (H_S^{*\prime})^{-1} \ba}{\min(n_2, N_2 P_S)}}.
\]
Let $\Phi(x)$ be the cumulative density function of standard Gaussian $N(0,1)$. By the Berry-Esseen bound, we get
\begin{align*}
\sup_{x\in\RR} \left|\PP\left(\frac{T_n}{\sd} \leq x \mid \hat\btheta_1 \right) - \Phi(x) \right| &\lesssim \frac{\EE \left(|\xi_i|^3 \mid \hat\btheta_1 \right)}{\sigma_n^3 \sqrt{N_2}} = \frac{\EE \left( |\xi_i|\cdot \xi_i^2 \mid \hat\btheta_1 \right)}{\sigma_n^3 \sqrt{N_2}} \\
&\leq \frac{\sqrt{\EE \left( \xi_i^2 \mid \hat\btheta_1 \right)} \sqrt{\EE \left(\xi_i^4 \mid \hat\btheta_1 \right)}}{\sigma_n^3 \sqrt{N_2}} = \sqrt{\frac{\EE \left(\xi_i^4 \mid \hat\btheta_1 \right)}{N_2 \sigma_n^4}}.
\end{align*}
To get the asymptotic normality of the first term, we need to verify $\frac{\EE (\xi_i^4|\hat\btheta_1)}{N_2 \sigma_n^4}$ converges to $0$. Let $\bb = (H_S^{*\prime})^{-1}\ba$ and plug in the definition of $\xi_i$, we get
\begin{equation}\label{eq: Lyapunov}
\begin{aligned}
    \frac{\EE \left(\xi_i^4 \mid \hat\btheta_1 \right)}{N_2 \sigma_n^4} &= \frac{\EE\left((\bu^T\tilde \bX_i)^4 \epsilon_i^4 R_i \mid \hat \btheta_1 \right)}{N_2 \left(\frac{N_2}{\min(n_2, N_2 P_S)} \ba^T  (H_{S}^{*\prime})^{-1} \ba \right)^2} \leq \frac{\EE\left((\bu^T \tilde \bX)^4 \epsilon^2 R \mid \hat \btheta_1 \right)}{\frac{N_2^3}{\min(n_2, N_2 P_S)^2} (\bb^T H_{S}^{*\prime} \bb)^2}\\
    &= \frac{\min(n_2, N_2 P_S)^2}{N_2^3} \cdot \frac{\frac{\min(n_2, N_2 P_S)}{N_2 P_S} P_S \EE\left(w_{\btheta^*}(\bX)(\bu^T\tilde\bX)^4 \mid \bX \in S, \hat \btheta_1 \right)}{\left(\bb^T \EE[w_{\btheta^*}(\bX) \tilde\bX \tilde\bX^T \mid \bX \in S, \hat\btheta_1] \bb\right)^2}\\
    &= \frac{\min(n_2, N_2 P_S)^3}{N_2^4} \cdot \left(\frac{N_2}{\min(n_2, N_2 P_S)}\right)^4 \cdot \frac{\EE\left(w_{\btheta^*}(\bX) (\bb^T \tilde \bX)^4 \mid \bX \in S, \hat \btheta_1 \right)}{\left(\EE[w_{\btheta^*}(\bX) (\bb^T \tilde\bX)^2 \mid \bX \in S, \hat\btheta_1] \right)^2}\\
    &= \frac{1}{\min(n_2, N_2 P_S)} \cdot \frac{\EE\left(w_{\btheta^*}(\bX) (\bb^T \tilde \bX)^4 \mid \bX \in S, \hat \btheta_1 \right)}{\left(\EE[w_{\btheta^*}(\bX) (\bb^T \tilde\bX)^2 \mid \bX \in S, \hat\btheta_1] \right)^2}.
\end{aligned}
\end{equation}
By Assumption \ref{ass: coor bound}, we have $(\bb^T\tilde\bX)^2 \leq \norm{\bb}_2^2\norm{\tilde\bX}_2^2 \leq (1+dM_n^2)\norm{\bb}_2^2$. Consequently, \begin{align*} \frac{\EE\left(w_{\btheta^*}(\bX) (\bb^T \tilde \bX)^4 \mid \bX \in S, \hat \btheta_1 \right)}{\left(\EE[w_{\btheta^*}(\bX) (\bb^T \tilde\bX)^2 \mid \bX \in S, \hat\btheta_1] \right)^2} &\leq \frac{(1+dM_n^2)\norm{\bb}_2^2}{\EE[w_{\btheta^*}(\bX) (\bb^T \tilde\bX)^2 \mid \bX \in S, \hat\btheta_1]} = \frac{(1+dM_n^2)\norm{\bb}_2^2}{\bb^T H_S^{*\prime} \bb} \\ &\leq \frac{1+dM_n^2}{\lambda_{\min}(H_S^{*\prime})} \lesssim \frac{dM_n^2}{\kappa_{\delta,b}}, \end{align*} where the last inequality follows from Assumption \ref{ass: RSC}. Hence, \eqref{eq: Lyapunov} is bounded by a constant multiple of $\frac{dM_n^2}{\kappa_{\delta,b} \min(n_2, N_2 P_S)}$, which converges to $0$ uniformly over all $\hat \btheta_1 \in \mathcal{G}$ under the sample size condition \eqref{eq: sample size CLT}. Thus, $\frac{T_n}{\sd} \mid \hat\btheta_1 \ \xrightarrow{\ d\ }\ N(0,1)$. To get unconditional convergence in distribution of the first term, we use the fact that $\PP(\mathcal{G}) \geq 1- \frac{C}{d}$ if $n_1 \delta \gtrsim d^2 M_n^4 \log d$. To be specific,
\begin{align*}
    \sup_{x\in\RR} \left|\PP\left(\frac{T_n}{\sd} \leq x \right) - \Phi(x) \right| &= \sup_{x\in\RR} \left|\EE \left[\PP\left(\frac{T_n}{\sd} \leq x \mid \hat\btheta_1 \right)\right] - \Phi(x) \right| \\
    &\leq \EE \left[ \sup_{x\in\RR}\left| \PP\left(\frac{T_n}{\sd} \leq x \mid \hat \btheta_1\right) - \Phi(x) \right| \right]\\
    & = \EE \left[ \sup_{x\in\RR}\left| \PP\left(\frac{T_n}{\sd} \leq x \mid \hat \btheta_1\right) - \Phi(x) \right| \mid \hat\btheta_1 \in \mathcal G \right] \PP(\mathcal G) \\
    & \ + \EE \left[ \sup_{x\in\RR}\left| \PP\left(\frac{T_n}{\sd} \leq x \mid \hat \btheta_1\right) - \Phi(x) \right| \mid \hat\btheta_1 \in \mathcal G^c \right] \PP(\mathcal G^c)\\
    &\leq \EE \left[ \sup_{x\in\RR}\left| \PP\left(\frac{T_n}{\sd} \leq x \mid \hat \btheta_1\right) - \Phi(x) \right| \mid \hat\btheta_1 \in \mathcal G \right] + \PP(\mathcal{G}^c).
\end{align*}
The first term converges to $0$ since \eqref{eq: Lyapunov} converges to $0$ uniformly over all $\hat \btheta_1 \in \mathcal{G}$, and the second term is smaller than $\frac{C}{d}$, which implies unconditional asymptotic normality of $\frac{T_n}{\sd}$. It suffices to verify $\frac{\mathrm{Rem}_n}{\sd}$ is negligible. In fact,
\[
\left|\frac{\mathrm{Rem}_n}{\sd}\right| \leq \frac{\norm{\ba^T H^{-1}}}{\sd} \cdot \norm{\bar H - H} \cdot \norm{\thact - \btheta^*},
\]
and we bound each three term individually. By Assumption \ref{ass: RSC}, we have $\lambda_{\min}(H_{S}^{*\prime}) \gtrsim \kappa_{\delta,b}$, and thus
\[
\norm{\ba^T (H_{S}^{*\prime})^{-1}}_2^2 = \ba^T (H_S^{*\prime})^{-2}\ba \lesssim \kappa_{\delta,b}^{-1} \ba^T (H_{S}^{*\prime})^{-1}\ba.
\]
Note $H = \frac{\min(n_2, N_2 P_S)}{N_2} H_S^{*\prime}$, $\sd = \sqrt{\frac{\ba^T (H_S^{*\prime})^{-1} \ba}{\min(n_2, N_2P_S)}}$ and $\ba^T (H_S^{*\prime})^{-1} \ba = \min(n_2, N_2 P_S) \cdot \sd^2$. Hence,
\[
\norm{\ba^T H^{-1}} = \frac{N_2}{\min(n_2, N_2 P_S)} \norm{\ba^T (H_S^{*\prime})^{-1}} \lesssim \frac{N_2}{\min(n_2, N_2 P_S)} \kappa_{\delta,b}^{-\frac{1}{2}} \sqrt{\min(n_2, N_2P_S)} \cdot\sd,
\]
and the first term $\frac{\norm{\ba^T H^{-1}}}{\sd} \lesssim \frac{N_2 }{\sqrt{\min(n_2, N_2P_S)} \cdot \sqrt{\kappa_{\delta,b}}}$. Denote $\Delta = \thact - \btheta^*$. By Theorem \ref{thm: para bound for active}, we have $\norm{\Delta} \lesssim \frac{M_n}{\kappa_{\delta,b}} \sqrt{\frac{d\log d}{\min(n_2, N_2P_S)}}$. It remains to bound the second term $\norm{\bar H - H}$. Since $\nabla^2 L_{N_2}^{D_2}(\btheta) = \frac{1}{N_2} \sum_{i=1}^{N_2} w_{\btheta}(\bX_i) \tilde \bX_i \tilde \bX_i^T R_i$, and by the definition of $\bar H = \int_0^1 \nabla^2 L_{N_2}^{D_2}(\btheta^* + t \Delta) \, dt$ and $H = \EE[w_{\btheta^*}(\bX)\tilde\bX\tilde\bX^T R \mid \hat \btheta_1]$, we know
\[
\bar H - H = \int_0^1 \left[\nabla^2L_{N_2}^{D_2}(\btheta^*+t\Delta) - \nabla^2L_{N_2}^{D_2}(\btheta^*) \right] dt + \nabla^2 L_{N_2}^{D_2}(\btheta^*) - H.
\]
By the concentration and perturbation step in the proof of Theorem \ref{thm: para bound for active}, we know
\begin{equation}\label{eq: perturb}
    \sup_{0 \leq t \leq 1} \norm{\nabla^2 L_{N_2}^{D_2}(\btheta^* + t \Delta) - \nabla^2 L_{N_2}^{D_2}(\btheta^*)}_{op} \lesssim \frac{\min(n_2, N_2P_S)}{N_2} \norm{\Delta} (d M_n^2)^{\frac{3}{2}}
\end{equation}
and
\begin{equation}\label{eq: concentrate}
    \norm{\nabla^2 L_{N_2}^{D_2}(\btheta^*) - H}_{op} \lesssim \frac{d M_n^2 \sqrt{\min(n_2, N_2P_S) \log d}}{N_2}.
\end{equation}
By the bound for $\norm{\Delta} = \norm{\thact - \btheta^*}$ above, \eqref{eq: concentrate} is dominated by \eqref{eq: perturb}. Hence, $\norm{\bar H - H}_{op} \lesssim \frac{d^2 M_n^4 \sqrt{\min(n_2, N_2P_S) \log d}}{N_2 \kappa_{\delta,b}}$. Combining bound for all there terms, we finally have
\begin{align*}
\left|\frac{\mathrm{Rem}_n}{\sd}\right| &\lesssim \frac{N_2 }{\sqrt{\min(n_2, N_2P_S)} \cdot \sqrt{\kappa_{\delta,b}}} \cdot \frac{d^2 M_n^4 \sqrt{\min(n_2, N_2P_S) \log d}}{N_2 \kappa_{\delta,b}} \cdot \frac{M_n}{\kappa_{\delta,b}} \sqrt{\frac{d\log d}{\min(n_2, N_2P_S)}}\\
&= \frac{1}{\sqrt{\min(n_2, N_2P_S)}} \cdot \frac{d^{\frac{5}{2}}M_n^5 \log d}{\kappa_{\delta, b}^{\frac{5}{2}}},
\end{align*}
which converges to $0$ uniformly over $\hat\btheta_1 \in \mathcal G$ under the sample size condition \eqref{eq: sample size CLT}. Thus, the remainder is negligible and by Slutsky's theorem, we finish the proof.

\end{proof}

\begin{proof}[\textbf{\upshape Proof of Corollary \ref{cor: CLT algo 1}}]
Since 
\[
\frac{\ba^T(\thact-\btheta^{*})}{\sqrt{\,\frac{1}{N_2}\,\ba^T\Hact^{-1}\ba\,}}=\frac{\ba^T(\thact-\btheta^{*})}{\sd}\cdot \frac{\sd}{\sqrt{\,\frac{1}{N_2}\,\ba^T\Hact^{-1}\ba\,}},
\]
it remains to show that $\frac{\sd}{\sqrt{\,\frac{1}{N_2}\,\ba^T\Hact^{-1}\ba\,}}\rightarrow 1$. Recall from the proof of Theorem \ref{thm: CLT of Algo 1} that $H = \EE[w_{\btheta^*}(\bX)\tilde\bX\tilde\bX^T R \mid \hat\btheta_1]$, $\sigma_n^2 = \ba^T H^{-1}\ba$ and $\sd = \sqrt{\sigma_n^2/N_2}$, so that
\[
\frac{\sd^2}{\frac{1}{N_2}\ba^T\Hact^{-1}\ba} = \frac{\ba^T H^{-1}\ba}{\ba^T\Hact^{-1}\ba}.
\]
We first bound $\norm{\Hact - H}_{op}$. Let $\Delta = \thact - \btheta^*$. Since $\Hact = \nabla^2 L_{N_2}^{D_2}(\btheta^* + \Delta)$, we have
\[
\Hact - H = \left[\nabla^2 L_{N_2}^{D_2}(\btheta^* + \Delta) - \nabla^2 L_{N_2}^{D_2}(\btheta^*)\right] + \left[\nabla^2 L_{N_2}^{D_2}(\btheta^*) - H\right].
\]
By \eqref{eq: perturb} with $t = 1$ and the bound \eqref{eq_thm_act_1} in Theorem \ref{thm: para bound for active}, the first term satisfies
\begin{align*}
\norm{\nabla^2 L_{N_2}^{D_2}(\btheta^* + \Delta) - \nabla^2 L_{N_2}^{D_2}(\btheta^*)}_{op} &\lesssim \frac{\min(n_2, N_2P_S)}{N_2} \norm{\Delta}_2 (dM_n^2)^{\frac{3}{2}}\\
&\lesssim \frac{d^2 M_n^4 \sqrt{\min(n_2, N_2P_S)\log d}}{N_2 \kappa_{\delta,b}}.
\end{align*}
By \eqref{eq: concentrate}, the second term is dominated by this bound. Hence
\[
\norm{\Hact - H}_{op} \lesssim \frac{d^2 M_n^4 \sqrt{\min(n_2, N_2P_S)\log d}}{N_2 \kappa_{\delta,b}}.
\]
By Assumption \ref{ass: RSC}, $\lambda_{\min}(H) \geq \rho_2^- = C\frac{\min(n_2, N_2P_S)}{N_2}\kappa_{\delta,b}$. Define $\eta_n = \norm{\Hact - H}_{op}/\lambda_{\min}(H)$. The above two bounds give
\[
\eta_n \lesssim \frac{d^2 M_n^4 \sqrt{\log d}}{\kappa_{\delta,b}^2 \sqrt{\min(n_2, N_2P_S)}},
\]
which converges to $0$ uniformly over $\hat\btheta_1 \in \mathcal G$ by the sample size condition \eqref{eq: sample size CLT}.

For any $\bv \in \RR^{d+1}$, by the definition of $\eta_n$,
\[
\left|\bv^T(\Hact - H)\bv\right| \leq \norm{\Hact - H}_{op}\norm{\bv}_2^2 = \eta_n \lambda_{\min}(H)\norm{\bv}_2^2 \leq \eta_n \bv^T H \bv,
\]
which implies $(1-\eta_n)H \preceq \Hact \preceq (1+\eta_n)H$. Taking inverses gives
\[
1 - \eta_n \leq \frac{\ba^T H^{-1}\ba}{\ba^T\Hact^{-1}\ba} \leq 1 + \eta_n.
\]
Since the bound on $\eta_n$ is uniform in $\hat\btheta_1$, we obtain $\frac{\sd}{\sqrt{\,\frac{1}{N_2}\,\ba^T\Hact^{-1}\ba\,}} = 1 + o_p(1)$ unconditionally. The result then follows from Theorem \ref{thm: CLT of Algo 1} and Slutsky's theorem.

\end{proof}

\subsection{Justification of Assumption \ref{ass: RSC} and Proof of Corollary \ref{cor: active thm for gaussian}}\label{sec: Justify RSC}
To verify Assumption \ref{ass: RSC}, we first simplify the Hessian matrix as 
\begin{align*}
  & \EE\left[p_{\btheta^*}(\bX)(1-p_{\btheta^*}(\bX)) \tilde \bX \tilde \bX^T R \mid \hat\btheta_1 \right]\\
    &= \EE\left[\EE\left(p_{\btheta^*}(\bX)(1-p_{\btheta^*}(\bX)) \tilde \bX \tilde \bX^T R \mid \bX, \hat\btheta_1 \right)\mid\hat\btheta_1 \right]\\
    &= c_{n,2} \EE\left[p_{\btheta^*}(\bX)(1-p_{\btheta^*}(\bX)) \tilde \bX \tilde \bX^T\ind(\bX \in S) \mid \hat\btheta_1 \right]\\
    &= \frac{n_2 \wedge (N_2 P_S)}{N_2} \EE\left[p_{\btheta^*}(\bX)(1-p_{\btheta^*}(\bX)) \tilde \bX \tilde \bX^T \mid \bX \in S, \hat\btheta_1 \right].
\end{align*}
Denote $H_S^{*'} = \EE\left[p_{\btheta^*}(\bX)(1-p_{\btheta^*}(\bX)) \tilde \bX \tilde \bX^T \mid \bX \in S, \hat\btheta_1 \right]$. It suffices to show $\lambda_{\min}(H_S^{*'}) \geq \kappa_{\delta,b}$. The following proposition reduces the problem to bounding two quantities: $\bmu_{S1} = \EE_1[\bX \mid \bX \in S]$ and $\Sigma_{S1} = \Var_1(\bX \mid \bX \in S)$, where we omit the conditioning on $\hat\btheta_1$ for notational simplicity. 

\begin{proposition}\label{prop: bound for pop Hessian active} Let $\bmu_{S1} = \EE_1[\bX \mid \bX \in S] := \EE[\bX \mid \bX \in S, Y=1]$ and $\Sigma_{S1} = \Var_1(\bX \mid \bX \in S) := \Var(\bX \mid \bX \in S, Y=1) \geq c_{\delta,b} \mathbb{I}$. If $b = O(1)$ and the sample size in step 1 satisfies $n_1\delta \gtrsim d^2M_n^4\log d$, then under the event $\mathcal G$, $\lambda_{\min}(H_S^{*'}) \geq \kappa_{\delta, b} :=  C \frac{c_{\delta,b}}{\norm{\bmu_{S1}}^2}$, where $C$ is a positive constant.
\end{proposition}
\begin{proof}
Recall from (\ref{eq: pf=delta f1}) we have $p_{\btheta^*}(\bx) f(\bx)= \delta f_1(\bx)$. Thus,
\begin{equation}\label{eq: H^*'}
\begin{aligned}
    H_S^{*'} &= \frac{1}{\PP(\bX\in S)} \EE\left[p_{\btheta^*}(\bX)(1-p_{\btheta^*}(\bX)) \tilde \bX \tilde \bX^T \ind(\bX \in S) \mid \hat\btheta_1 \right] \\
    & = \frac{1}{\PP(\bX\in S)} \int_S p_{\btheta^*}(\bx)(1-p_{\btheta^*}(\bx))f(\bx) \tilde \bx \tilde\bx^T d\bx\\
    &= \frac{\delta}{\PP(\bX\in S)} \int_S f_1(\bx)(1-p_{\btheta^*}(\bx)) \tilde\bx \tilde\bx^T d\bx = \frac{\delta}{\PP(\bX\in S)} \EE_1\left[(1-p_{\btheta^*}(\bX))\tilde\bX \tilde\bX^T \ind(\bX\in S) \mid \hat\btheta_1\right]\\
    &= \frac{\delta \PP_1(\bX \in S)}{\PP(\bX \in S)} \EE_1\left[(1-p_{\btheta^*}(\bX))\tilde\bX \tilde\bX^T \mid\bX \in S, \hat\btheta_1 \right] \\
    &= \PP(Y=1\mid\bX \in S) \EE_1\left[(1-p_{\btheta^*}(\bX))\tilde\bX \tilde\bX^T \mid\bX \in S, \hat\btheta_1 \right].
\end{aligned}
\end{equation}
We first show that $\PP(Y=1\mid\bX \in S) = \EE[\sigma(\btheta^{*T} \tilde\bX)\mid\bX \in S]$ is bounded away from 0 and 1.
Notice that on $\{\bX \in S\} = \{|\hat\btheta_1^T\tilde\bX| \leq b\}$, we have
\[
|\btheta^{*T}\tilde\bX| \leq |(\hat \btheta_1 - \btheta^*)^T \tilde\bX| + |\hat\btheta_1^T\tilde\bX| \leq C' \norm{\hat\btheta_1 - \btheta^*} \norm{\tilde\bX} + b.
\]
Under the event $\mathcal G$, $C'\norm{\hat\btheta_1 - \btheta^*} \norm{\tilde\bX} \lesssim M_n\sqrt{\frac{d\log d}{n_1\delta}} \sqrt{dM_n^2} \leq C$, which implies $$\sigma(\btheta^{*T}\tilde\bX) \in [\sigma(-C-b), \sigma(C+b)]$$
is bounded away from 0 and 1. In addition, since $p_{\btheta^*}(\bX)$ is defined as $p_{\btheta^*}(\bX) = \sigma(\btheta^{*T}\tilde\bX)$, $1-p_{\btheta^*}(\bX) = 1- \sigma(\btheta^{*T}\tilde\bX)$ is also bounded away from 0 and 1.
Therefore,
\[
H_S^{*'} \asymp \EE_1\left[\tilde\bX \tilde\bX^T \mid\bX \in S, \hat\btheta_1 \right].
\]
Similar to the proof of Lemma \ref{thm: para bound for random}, we can show that for any $\bv =
\begin{pmatrix}
v_1 \\
\bv_2
\end{pmatrix} \in \RR^{d+1}$, where $v_1 \in \RR$ and $\bv_2 \in \RR^d$ such that $v_1^2 + \norm{\bv_2}_2^2 = 1$,
\begin{align*}
    \bv^T H_S^{*'} \bv &\gtrsim (1-\epsilon)v_1^2 - (\frac{1}{\epsilon} - 1)\norm{\bv_2}_2^2 \norm{\bmu_{S1}}_2^2 + c_{\delta,b} \norm{\bv_2}_2^2
\end{align*}
for any $\epsilon \in (0, 1)$. Take $\epsilon = \frac{2\norm{\bmu_{S1}}^2}{2\norm{\bmu_{S1}}^2 + c_{\delta,b}}$, we have
\[
    \bv^T H_S^{*'}\bv \gtrsim \frac{c_{\delta,b}}{2\norm{\bmu_{S1}}^2 + c_{\delta,b}}v_1^2 + \frac{c_{\delta,b}}{2}\norm{\bv_2}^2 \geq \min\left(\frac{c_{\delta,b}}{2\norm{\bmu_{S1}}^2 + c_{\delta,b}}, \frac{c_{\delta,b}}{2} \right) \asymp \frac{c_{\delta,b}}{\norm{\bmu_{S1}}^2}.
\]
This completes the proof of Proposition \ref{prop: bound for pop Hessian active}. 
\end{proof}

In the following, we will further lower bound $\kappa_{\delta, b} :=  C \frac{c_{\delta,b}}{\norm{\bmu_{S1}}^2}$ for the class of elliptical distributions. Recall that a random vector $X$ follows an elliptical distribution, denoted $X \sim \text{EC}(\mu, \Sigma, g)$, if its density takes the form
\[
f(\bx) = |\Sigma|^{-1/2} g\left((\bx-\bmu)^T \Sigma^{-1} (\bx-\bmu)\right)
\]
for some non-negative function $g$. This class includes multivariate Gaussian as a special case and encompasses many heavy-tailed distributions such as the multivariate $t$-distribution. We need the following two lemmas for elliptical distributions.

\begin{lemma}\label{lem: elliptical rotation}[Theorem 2.16 in \cite{fang2018symmetric}]
    Assume $\bX$ follows from elliptical distribution $\text{EC}_n(\mu, \Sigma, \phi)$, where $\phi$ is the characteristic generator such that the characteristic function of $\bX$ has the form $\phi(\bt^T\bt)$, then for any matrix $P \in \RR^{n \times m}$, we have
    \[
    P^T\bX \sim \text{EC}_m(P^T\bmu, P^T\Sigma P, \phi).
    \]
\end{lemma}

\begin{lemma}\label{lem: elliptical conditional mean/var}[Theorem 2.18 and Exercise 2.5 in \cite{fang2018symmetric}]
    Let $\bX \sim \text{EC}_d(\bmu, \Sigma, g)$, where $g$ is the density generator such that the density of $\bX$ has the form $|\Sigma|^{-1/2} g\left((\bx-\bmu)^T \Sigma^{-1} (\bx-\bmu)\right)$. Partition $\bX, \bmu, \Sigma$ into
    \[
    \bX = \begin{pmatrix}
        X_1\\
        \bX_2
    \end{pmatrix},
    \bmu = \begin{pmatrix}
        \mu_1\\
        \bmu_2
    \end{pmatrix},
    \Sigma = \begin{pmatrix}
        \Sigma_{11}, \Sigma_{12}\\
        \Sigma_{21}, \Sigma_{22},
    \end{pmatrix},
    \]
    where $X_1, \mu_1, \Sigma_{11} \in \RR$. Then
    \begin{itemize}
        \item $\EE[\bX_2 \mid X_1 = t] = \bmu_2 + \Sigma_{21}\Sigma_{11}^{-1}(t-\mu_1)$,
        \item $\Var(\bX_2 \mid X_1 = t) = C(q(t)) \Sigma_{22.1}$,
    \end{itemize}
    where $\Sigma_{22.1} = \Sigma_{22} - \Sigma_{21}\Sigma_{11}^{-1}\Sigma_{12}, q(t) = \frac{(t-\mu_1)^2}{\Sigma_{11}}$ and $C(x) = \frac{\int_x^\infty g_1(u) \ du}{2 g_1(x)}$ for 1-dimensional density generator $g_1$.
\end{lemma}

\begin{corollary}
Under the same conditions as in Proposition \ref{prop: bound for pop Hessian active}, if we further assume that $X \mid Y = 1 \sim \text{EC}(\bmu_1, \Sigma_1, g_1)$ with $\lambda_{\min}(\Sigma_1) \geq c_0$ for some constant $c_0 > 0$ and that $\norm{\bbeta^*}_2 \gtrsim 1$, then we obtain
\begin{equation}\label{ineq: kappa}
    \kappa_{\delta,b} \geq \frac{\min\{\tilde c_{\delta,b}, \tau^2\}}{(\log \frac{1}{\delta})^2},
\end{equation}
where $\tilde c_{\delta,b} = \EE\left[C(q(Z_1)) \mid Z_1 \in I)\right]$, $C(x) = \frac{\int_x^\infty g_1(u) \ du}{2 g_1(x)}$, $q(t) = \frac{(t-\mu_1)^2}{\Sigma_{11}}$ and $\tau^2 = \Var_1(Z_1 \mid Z_1 \in I)$, where $Z_1$ and $I$ are defined in the proof.
\end{corollary}

\begin{proof}
By Proposition \ref{prop: bound for pop Hessian active}, it suffices to bound $\norm{\bmu_{S1}}$ and $c_{\delta,b}$.   Denote $\hat\btheta_1 = \begin{pmatrix}
\hat \alpha_1 \\
\hat \bbeta_1
\end{pmatrix} \in \RR^{d+1}$, where $\hat\alpha_1 \in \RR$ and $\hat\bbeta_1 \in \RR^d$, then $\bX \in S$ is equivalent to $\hat\bbeta^T_1\bX \in  [-\hat\alpha_1 -b, -\hat\alpha_1+b]$. Let $\bu_1 = \frac{\hat\bbeta_1}{\norm{\hat\bbeta_1}_2}$ be unit vector and $U = (u_1,\dots, u_d)$ be orthogonal matrix. Denote $\bZ = U^T\bX = \begin{pmatrix}
\bu_1^T\bX\\
\vdots\\
\bu_d^T \bX
\end{pmatrix} = \begin{pmatrix}
Z_1\\
\vdots\\
Z_d
\end{pmatrix}$. Then $\bX \in S$ is equivalent to $Z_1 \in I = \left[\frac{-\hat\alpha_1-b}{\norm{\hat\bbeta_1}}, \frac{-\hat\alpha_1+b}{\norm{\hat\bbeta_1}}\right] \subseteq \RR$. Partition $\bZ$ into $\begin{pmatrix}
    Z_1\\
    \bZ_2
\end{pmatrix}$ and denote its mean and variance as $\begin{pmatrix}
    v_{11}\\
    \bv_{12}
\end{pmatrix} := U^T\bmu_1$ and $\begin{pmatrix}
    \Lambda_{11}, \Lambda_{12}\\
    \Lambda_{21}, \Lambda_{22}
\end{pmatrix} := U^T \Sigma U$. Note that 
\[
\norm{\bmu_{S1}} = \norm{\EE_1[\bX \mid \bX \in S]} = \norm{\EE_1[U\bZ \mid Z_1 \in I]} = \norm{\EE_1[\bZ \mid Z_1 \in I]}.
\]
By Lemma \ref{lem: elliptical rotation} and \ref{lem: elliptical conditional mean/var}, we know
\begin{align*}
    &\EE_1\left[Z_1 \mid Z_1\in I \right] \leq \frac{-\hat\alpha_1+b}{\norm{\hat\bbeta_1}} \asymp\log\frac{1}{\delta} \\
    &\EE_1\left[\bZ_2 \mid Z_1 = t\right] = \bv_{12} + \Lambda_{21}\Lambda_{11}^{-1}(t-v_{11}),
\end{align*}
which gives
\[
\EE_1\left[\bZ_2 \mid Z_1 \in I\right] = \bv_{12} + \Lambda_{21}\Lambda_{11}^{-1}(\EE_1[Z_1\mid Z_1 \in I] - v_{11}).
\]
Hence,
\[
\norm{\EE_1\left[\bZ_2 \mid Z_1 \in I\right]}_2 \leq \norm{\bv_{12}} + \norm{\Lambda_{21}\Lambda_{11}^{-1}}(\norm{\EE_1[Z_1\mid Z_1 \in I]} + \norm{v_{11}}) \lesssim \log\frac{1}{\delta}.
\]
The order of $\log\frac{1}{\delta}$ comes from the fact that $\alpha^* \asymp\log\delta$, $\norm{\bbeta^*}_2 \asymp 1$ and condition $n_1\delta \gtrsim d^2 M_n^4 \log d$, and thus $\frac{-\hat\alpha_1-b}{\norm{\hat\bbeta_1}} \asymp \frac{-\hat\alpha_1+b}{\norm{\hat\bbeta_1}} \asymp\log\frac{1}{\delta}$.
We conclude that \begin{equation}\label{ineq: cond mean bound}
    \norm{\bmu_{S1}}^2 = \norm{\EE_1[\bZ \mid Z_1 \in I]}^2 = \norm{\EE_1[Z_1 \mid Z_1 \in I]}^2 + \norm{\EE_1[\bZ_{-1} \mid Z_1 \in I]}^2 \lesssim (\log\frac{1}{\delta})^2.
\end{equation}
For the variance, note that
\[
\Sigma_{S1} = \Var_1(\bX \mid \bX \in S) = \Var_1(U\bZ \mid Z_1 \in I) = U\Var_1(\bZ \mid Z_1 \in I)U^T,
\]
which implies $\Sigma_{S1}$ has the same operator norm as $\Var_1(\bZ \mid Z_1 \in I)$. The conditional variance can be decomposed into two terms:
\begin{equation}\label{eq: variance decomposition}
    \Var_1(\bZ \mid Z_1 \in I) = \EE_1\left[\Var_1(\bZ \mid Z_1) \mid Z_1\in I \right] + \Var_1\left[\EE_1(\bZ \mid Z_1) \mid Z_1\in I \right].
\end{equation}
By Lemma \ref{lem: elliptical conditional mean/var},
\[
\Var_1(\bZ \mid Z_1=t) = \begin{pmatrix}
    0 & \mathbf{0}\\
    \mathbf{0} & C(q(t))\Lambda_{22.1}
\end{pmatrix},
\]
where $\Sigma_{22.1} = \Sigma_{22} - \Sigma_{21}\Sigma_{11}^{-1}\Sigma_{12}, q(t) = \frac{(t-\mu_1)^2}{\Sigma_{11}}$ and $C(x) = \frac{\int_x^\infty g_1(u) \ du}{2 g_1(x)}$ for 1-dimensional density generator $g_1$. Thus, $\EE_1\left[\Var_1(\bZ \mid Z_1) \mid Z_1\in I \right] = \begin{pmatrix}
    0 & \mathbf{0}\\
    \mathbf{0} & \tilde c_{\delta,b}\Lambda_{22.1}
\end{pmatrix},$ where $\tilde c_{\delta,b} = \EE\left[C(q(Z_1)) \mid Z_1 \in I)\right]$
For the second term,
\[
\EE_1(\bZ \mid Z_1=t) = \begin{pmatrix}
    0\\
    \bv_{12}
\end{pmatrix} + t\begin{pmatrix}
    1\\
    \Lambda_{21}\Lambda_{11}^{-1}
\end{pmatrix}.
\]
which implies $\Var_1\left[\EE_1(\bZ \mid Z_1) \mid Z_1\in I \right] = \tau^2 ll^T$, where $\tau^2 = \Var_1(Z_1\mid Z_1 \in I)$ and $l = \begin{pmatrix}
    1\\
    \Lambda_{21}\Lambda_{11}^{-1}
\end{pmatrix}.$ Plug in these two terms back into (\ref{eq: variance decomposition}), we get
\[
\Var_1(\bZ \mid Z_1 \in I) = \begin{pmatrix}
    0 & \mathbf{0}\\
    \mathbf{0} & \tilde c_{\delta,b}\Lambda_{22.1}
\end{pmatrix} + \tau^2 ll^T.
\]
Now for any $\bv =
\begin{pmatrix}
v_1 \\
\bv_2
\end{pmatrix} \in \RR^d$, where $v_1 \in \RR$ and $\bv_2 \in \RR^{d-1}$ such that $v_1^2 + \norm{\bv_2}_2^2 = 1$, we have
\begin{align*}
\bv^T \Var_1(\bZ \mid Z_1 \in I) \bv &= \tilde c_{\delta,b}\bv_2^T \Lambda_{22.1}\bv_2 + \tau^2 (\bv^Tl)^2\\
&\geq \tilde c_{\delta,b}\lambda_{\min}(\Lambda_{22.1}) \norm{\bv_2}_2^2 + \tau^2(v_1 + \bv_2^T\Lambda_{21}\Lambda_{11}^{-1})^2\\
&\geq \tilde c_{\delta,b}\lambda_{\min}(\Lambda_1) \norm{\bv_2}_2^2 + \tau^2(1-\epsilon)v_1^2 - \tau^2(\frac{1}{\epsilon}-1)(\bv_2^T\Lambda_{21}\Lambda_{11}^{-1})^2\\
&\geq \tilde c_{\delta,b}c_0 \norm{\bv_2}_2^2 + \tau^2(1-\epsilon)v_1^2 - \tau^2(\frac{1}{\epsilon}-1)\norm{\Lambda_{21}\Lambda_{11}^{-1}}^2 \norm{\bv_2}^2
\end{align*}
for any $\epsilon \in (0,1)$, where the second inequality is from Lemma \ref{lem: eigenvalue of conditional mat} and Young's Inequality. Let $\epsilon = \frac{2\tau^2 \norm{\Lambda_{21}\Lambda_{11}^{-1}}^2}{2\tau^2\norm{\Lambda_{21}\Lambda_{11}^{-1}}^2 + \tilde c_{\delta,b}c_0}$, we have
\begin{align*}
    \lambda_{\min}(\Var_1(\bZ \mid Z_1 \in I)) \geq \min \left\{\frac{\tilde c_{\delta,b}c_0 \tau^2}{2\tau^2\norm{\Lambda_{21}\Lambda_{11}^{-1}}^2 + \tilde c_{\delta,b}c_0}, \frac{\tilde c_{\delta,b}c_0}{2} \right\} \asymp \frac{\tilde c_{\delta,b}\tau^2}{\tilde c_{\delta,b} + \tau^2} \asymp \min\{\tilde c_{\delta,b}, \tau^2\}.
\end{align*}
In conclusion, we obtain
$$
    \kappa_{\delta,b} \geq \frac{\min\{\tilde c_{\delta,b}, \tau^2\}}{(\log \frac{1}{\delta})^2},
$$
where $\tilde c_{\delta,b} = \EE\left[C(q(Z_1)) \mid Z_1 \in I)\right]$, $C(x) = \frac{\int_x^\infty g_1(u) \ du}{2 g_1(x)}$, $q(t) = \frac{(t-\mu_1)^2}{\Sigma_{11}}$ and $\tau^2 = \Var_1(Z_1 \mid Z_1 \in I)$.
\end{proof}

\begin{lemma}\label{lem: eigenvalue of conditional mat}
    For matrix $\Lambda_1 = \begin{pmatrix}
\Lambda_{11} & \Lambda_{12}\\
\Lambda_{21} & \Lambda_{22}
\end{pmatrix}$, we have $\lambda_{\min}(\Lambda_{2\mid1}) = \lambda_{\min}(\Lambda_{22} - \Lambda_{21}\Lambda_{11}^{-1} \Lambda_{12}) \geq \lambda_{\min}(\Lambda)$.
\end{lemma}

\begin{lemma}\label{lem: conditional var in 1 dim}
    Suppose $X$ is a one-dimensional random variable. Consider interval $I = [a_1, a_2]$ and $h = a_2 - a_1$. Then $$\Var(X\mid a_1 \leq X \leq a_2) \geq \frac{h^2}{12R},$$ where $R = \frac{\sup_{x \in I} \phi(x)}{\inf_{x \in I} \phi(x)}$ and $\phi(x)$ is the density function of distribution of $X$.
\end{lemma}
\begin{proof}
    Denote the density function of $[X \mid X \in I]$ as $g(x)$. Then,
    \begin{align*}
        g(x) &= \frac{\phi(x)}{\PP(X \in I)} \ind(X \in I) = \frac{\phi(x)}{\int_{a_1}^{a_2} \phi(x) \ dx}\ind(X\in I)\\
        &\geq \frac{\inf_{x\in I} \phi(x)}{(a_2 -a_1)\sup_{x\in I} \phi(x)}\ind(X\in I) = \frac{1}{hR}\ind(X\in I).
    \end{align*}
    Let $\mu_I = \EE[X \mid X \in I] \in [a_1, a_2]$, then
    \begin{align*}
    \Var(X \mid X \in I) &= \int (x - \mu_I)^2 g(x) \ dx \geq \frac{1}{hR} \int_{a_1}^{a_2}(x - \mu_I)^2 \ dx\\
    &\geq \frac{1}{hR} \cdot \frac{h^3}{12} = \frac{h^2}{12R},
    \end{align*}
    where the last inequality is because $\int_{a_1}^{a_2} (x-t)^2  dx \geq \int_{a_1}^{a_2} (x-\frac{a_1+a_2}{2})^2  dx$ for any $t \in [a_1, a_2]$.
\end{proof}
Lemma \ref{lem: conditional var in 1 dim} is sharp for small $h$, but not enough for large $h$. Thus, we need the following stronger lemma to lower bound the variance.

\begin{lemma}\label{lem: conditional var in 1 dim sharp}
Let $X$ be one-dimensional random variable with density function $\phi(x)$. Consider the interval $I = [a_1, a_2]$ and $h = a_2 - a_1$. Let $\lambda = \sup_{t \in I} \left|\frac{\phi'(t)}{\phi(t)} \right| = \sup_{t \in I} \left|\frac{d}{dt} \log \phi(t) \right|$. Then there exists a universal constant $c>0$ such that
\[
\Var(X \mid X \in I) \geq c \min(h^2, \frac{1}{\lambda^2}).
\]
\end{lemma}
\begin{proof}
    Denote the density of $X \mid X \in I$ as $g(x) = \frac{\phi(x)}{\int_I \phi(t) dt}$, then $\frac{g'(x)}{g(x)} = \frac{\phi'(x)}{\phi(x)}$ for any $x \in I$.
    \begin{itemize}
        \item Case 1: $h \leq \frac{1}{\lambda}$. $\forall s, t \in I$,
        \[
        |\log \phi(t) - \log \phi(s)| = |\int_s^t \frac{d}{du}\log \phi(u)| \leq \lambda |t-s| \leq \lambda h \leq 1.
        \]
        Thus, $e^{\log \phi(t) - \log \phi(s)} = \frac{\phi(t)}{\phi(s)} \leq e$ for any $s, t \in I$, and $R :=\frac{\sup_{x \in I} \phi(x)}{\inf_{x \in I} \phi(x)} \leq e$. By Lemma \ref{lem: conditional var in 1 dim}, we get $\Var(X \mid X \in I) \geq \frac{h^2}{12 R} \geq \frac{\min(h^2, 1/\lambda^2)}{12e}$.

        \item Case 2: $h > \frac{1}{\lambda}$. We first upper bound density function $g(x)$. By the same argument shown in Case 1, we have $|\log g(t) - \log g(s)| = |\log \phi(t) - \log \phi(s)| \leq \lambda |t-s|$ for any $s, t \in I$, which implies $\frac{g(t)}{g(s)} \geq e^{-\lambda|t-s|}$. Integrate out $t$ over $I = [a_1, a_2]$, we get
        \begin{align*}
            1 = \int_{a_1}^{a_2} g(t) \ dt &\geq g(s) \int_{a_1}^{a_2} e^{-\lambda |t-s|} \ dt\\
            &\geq g(s) \int_{a_1}^{a_2} e^{-\lambda |t-a_1|} \ dt \\
            & = g(s) \frac{1- e^{-\lambda h}}{\lambda} > g(s) \frac{1-e^{-1}}{\lambda},
        \end{align*}
        where the second inequality holds because the map $s \mapsto \int_{a_1}^{a_2} e^{-\lambda|t-s|}\, dt$ is concave on $[a_1, a_2]$ and thus minimized at the boundary, i.e., at $s = a_1$ or $s = a_2$. This gives $g(s) < \frac{\lambda}{1-e^{-1}} := M$ for any $s \in I$. Now we lower bound the conditional variance. Let $\mu = \EE(X \mid X \in I)$. For any $r < \frac{1}{2M}$,
        \[
        \PP(|X - \mu| \leq r \mid X \in I) = \int_{\mu-r}^{\mu+r} g(t) \ dt < 2rM.
        \]
        This implies $\PP(|X - \mu| > r \mid X \in I) > 1- 2rM$. As a result, the variance is bounded by
        \begin{align*}
            \Var(X \mid X \in I) &= \EE[(X - \mu)^2 \mid X \in I] = \int_0^\infty \PP((x - \mu)^2>t \mid x \in I) \ dt\\
            &=\int_0^\infty 2r \PP(|X - \mu| > r \mid X \in I) \ dr\\
            & > \int_0^{\frac{1}{2M}} 2r(1-2rM) \ dr = \frac{1}{12 M^2} \asymp \frac{1}{\lambda^2}.
        \end{align*}
        In conclusion, we obtain $\Var(X \mid X \in I) \gtrsim \frac{1}{\lambda^2} = \min(h^2, 1/\lambda^2)$.
    \end{itemize}
    Combining the results from the two cases, we complete the proof.
\end{proof}

Finally, combining the above two Lemmas, we show in the proof of  Corollary \ref{cor: active thm for gaussian} that $\kappa_{\delta,b} \geq \frac{\min\{\tilde c_{\delta,b}, \tau^2\}}{(\log 1/\delta)^2} \gtrsim \frac{1}{(\log 1/\delta)^4}$ holds under the Gaussian distribution. Therefore, Assumption \ref{ass: RSC} is verified with the explicit order of $\kappa_{\delta,b}$.

The following two lemmas concern the probability that $\bX$ falls in a slab around the true decision boundary under the Gaussian model. They are used in the proofs of Corollaries \ref{cor: active thm for gaussian} and \ref{cor: adaptive-gaussian} and in the verification of condition (A1) for Gaussian designs.

\begin{lemma}\label{lem: slab comparison}
Under the model of Corollary \ref{cor: random thm for gaussian}, let $Z = \btheta^{*T}\tilde{\bX}$, $L = \log\frac{1-\delta}{\delta}$ and $\Delta^2 = (\bmu_1 - \bmu_0)^T\Sigma^{-1}(\bmu_1 - \bmu_0)$. For any $a > 0$ and $0 \leq s \leq a$, if $L \geq \Delta^2/2 + a$, then
\begin{equation}\label{eq: slab comparison}
\PP(|Z| \leq a + s) \leq \Big(2 + e^{s(L/\Delta^2 + 1)}\Big)\, \PP(|Z| \leq a).
\end{equation}
Consequently, for any fixed bandwidth $b > 0$, under the event $\mathcal G$, $n_1 \leq n_2$ and
\[
n_1\delta \gtrsim d^2 \log n_1 (\log n_2)^2 \log d \, \Big(\log \frac{1}{\delta}\Big)^2,
\]
then $P_S \asymp P_b^*$, where $P_b^* = \PP(|\btheta^{*T}\tilde{\bX}| \leq b)$.
\end{lemma}
\begin{proof}
By the expressions of $\alpha^*$ and $\bbeta^*$ in Corollary \ref{cor: random thm for gaussian}, we have $\bbeta^{*T}\Sigma\bbeta^* = \Delta^2$ and $\alpha^* + \bbeta^{*T}\bmu_1 = -L + \Delta^2/2$, where $\Delta^2$ is bounded above and below by positive constants. Hence $Z$ given $Y=1$ follows $N(-L + \Delta^2/2, \Delta^2)$, with density $f_1(z) = (2\pi\Delta^2)^{-1/2}\exp\{-(z + L - \Delta^2/2)^2/(2\Delta^2)\}$. Since $\PP(Y=1 \mid Z = z) = \sigma(z)$, Bayes' formula implies that the density of $Z$ is $f(z) = \delta f_1(z)(1+e^{-z})$. For any $z$ and $t$, expanding the squares gives
\begin{equation}\label{eq: density ratio}
\frac{f_1(z+t)}{f_1(z)} = \exp\Big\{-\frac{t\,(2z + t + 2L - \Delta^2)}{2\Delta^2}\Big\}.
\end{equation}
We write
\[
\PP(|Z| \leq a+s) = \PP(|Z| \leq a) + \int_a^{a+s} f(z)\,dz + \int_{-a-s}^{-a} f(z)\,dz
\]
and bound the two integrals separately.

For the first integral, the change of variable $z = u + s$ gives $\int_a^{a+s} f(z)\,dz = \int_{a-s}^{a} f(u+s)\,du$. Since $s \leq a$, any $u \in [a-s, a]$ satisfies $u \geq 0$, so $2u + s + 2L - \Delta^2 \geq 0$ by $L \geq \Delta^2/2$, and (\ref{eq: density ratio}) with $t = s$ gives $f_1(u+s) \leq f_1(u)$. Together with $1 + e^{-(u+s)} \leq 1 + e^{-u}$, this gives $f(u+s) \leq f(u)$. Since $[a-s, a] \subseteq [-a, a]$, we obtain
\[
\int_a^{a+s} f(z)\,dz \leq \int_{a-s}^{a} f(u)\,du \leq \PP(|Z| \leq a).
\]

For the second integral, the change of variable $z = u - s$ gives $\int_{-a-s}^{-a} f(z)\,dz = \int_{-a}^{-a+s} f(u-s)\,du$. Since $s \leq a$, any $u \in [-a, -a+s]$ satisfies $u \leq 0$, so $2u - s - \Delta^2 \leq 0$, and (\ref{eq: density ratio}) with $t = -s$ gives
\[
\frac{f_1(u-s)}{f_1(u)} = \exp\Big\{\frac{s\,(2u - s + 2L - \Delta^2)}{2\Delta^2}\Big\} \leq e^{sL/\Delta^2}.
\]
Together with $1 + e^{-(u-s)} \leq e^{s}(1 + e^{-u})$, this gives $f(u-s) \leq e^{s(L/\Delta^2+1)} f(u)$. Since $[-a, -a+s] \subseteq [-a, a]$, we obtain
\[
\int_{-a-s}^{-a} f(z)\,dz \leq e^{s(L/\Delta^2+1)} \int_{-a}^{-a+s} f(u)\,du \leq e^{s(L/\Delta^2+1)}\, \PP(|Z| \leq a).
\]
Combining the three terms proves (\ref{eq: slab comparison}).

For the second claim, let $M_n = C\log n_2$ for a sufficiently large constant $C > 0$, $\mathcal{E}_X = \{\|\bX\|_\infty \leq M_n\}$ and $\epsilon' = \|\hat{\btheta}_1 - \btheta^*\|\sqrt{1+dM_n^2}$. On $\mathcal{E}_X$, we have $|(\hat{\btheta}_1 - \btheta^*)^T\tilde{\bX}| \leq \epsilon'$, so that
\[
\{|Z| \leq b - \epsilon'\} \cap \mathcal{E}_X \subseteq \{|\hat{\btheta}_1^T\tilde{\bX}| \leq b\} \qquad \text{and} \qquad \{|\hat{\btheta}_1^T\tilde{\bX}| \leq b\} \cap \mathcal{E}_X \subseteq \{|Z| \leq b + \epsilon'\}.
\]
Since $\PP(A \cap B) \geq \PP(A) - \PP(B^c)$, these two inclusions give
\[
\PP(|Z| \leq b - \epsilon') - \PP(\|\bX\|_\infty > M_n) \leq P_S \leq \PP(|Z| \leq b + \epsilon') + \PP(\|\bX\|_\infty > M_n).
\]
Since $\hat\btheta_1$ satisfies the bound in Corollary \ref{cor: random thm for gaussian}, we have $\epsilon' \lesssim \sqrt{d^2 \log d \log n_1 (\log n_2)^2/(n_1\delta)}$, and the condition on $n_1\delta$ gives $\epsilon' \leq b/2$ and $\epsilon' \log\frac{1}{\delta} \lesssim 1$.

We next show that $\PP(\|\bX\|_\infty > M_n) \leq \PP(|Z| \leq b/2)/2$. For $|z| \leq b/2$ and $L \geq \Delta^2/2$, we have $(z + L - \Delta^2/2)^2 \leq (L+b)^2$, $1 + e^{-z} \geq 1$ and $\delta \geq e^{-L}/2$. Integrating $f$ over $[-b/2, b/2]$ gives
\[
\PP(|Z| \leq b/2) \geq \frac{b\,e^{-L}}{2\Delta\sqrt{2\pi}} \exp\Big\{-\frac{(L+b)^2}{2\Delta^2}\Big\} \geq b\exp\Big\{-C'\Big(\log\frac{1}{\delta}\Big)^2\Big\}
\]
for some constant $C' > 0$. On the other hand, $\PP(\|\bX\|_\infty > M_n) \leq 2d\,e^{-cC^2(\log n_2)^2}$ for Gaussian $\bX$. Since the condition on $n_1\delta$ forces $\delta \gtrsim 1/n_1$ and $d^2 \lesssim n_1$, and $n_1 \leq n_2$, we have $\log\frac{1}{\delta} \lesssim \log n_2$ and $d \lesssim n_2$. Hence $\PP(\|\bX\|_\infty > M_n) \leq \PP(|Z| \leq b/2)/2$ for $C$ large enough.

Since $L \leq \log\frac{1}{\delta}$, $\epsilon' \log\frac{1}{\delta} \lesssim 1$ and $\Delta^2$ is bounded below by a positive constant, it follows that $e^{\epsilon'(L/\Delta^2+1)} \lesssim 1$. For $\delta$ small enough that $L \geq \Delta^2/2 + b$, we apply (\ref{eq: slab comparison}) with $(a, s) = (b, \epsilon')$ and with $(a, s) = (b - \epsilon', \epsilon')$, where $\epsilon' \leq b - \epsilon'$ by $\epsilon' \leq b/2$. This gives
\[
\PP(|Z| \leq b + \epsilon') \lesssim \PP(|Z| \leq b) \lesssim \PP(|Z| \leq b - \epsilon').
\]
Since $\PP(|Z| \leq b/2) \leq \PP(|Z| \leq b - \epsilon') \leq \PP(|Z| \leq b)$, the above displays give
\[
P_S \leq \PP(|Z| \leq b+\epsilon') + \frac{1}{2}\PP(|Z| \leq b) \lesssim \PP(|Z| \leq b) \qquad \text{and} \qquad P_S \geq \frac{1}{2}\PP(|Z| \leq b - \epsilon') \gtrsim \PP(|Z| \leq b),
\]
which completes the proof.
\end{proof}

\begin{lemma}\label{lem: slab order}
Under the model of Corollary \ref{cor: random thm for gaussian}, let $Z$, $L$ and $\Delta^2$ be defined as in Lemma \ref{lem: slab comparison}. For any fixed constant $a > 0$, if $L \geq \Delta^2 + 2a$, then
\begin{equation}\label{eq: slab order L}
\frac{c_a}{L}\exp\Big\{-\frac{L^2}{2\Delta^2} + \Big(\frac{a}{\Delta^2} - \frac{1}{2}\Big)L\Big\} \leq \PP(|Z| \leq a) \leq \frac{C_a}{L}\exp\Big\{-\frac{L^2}{2\Delta^2} + \Big(\frac{a}{\Delta^2} - \frac{1}{2}\Big)L\Big\},
\end{equation}
where $c_a = \frac{(1-e^{-a})\Delta}{2\sqrt{2\pi}} \exp\{-\frac{(\Delta^2/2+a)^2}{2\Delta^2}\}$ and $C_a = \frac{2(1+e^{a})\Delta}{\sqrt{2\pi}} \exp\{-\frac{(\Delta^2/2+a)^2}{2\Delta^2}\}$ depend only on $a$ and $\Delta$. Consequently, as $\delta \to 0$,
\begin{equation}\label{eq: slab order delta}
\PP(|Z| \leq a) \asymp \frac{\delta^{\frac{1}{2} - \frac{a}{\Delta^2}}}{\log\frac{1}{\delta}} \exp\Big\{-\frac{(\log\frac{1}{\delta})^2}{2\Delta^2}\Big\}.
\end{equation}
\end{lemma}
\begin{proof}
Recall from the proof of Lemma \ref{lem: slab comparison} that $Z$ has density $f(z) = \delta f_1(z)(1+e^{-z})$ with $f_1(z) = (2\pi\Delta^2)^{-1/2}\exp\{-(z + L - \Delta^2/2)^2/(2\Delta^2)\}$. Applying (\ref{eq: density ratio}) with $z$ replaced by $-a$ and $t$ replaced by $z + a$, we have for any $z$,
\[
f_1(z) = f_1(-a)\exp\Big\{-\frac{(z+a)(z - a + 2L - \Delta^2)}{2\Delta^2}\Big\}.
\]
For $z \in [-a, a]$ we have $-2a \leq z - a \leq 0$, so that
\[
\lambda_1 \leq \frac{z - a + 2L - \Delta^2}{2\Delta^2} \leq \lambda_2, \qquad \text{where } \lambda_1 = \frac{2L - \Delta^2 - 2a}{2\Delta^2} \text{ and } \lambda_2 = \frac{2L - \Delta^2}{2\Delta^2}.
\]
Since $z + a \geq 0$, this gives
\[
f_1(-a)\, e^{-\lambda_2(z+a)} \leq f_1(z) \leq f_1(-a)\, e^{-\lambda_1(z+a)} \qquad \text{for } z \in [-a, a].
\]
Note that $1 \leq 1 + e^{-z} \leq 1 + e^{a}$ for $|z| \leq a$, and $\int_{-a}^{a} e^{-\lambda(z+a)}\,dz = (1 - e^{-2a\lambda})/\lambda$ for any $\lambda > 0$. Integrating $f$ over $[-a, a]$, we obtain
\[
\delta f_1(-a)\,\frac{1 - e^{-2a\lambda_2}}{\lambda_2} \leq \PP(|Z| \leq a) \leq (1+e^{a})\,\delta f_1(-a)\,\frac{1}{\lambda_1}.
\]
Under the condition $L \geq \Delta^2 + 2a$, we have $\lambda_1 \geq \frac{L}{2\Delta^2}$, $\lambda_2 \leq \frac{L}{\Delta^2}$ and $2a\lambda_2 \geq a$. Hence
\begin{equation}\label{eq: slab order edge}
\frac{(1 - e^{-a})\Delta^2}{L}\,\delta f_1(-a) \leq \PP(|Z| \leq a) \leq \frac{2(1+e^{a})\Delta^2}{L}\,\delta f_1(-a).
\end{equation}
It remains to compute $\delta f_1(-a)$. Expanding the square in the definition of $f_1$, we have
\[
f_1(-a) = \frac{1}{\Delta\sqrt{2\pi}}\exp\Big\{-\frac{(L - \Delta^2/2 - a)^2}{2\Delta^2}\Big\} = \frac{1}{\Delta\sqrt{2\pi}}\exp\Big\{-\frac{L^2}{2\Delta^2} + \Big(\frac{a}{\Delta^2} + \frac{1}{2}\Big)L - \frac{(\Delta^2/2 + a)^2}{2\Delta^2}\Big\}.
\]
Since $\delta = 1/(1+e^{L})$, we have $e^{-L}/2 \leq \delta \leq e^{-L}$. Substituting these into (\ref{eq: slab order edge}) proves (\ref{eq: slab order L}).

For (\ref{eq: slab order delta}), write $L = \log\frac{1}{\delta} + \log(1-\delta)$, where $-2\delta \leq \log(1-\delta) \leq 0$ for $\delta \leq 1/2$. This gives $L \asymp \log\frac{1}{\delta}$ and $\exp\{(\frac{a}{\Delta^2} - \frac{1}{2})L\} \asymp \delta^{\frac{1}{2} - \frac{a}{\Delta^2}}$. Moreover, $|L^2 - (\log\frac{1}{\delta})^2| \leq 4\delta\log\frac{1}{\delta} + 4\delta^2 \lesssim 1$, so $\exp\{-\frac{L^2}{2\Delta^2}\} \asymp \exp\{-\frac{(\log\frac{1}{\delta})^2}{2\Delta^2}\}$. Substituting these three relations into (\ref{eq: slab order L}) completes the proof.
\end{proof}

\begin{proof}[\textbf{\upshape Proof of Corollary \ref{cor: active thm for gaussian}}]
We follow the proof of Theorem \ref{thm: para bound for active}, replacing Assumption \ref{ass: coor bound} with a truncation argument. We first fix a pilot estimator $\hat\btheta_1$ satisfying the bound in Corollary \ref{cor: random thm for gaussian}, that is $\norm{\hat\btheta_1 - \btheta^*}_2 \lesssim \sqrt{\frac{d\log d\log n_1}{n_1\delta}}$, and argue conditionally on $\hat\btheta_1$. The conditioning is removed at the end of the proof.
For simplicity, we also prove the case $n_2 \leq N_2 P_S$, so that $c_{n,2} = n_2/(N_2 P_S) \leq 1$. The case $N_2 P_S < n_2$ follows identically with $n_2$ replaced by $N_2 P_S$ throughout.
Let $M_n = C\log n_2$ for a sufficiently large constant $C > 0$, and define
\[
\mathcal{E}_i = \big\{\|\bX_i\|_\infty \leq M_n\big\}, \quad \mathcal{E} = \bigcap_{\substack{X_i \in D_2 \\ R_i = 1}} \mathcal{E}_i,
\]
i.e., $\mathcal{E}$ is the event that all sampled data points in Step 2 satisfy the coordinate bound. Note that the stronger choice $M_n = C\log n_2$ (compared to $C\sqrt{\log n}$ in Corollary \ref{cor: random thm for gaussian}) is necessary in the active sampling setting; see Steps 2 and 3 below.
 
We first verify $\PP(\mathcal{E}^c \mid \hat{\btheta}_1) \leq 1/d$. By a union bound,
\begin{align*}
\PP(\mathcal{E}^c \mid \hat{\btheta}_1) &\leq \sum_{X_i \in D_2} \PP\big(R_i = 1,\, \|\bX_i\|_\infty > M_n \mid \hat{\btheta}_1\big)\\
&= N_2 \cdot \PP\big(R_i = 1,\, \|\bX_i\|_\infty > M_n \mid \hat{\btheta}_1\big).
\end{align*}
Since $\PP(R_i = 1 \mid \bX_i, \hat{\btheta}_1) = c_{n,2}\mathbf{1}(\bX_i \in S)$ with $c_{n,2} = n_2/(N_2 P_S)$,
\begin{align*}
N_2 \cdot \PP\big(R_i = 1,\, \|\bX_i\|_\infty > M_n \mid \hat{\btheta}_1\big) &= N_2 \cdot c_{n,2} \cdot \PP\big(\bX \in S,\, \|\bX\|_\infty > M_n \mid \hat{\btheta}_1\big)\\
&= \frac{n_2}{P_S} \cdot \PP\big(\bX \in S,\, \|\bX\|_\infty > M_n \mid \hat{\btheta}_1\big)\\
&\leq \frac{n_2}{P_S} \cdot \PP\big(\|\bX\|_\infty > M_n\big).
\end{align*}
For Gaussian $\bX$, $\PP(\|\bX\|_\infty > M_n) \leq 2d\,e^{-cC^2(\log n_2)^2}$. By Lemmas \ref{lem: slab comparison} and \ref{lem: slab order}, $P_S \asymp P_b^*$ and $P_b^* \geq b\exp\{-C'(\log\tfrac{1}{\delta})^2\}$ for some constant $C' > 0$. Since the condition on $n_1\delta$ forces $\delta \gtrsim 1/n_1$ and $n_1 \leq n_2$, we have $\log(1/\delta) \lesssim \log n_2$ and hence $P_S \geq b\exp\{-C'(\log n_2)^2\}$ after enlarging $C'$, so that
\[
\PP(\mathcal{E}^c \mid \hat{\btheta}_1) \leq \frac{2n_2 d}{b}\exp\Big(-(cC^2 - C')(\log n_2)^2\Big).
\]
Since $n_2 d / b$ is at most polynomial in $n_2$ and $cC^2 > C'$ for $C$ large enough, the right-hand side is super-polynomially small, hence $\PP(\mathcal{E}^c \mid \hat{\btheta}_1) \leq 1/d$. Since the bound is uniform in $\hat{\btheta}_1$, it also holds unconditionally.

\medskip\noindent\textit{Step 1 (Gradient).}
Define $Z_{ij} = \epsilon_i X_{ij} R_i \cdot \mathbf{1}(\mathcal{E}_i)$. Conditional on $\hat{\btheta}_1$, since $D_1 \perp D_2$, $\{Z_{ij}\}_{X_i \in D_2}$ are i.i.d.\ with $|Z_{ij}| \leq M_n$ and $\EE[Z_{ij} \mid \hat{\btheta}_1] = 0$ (since $\EE[\epsilon_i \mid \bX_i, R_i, \hat{\btheta}_1] = 0$ and $\mathbf{1}(\mathcal{E}_i)$ is $\bX_i$-measurable). The same event inclusion and Bernstein argument as in Step 1 of the proof of Corollary \ref{cor: random thm for gaussian} gives
\[
\|\nabla L_{N_2}^{D_2}(\btheta^*)\|_2 \leq C'M_n\sqrt{\frac{n_2\,d\log d}{N_2^2}}
\]
with probability at least $1 - 2/d$. Since the bound does not depend on $\hat{\btheta}_1$, it also holds unconditionally.

\medskip\noindent\textit{Step 2 (Population Hessian).}
Recall that $H_S^* = c_{n,2} P_S\, H_S^{*\prime}$, where $H_S^{*\prime} = \EE[p_{\btheta^*}(\bX)(1-p_{\btheta^*}(\bX)) \tilde \bX \tilde \bX^T \mid \bX \in S, \hat\btheta_1]$. From (\ref{eq: H^*'}), we know that $\lambda_{\min}(H_S^{*\prime}) \geq \kappa_{\delta,b}$ requires $\PP(Y=1 \mid \bX \in S) \geq c > 0$ and $(1-p_{\btheta^*}(\bX))$ bounded away from $0$ on $S$. Without Assumption \ref{ass: coor bound}, we argue as follows. Let $\mathcal{E}_X = \{\|\bX\|_\infty \leq M_n\}$. Since $(1-p_{\btheta^*}(\bX))\tilde{\bX}\tilde{\bX}^T$ is positive semi-definite,
\[
\EE_1\big[(1-p_{\btheta^*}(\bX))\tilde{\bX}\tilde{\bX}^T \mid \bX \in S\big] \succeq \EE_1\big[(1-p_{\btheta^*}(\bX))\tilde{\bX}\tilde{\bX}^T \mathbf{1}(\mathcal{E}_X) \mid \bX \in S\big].
\]
On $\mathcal{E}_X \cap S$, we have $|\btheta^{*T}\tilde{\bX}| \leq b + \|\hat{\btheta}_1 - \btheta^*\|\sqrt{1+dM_n^2} \leq b + C'$, so $(1-p_{\btheta^*}(\bX)) \geq 1 - \sigma(b+C') := c' > 0$. Hence
\[
\EE_1\big[(1-p_{\btheta^*}(\bX))\tilde{\bX}\tilde{\bX}^T \mid \bX \in S\big] \succeq c' \cdot \EE_1\big[\tilde{\bX}\tilde{\bX}^T \mathbf{1}(\mathcal{E}_X) \mid \bX \in S\big].
\]
The truncation remainder satisfies
\[
\big\|\EE_1\big[\tilde{\bX}\tilde{\bX}^T \mathbf{1}(\mathcal{E}_X^c) \mid \bX \in S\big]\big\|_{\mathrm{op}} \leq \frac{\EE_1\big[\|\tilde{\bX}\|^2 \mathbf{1}(\|\bX\|_\infty > M_n) \mathbf{1}(\bX \in S)\big]}{\PP_1(\bX \in S)}\leq \frac{\sqrt{\EE_1[\|\tilde{\bX}\|^4]} \cdot \sqrt{\PP_1(\|\bX\|_\infty > M_n)}}{\PP_1(\bX \in S)}.
\]
Since $\EE_1[\|\tilde{\bX}\|^4] \lesssim d^2$, $\PP_1(\|\bX\|_\infty > M_n) \leq 2d\,e^{-cC^2(\log n_2)^2}$, and $\PP_1(\bX \in S) \geq b\exp\{-C'(\log\tfrac{1}{\delta})^2\}$ with $\log(1/\delta) \lesssim \log n_2$, we have $\PP_1(\bX \in S) \geq b\exp\{-C'(\log n_2)^2\}$ and the ratio is bounded by
\[
\frac{d}{b}\exp\Big(-(cC^2/2 - C')(\log n_2)^2\Big),
\]
which tends to $0$ super-polynomially fast for $C$ large enough. Therefore $\lambda_{\min}\big(\EE_1[\tilde{\bX}\tilde{\bX}^T \mathbf{1}(\mathcal{E}_X) \mid \bX \in S]\big)$ has the same order as $\lambda_{\min}\big(\EE_1[\tilde{\bX}\tilde{\bX}^T \mid \bX \in S]\big)$, and $\kappa_{\delta,b}$ is unchanged. This is also the reason $M_n = C\sqrt{\log n_2}$ is insufficient in the active setting: the Gaussian tail $e^{-cM_n^2/2} = e^{-c\log n_2/2}$ would not dominate $e^{C'(\log 1/\delta)^2}$.

Similarly, $\PP(Y=1 \mid \bX \in S) = \EE[\sigma(\btheta^{*T}\tilde{\bX}) \mid \bX \in S] \geq \sigma(-b-C') \cdot \PP(\mathcal{E}_X \mid \bX \in S) \geq c > 0$ by the same bound on $\PP(\mathcal{E}_X^c \mid \bX \in S)$.

Since $\norm{\bbeta^*}_2 \asymp 1$ under the Gaussian model, as shown in the proof of Corollary \ref{cor: random thm for gaussian}, the condition $\norm{\bbeta^*}_2 \gtrsim 1$ of (\ref{ineq: kappa}) holds. It remains to compute of $\kappa_{\delta,b}$ via equation (\ref{ineq: kappa}) which states that $\kappa_{\delta,b} \geq \frac{\min\{\tilde c_{\delta,b}, \tau^2\}}{(\log \frac{1}{\delta})^2}$ for $\tilde c_{\delta,b} = \EE\left[C(q(Z_1)) \mid Z_1 \in I)\right]$, $C(x) = \frac{\int_x^\infty g_1(u) \ du}{2 g_1(x)}$, $q(t) = \frac{(t-\mu_1)^2}{\Sigma_{11}}$ and $\tau^2 = \Var_1(Z_1 \mid Z_1 \in I)$.
For Gaussian distribution, $g_1(t) = e^{-\frac{t}{2}}$. Thus,
\[
C(x) = \frac{\int_x^\infty g_1(u) \ du}{2 g_1(x)} = \frac{\int_x^\infty e^{-u/2} \ du}{2 e^{-x/2}} = 1,
\]
which gives $\tilde c_{\delta,b} \asymp 1$. By Lemma \ref{lem: conditional var in 1 dim sharp}, we get $\tau^2 \gtrsim \min(h^2,\frac{1}{\lambda^2})$ for $\lambda = \sup_{t \in I} \left|\frac{\phi'(t)}{\phi(t)} \right| = \sup_{t \in I} \left|\frac{d}{dt} \log \phi(t)\right|$, where $\phi$ is the density function for $Z_1 \mid Y=1$. Plugging in density of Gaussian distribution, we get
\[
\lambda \asymp \log \frac{1}{\delta}, \tau^2 \gtrsim \min(b^2, \frac{1}{(\log 1/\delta)^2})
\]
since $Z_1 \mid Y=1$ is Gaussian with $|\frac{d}{dt}\log \phi(t)| = |t - v_{11}|/\Lambda_{11}$, and on $I$ centered at $-\hat\alpha_1/\|\hat\beta_1\| \asymp \log \frac{1}{\delta}$, the supremum is of order $\log \frac{1}{\delta}$. If we choose $b$ to be a constant, we obtain $\tau^2 \gtrsim \frac{1}{(\log 1/\delta)^2}$, and hence $\kappa_{\delta,b} \geq \frac{\min\{\tilde c_{\delta,b}, \tau^2\}}{(\log 1/\delta)^2} \gtrsim \frac{1}{(\log 1/\delta)^4}$. In conclusion, $\lambda_{\min}(H_S^{*}) \geq C'\frac{n_2}{N_2}\kappa_{\delta,b} \geq C\frac{n_2}{N_2}\frac{1}{(\log 1/\delta)^4}$.

\medskip\noindent\textit{Step 3 (Concentration).}
Define $\bS_i = w_{\btheta^*}(\bX_i)\tilde{\bX}_i\tilde{\bX}_i^T R_i$ and $\bS_i' = \bS_i \cdot \mathbf{1}(\mathcal{E}_i)$. Conditional on $\hat{\btheta}_1$, $\{\bS_i'\}_{X_i \in D_2}$ are i.i.d.\ with $\|\bS_i'\|_{\mathrm{op}} \leq C'd(\log n_2)^2$. On $\mathcal{E}$, $\bS_i' = \bS_i$, so
\[
\nabla^2 L_{N_2}^{D_2}(\btheta^*) - H_S^* = \frac{1}{N_2}\sum_{X_i \in D_2}(\bS_i' - \EE\bS_i') + (\EE\bS_i' - \EE\bS_i).
\]
The bias term satisfies
\[
\|\EE\bS_i - \EE\bS_i'\|_{\mathrm{op}} = \frac{n_2}{N_2}\big\|\EE\big[w_{\btheta^*}(\bX)\tilde{\bX}\tilde{\bX}^T \mathbf{1}(\|\bX\|_\infty > M_n) \mid \bX \in S\big]\big\|_{\mathrm{op}}.
\]
By Cauchy--Schwarz,
\[
\|\EE\bS_i - \EE\bS_i'\|_{\mathrm{op}} \leq \frac{n_2}{N_2} \cdot \frac{d}{b}\exp\Big(-\tfrac{cC^2}{2}(\log n_2)^2 + C'(\log\tfrac{1}{\delta})^2\Big),
\]
which is negligible compared to the target $t = Cn_2\kappa_{\delta,b}/(2N_2)$.

The centered term is bounded by Matrix Bernstein (Lemma \ref{lem: matrix bernstein}) as in Step 3 of the proof of Theorem \ref{thm: para bound for active}, with variance $v(Z) \leq C''n_2 d^2(\log n_2)^4$ and operator bound $L = C'd(\log n_2)^2$. By event inclusion,
\[
\big\|\nabla^2 L_{N_2}^{D_2}(\btheta^*) - H_S^*\big\|_{\mathrm{op}} \leq \frac{Cn_2\kappa_{\delta,b}}{2N_2}
\]
with probability at least $1 - 2/d$, under condition $n_2 \gtrsim d^2(\log n_2)^4\log d / \kappa_{\delta,b}^2$.

\medskip\noindent\textit{Step 4 (Perturbation).}
On $\mathcal{E}$, the mean value theorem gives
\[
\big\|\nabla^2 L_{N_2}^{D_2}(\btheta) - \nabla^2 L_{N_2}^{D_2}(\btheta^*)\big\|_{\mathrm{op}} \lesssim \frac{r(dM_n^2)^{3/2}}{N_2}\sum_{X_i \in D_2}R_i.
\]
Since $R_i \in \{0,1\}$ are already bounded, no truncation is needed for $\sum R_i$. Bernstein's inequality gives $\sum R_i \leq 2n_2$ with probability at least $1 - 1/d$. Define $\mathcal{F} = \{\sum R_i \leq 2n_2\}$. On $\mathcal{E} \cap \mathcal{F}$,
\[
\big\|\nabla^2 L_{N_2}^{D_2}(\btheta) - \nabla^2 L_{N_2}^{D_2}(\btheta^*)\big\|_{\mathrm{op}} \leq C'\frac{n_2}{N_2}r\,d^{3/2}(\log n_2)^3.
\]
Taking $r_0 = \frac{C\kappa_{\delta,b}}{4C'd^{3/2}(\log n_2)^3}$, the perturbation bound is at most $\frac{Cn_2\kappa_{\delta,b}}{4N_2}$, and by event inclusion,
\[
\PP\Big(\big\|\nabla^2 L_{N_2}^{D_2}(\btheta) - \nabla^2 L_{N_2}^{D_2}(\btheta^*)\big\|_{\mathrm{op}} > \frac{Cn_2\kappa_{\delta,b}}{4N_2}\Big) \leq \PP(\mathcal{E}^c) + \PP(\mathcal{F}^c) \leq \frac{2}{d}.
\]

\medskip\noindent\textit{Step 5 (Localization).}
This step is the same as Step 5 in the proof of Theorem \ref{thm: para bound for active}. Combining all bounds via a union bound, we obtain
\[
\|\thact - \btheta^*\|_2 \lesssim \frac{M_n}{\kappa_{\delta,b}}\sqrt{\frac{d\log d}{n_2}}
\]
with probability at least $1 - C/d$, given $\hat\btheta_1$. Substituting $M_n = C\log n_2$ and $\kappa_{\delta,b} \asymp (\log\tfrac{1}{\delta})^{-4}$, and recalling that $n_2$ is replaced by $N_2 P_S$ when $N_2 P_S < n_2$, we obtain 
\begin{equation}\label{eq_est_active_cond}
\|\thact - \btheta^*\|_2 \lesssim \Big(\log\frac{1}{\delta}\Big)^4 \log n_2 \sqrt{\frac{d\log d}{\min(n_2, N_2 P_S)}}. 
\end{equation}
The above bound holds conditionally on $\hat\btheta_1$. By Corollary \ref{cor: random thm for gaussian} applied to the pilot estimator, we have $\norm{\hat\btheta_1 - \btheta^*}_2 \lesssim \sqrt{\frac{d\log d\log n_1}{n_1\delta}}$ holds with probability at least $1 - C/d$. For any such $\hat\btheta_1$, that is under the event $\mathcal G$, Lemma \ref{lem: slab comparison} gives $P_S \asymp P_b^*$. Hence the condition on $\min(n_2, N_2 P_b^*)$ implies the same condition with $P_S$ in place of $P_b^*$, and (\ref{eq_est_active_cond}) holds with $P_S$ replaced by $P_b^*$. A union bound argument gives the stated unconditional bound with probability at least $1 - C/d$. Finally, the order of $P_b^*$ follows from Lemma \ref{lem: slab order} with $a = b$.
\end{proof}




\subsection{Further Discussions of Minimax Lower Bound}\label{sec: verify-class}
This section supplements Section \ref{sec: lower-bound} in three parts. We first discuss condition (d) of the sampling class \eqref{eq: sampling class}. We then show that the region-based sampling scheme in Remark \ref{rmk: region-based example} belongs to this class under some regularity conditions (Proposition \ref{prop: ex2 belongs to sampling class}). Finally, we consider the local class $\mathcal P(\btheta_0, r)$ around the Gaussian model $P_{\btheta_0}$ in Section \ref{sec: lower-bound}. We show that the sampling scheme of Algorithm \ref{algo: adaptive} belongs to $\mathcal Q_n(\mathcal P(\btheta_0, r), \rho^+_{\delta}, \bar P)$ with $\rho^+_{\delta} \asymp (\log\frac{1}{\delta})^2$ and $\bar P = P_b^*$ (Proposition \ref{prop: algo in local class}), and that the bound in Corollary \ref{cor: adaptive-gaussian} holds uniformly over $\mathcal P(\btheta_0, r)$ (Remark \ref{rmk: local upper bound}).

Under conditions (a) and (b) in \eqref{eq: sampling class}, $\EE_{\btheta^*}[R_i Y_i \mid \bX_1, \dots, \bX_N, \bar H_{i-1}] = Q_i\, p_{\btheta^*}(\bX_i)$, so that \[ \sum_{i=1}^{N} \EE_{\btheta^*}\big[ Q_i\, p_{\btheta^*}(\bX_i)\, \bX_i \bX_i^T \big] = \EE_{\btheta^*}\Big[ \sum_{i=1}^{N} R_i Y_i \bX_i \bX_i^T \Big]. \] Hence condition (d) bounds the second moment matrix of the labeled observations from the minority class. The right-hand side reflects three bounds on the expected number of such observations. It is at most the label budget $n$. On the part of the pool where a sampling scheme concentrates its labels, whose fraction is bounded by $\bar P$, there are at most $N\bar P$ data points in expectation. On the rest of the pool, the scheme samples at a rate comparable to random sampling, so a budget of $n$ labels collects at most an order of $n\delta$ such observations. The parameter $\rho^+_{\delta}$ accommodates distribution-specific factors and typically grows only polylogarithmically in $1/\delta$. 

We now turn to the region-based sampling scheme in Remark \ref{rmk: region-based example}.

\begin{proposition}\label{prop: ex2 belongs to sampling class}
Suppose Assumption \ref{ass: moments} holds, and the region-based sampling scheme in Remark \ref{rmk: region-based example} satisfies conditions (a)--(c) in \eqref{eq: sampling class}. In addition, suppose that there exist a partition $\{1, \dots, K\} = \mathcal{A}_1 \cup \mathcal{A}_2$, events $\mathcal{G}_i \in \sigma(\bar O_{i-1})$ with $\sum_{i=1}^{N} \PP(\mathcal{G}_i^c) \le C_2\, n$, and a constant $C_2 > 0$, such that:
\begin{itemize}
  \item[(A1)] on the event $\mathcal{G}_i$, $\displaystyle\sum_{k \in \mathcal{A}_1} \PP_{\btheta^*}\big( \bX_i \in S_i^{(k)} \,\big|\, \bar O_{i-1} \big) \le C_2\, \bar P$ for all $1 \le i \le N$;
  \item[(A2)] $g_i^{(k)} \le C_2\, n / N$ for all $1 \le i \le N$ and all $k \in \mathcal{A}_2$;
  \item[(A3)] on the event $\mathcal{G}_i$, $\displaystyle\max_{k \in \mathcal{A}_1}\, \lambda_{\max}\Big( \EE\big[ \bX \bX^T \,\big|\, \bX \in S_i^{(k)}, \bar O_{i-1} \big] \Big) \le \rho^+_{\delta}$ for all $1 \le i \le N$.
\end{itemize}
Then $Q \in \mathcal Q_n(\btheta^*, \rho^+_{\delta}, \bar P)$.
\end{proposition}

\begin{proof}[\textbf{\upshape Proof of Proposition \ref{prop: ex2 belongs to sampling class}}]
Conditions (a)--(c) hold by assumption, so it remains to verify (d). Recall that $\bar O_{i-1} = \{O_1, \dots, O_{i-1}\}$. Under the scheme \eqref{eq: region-sampling}, each $Q_k$ depends only on $(\bX_k, \bar O_{k-1})$, so $\bar O_{i-1}$ is generated without using $\bX_i$, and thus $\bX_i$ is independent of $\bar O_{i-1}$ for all $1 \le i \le N$. Fix an arbitrary unit vector $\bv \in \RR^d$. By the tower property, the budget constraint (c) can be written as
\begin{equation}\label{eq: budget expand}
    \sum_{i=1}^N \EE[Q_i] = \sum_{i=1}^N \sum_{k=1}^K \EE\left[g_i^{(k)}(\bar O_{i-1})\, \PP(\bX_i \in S_i^{(k)} \mid \bar O_{i-1}) \right] \leq n.
\end{equation}

By the same conditioning argument,
\begin{equation}\label{eq: d2 expand}
    \sum_{i=1}^N \EE\left[Q_i\, p_{\btheta^*}(\bX_i) (\bv^T \bX_i)^2\right] = \sum_{i=1}^N \sum_{k=1}^K \EE\left[g_i^{(k)}(\bar O_{i-1})\, \EE\left( p_{\btheta^*}(\bX_i) (\bv^T \bX_i)^2 \ind(\bX_i \in S_i^{(k)}) \mid \bar O_{i-1} \right)\right].
\end{equation}
We bound the contributions of $k \in \mathcal{A}_1$ on the event $\mathcal{G}_i$, $k \in \mathcal{A}_1$ on the event $\mathcal{G}_i^c$, and $k \in \mathcal{A}_2$, separately. For $k \in \mathcal{A}_1$, on the event $\mathcal{G}_i$, using $p_{\btheta^*}(\bx) \le 1$ and $g_i^{(k)} \le 1$, conditions (A3) and (A1) give
\[
    \sum_{k \in \mathcal{A}_1} g_i^{(k)}(\bar O_{i-1})\, \EE\left( p_{\btheta^*}(\bX_i) (\bv^T \bX_i)^2 \ind(\bX_i \in S_i^{(k)}) \mid \bar O_{i-1} \right) \le \rho^+_{\delta} \sum_{k \in \mathcal{A}_1} \PP(\bX_i \in S_i^{(k)} \mid \bar O_{i-1}) \le C_2\, \rho^+_{\delta}\, \bar P,
\]
and hence this part is at most $C_2\, \rho^+_{\delta}\, N \bar P$. If we keep $g_i^{(k)}$ instead of bounding it by one, then $p_{\btheta^*}(\bx) \le 1$, condition (A3) and \eqref{eq: budget expand} show that this part is also at most
\[
    \rho^+_{\delta} \sum_{i=1}^N \sum_{k \in \mathcal{A}_1} \EE\left[g_i^{(k)}(\bar O_{i-1})\, \PP(\bX_i \in S_i^{(k)} \mid \bar O_{i-1})\right] \le \rho^+_{\delta}\, n.
\]
On the event $\mathcal{G}_i^c$, by the Bayes formula \eqref{eq: bayes density}, $p_{\btheta^*}(\bx) f(\bx) = \delta f_1(\bx)$, we have
\[
    \EE\left( p_{\btheta^*}(\bX_i) (\bv^T \bX_i)^2 \ind(\bX_i \in S_i^{(k)}) \mid \bar O_{i-1} \right) = \delta\, \EE_1\left( (\bv^T \bX_i)^2 \ind(\bX_i \in S_i^{(k)}) \mid \bar O_{i-1} \right) \le C\, \delta,
\]
where the inequality follows from Assumption \ref{ass: moments}. Using $g_i^{(k)} \le 1$ and $K = O(1)$, this part is at most
\[
    C\, K\, \delta \sum_{i=1}^N \PP(\mathcal{G}_i^c) \le C'\, n\delta.
\]
For $k \in \mathcal{A}_2$, condition (A2) and the Bayes formula give
\[
    \sum_{i=1}^N \sum_{k \in \mathcal{A}_2} \EE\left[g_i^{(k)}(\bar O_{i-1})\, p_{\btheta^*}(\bX_i) (\bv^T \bX_i)^2 \ind(\bX_i \in S_i^{(k)}) \right] \le \frac{C_2 n}{N} \cdot N \delta\, \EE_1\left[ (\bv^T \bX)^2 \right] \le C\, n\delta.
\]
Summing up the three bounds, we obtain
\[
    \sum_{i=1}^N \EE\left[Q_i\, p_{\btheta^*}(\bX_i) (\bv^T \bX_i)^2\right] \le \rho^+_{\delta} \min(n,\, C_2 N \bar P) + (C + C')\, n\delta \lesssim \rho^+_{\delta} \big\{ n \wedge (N \bar P + n\delta) \big\},
\]
where the last step uses $\rho^+_{\delta} \ge 1$ and $\delta \le 1$. Hence condition (d) follows, which completes the proof.
\end{proof}

We next show that the sampling scheme of Algorithm \ref{algo: adaptive} belongs to the sampling class over the local class $\mathcal P(\btheta_0, r)$ in Section \ref{sec: lower-bound}, with the same $\rho^+_{\delta}$ and $\bar P$ for all distributions in the class. As in the proof of Theorem \ref{thm: lower-bound}, for $\btheta \in \RR^{d+1}$, $P_{\btheta}$ denotes the joint distribution of $(\bX, Y)$ under which $\bX$ has density $f$ and $Y$ given $\bX$ follows the logistic model with parameter $\btheta$. We write $\delta = \PP_{\btheta_0}(Y = 1)$. The probability of an event that involves $\bX$ only is the same under every $P_{\btheta}$ and is written as $\PP$.

The following lemma shows that, under the Gaussian model, the probability that $\bX$ falls in a slab around the decision boundary is stable under small perturbations of the parameter. It is used in the proof of Proposition \ref{prop: algo in local class} and in Remark \ref{rmk: local upper bound}.

\begin{lemma}\label{lem: slab perturbation}
Let $L$ and $\Delta^2$ be defined as in Lemma \ref{lem: slab comparison} and suppose $L \geq 1$. For any fixed constant $a > 0$, there exist constants $c_1, C > 0$ such that, for any $\btheta \in \RR^{d+1}$ with $\norm{\btheta - \btheta_0}_2 \leq r \leq c_1$ and any $0 < a' \leq a$,
\begin{equation}\label{eq: slab perturbation}
e^{-C r L^2}\; \PP\big(|\btheta_0^{T}\tilde{\bX}| \leq a'\big) \;\leq\; \PP\big(|\btheta^{T}\tilde{\bX}| \leq a'\big) \;\leq\; e^{C r L^2}\; \PP\big(|\btheta_0^{T}\tilde{\bX}| \leq a'\big).
\end{equation}
In particular, if $r (\log\frac{1}{\delta})^2 \lesssim 1$, then $\PP(|\btheta^{T}\tilde{\bX}| \leq a') \asymp \PP(|\btheta_0^{T}\tilde{\bX}| \leq a')$.
\end{lemma}
\begin{proof}
Conditional on $Y = k$ under $P_{\btheta_0}$, $\bX$ follows $N_d(\bmu_k, \Sigma)$, so $\btheta^{T}\tilde{\bX}$ follows $N(m_k, v)$ and $\btheta_0^{T}\tilde{\bX}$ follows $N(m_k^*, \Delta^2)$, where
\[
m_k = \alpha + \bbeta^T\bmu_k, \qquad v = \bbeta^T\Sigma\bbeta, \qquad m_1^* = -L + \frac{\Delta^2}{2}, \qquad m_0^* = -L - \frac{\Delta^2}{2}.
\]
Here the expressions of $m_k^*$ and the variance $\Delta^2$ follow from the expressions of $\alpha_0$ and $\bbeta_0$ in Corollary \ref{cor: random thm for gaussian}. Since $\norm{\bmu_k}_2$, $\norm{\Sigma}_{op}$ and $\norm{\bbeta_0}_2$ are bounded,
\[
|m_k - m_k^*| = \big|(\alpha - \alpha_0) + (\bbeta - \bbeta_0)^T\bmu_k\big| \lesssim r, \qquad |v - \Delta^2| = |(\bbeta - \bbeta_0)^T\Sigma(\bbeta + \bbeta_0)| \lesssim r.
\]
Since $\Delta^2$ is bounded above and below by positive constants, we can choose $c_1$ such that $v \geq \Delta^2/2$ whenever $r \leq c_1$. Let $\varphi_{m, w}$ denote the density of $N(m, w)$. A direct calculation gives
\[
\log\frac{\varphi_{m_k, v}(z)}{\varphi_{m_k^*, \Delta^2}(z)} = \frac{1}{2}\log\frac{\Delta^2}{v} + \frac{(z - m_k^*)^2\, (v - \Delta^2)}{2\Delta^2 v} + \frac{(m_k - m_k^*)(2z - m_k - m_k^*)}{2v}.
\]
For $|z| \leq a$, we have $|z - m_k^*| \lesssim L$ and $|2z - m_k - m_k^*| \lesssim L$ since $L \geq 1$. Hence the three terms on the right-hand side are at most of order $r$, $r L^2$ and $r L$ in absolute value, and there exists a constant $C > 0$ such that
\[
e^{-C r L^2} \leq \frac{\varphi_{m_k, v}(z)}{\varphi_{m_k^*, \Delta^2}(z)} \leq e^{C r L^2}, \qquad |z| \leq a, \;\; k = 0, 1.
\]
Integrating over $z \in [-a', a']$ with $0 < a' \leq a$ and taking the average over $k$ with weights $\delta$ and $1 - \delta$, we obtain \eqref{eq: slab perturbation}. The last claim follows from $L \leq \log\frac{1}{\delta}$.
\end{proof}

The next lemma shows that $P_{\btheta}$ belongs to the class $\mathcal P$ in \eqref{eq: dist-class} when $\btheta$ is close to $\btheta_0$.

\begin{lemma}\label{lem: local class}
There exists a constant $c_1 > 0$ such that, if $r \leq c_1$, then $P_{\btheta} \in \mathcal P$ for all $\btheta$ with $\norm{\btheta - \btheta_0}_2 \leq r$. Moreover, $\PP_{\btheta}(Y = 1) \asymp \delta$ uniformly over such $\btheta$.
\end{lemma}
\begin{proof}
Fix $\btheta = (\alpha, \bbeta^T)^T$ with $\norm{\btheta - \btheta_0}_2 \leq r$. In this proof, $(\bX, Y)$ denotes a generic observation and $\EE_{\btheta}$ denotes the expectation under $P_{\btheta}$. Recall that $\bX$ given $Y = k$ follows $N_d(\bmu_k, \Sigma)$ under $P_{\btheta_0}$, and that $\bmu_k(\btheta)$ and $\Sigma_k(\btheta)$ denote the mean and the covariance matrix of $\bX$ given $Y = k$ under $P_{\btheta}$. We verify conditions (ii), (iii) and (i) in \eqref{eq: dist-class} for $\btheta$ as follows.

\medskip\noindent\textit{Condition (ii).} As shown in the proof of Corollary \ref{cor: random thm for gaussian}, $\alpha_0 = \log\delta + O(1)$ and $\norm{\bbeta_0}_2 \asymp 1$. Since $|\alpha - \alpha_0| \leq r$ and $\big|\norm{\bbeta}_2 - \norm{\bbeta_0}_2\big| \leq r$, we have $\alpha = \log\delta + O(1)$ and $\norm{\bbeta}_2 \asymp 1$ when $c_1$ is sufficiently small. Hence condition (ii) holds for $\btheta$, since the constants $C$ and $C'$ in \eqref{eq: dist-class} are sufficiently large.

\medskip\noindent\textit{Condition (iii).} Since $\bX$ has density $f$, the distribution of $\bbeta^T\bX$ is a mixture of $N(\bbeta^T\bmu_1, \bbeta^T\Sigma\bbeta)$ and $N(\bbeta^T\bmu_0, \bbeta^T\Sigma\bbeta)$ with weights $\delta$ and $1 - \delta$. Since $\norm{\bbeta}_2 \asymp 1$, we have $\bbeta \neq 0$. Hence the density of $\bbeta^T\bX$ is continuous and positive on $\RR$, and condition (iii) holds for $\btheta$.

\medskip\noindent\textit{Condition (i).} The quantities in condition (i) are moments of $\bX$ given $Y = k$. Under $P_{\btheta}$ with $\btheta \neq \btheta_0$, the distribution of $\bX$ given $Y = k$ is no longer Gaussian, and we compare its moments with those under $P_{\btheta_0}$. Specifically, we show that for $k = 0, 1$ and any function $g$ with $\EE_{\btheta_0}[g(\bX)^2 \mid Y = k] < \infty$,
\begin{equation}\label{eq: ratio E}
\big|\EE_{\btheta}[g(\bX) \mid Y = k] - \EE_{\btheta_0}[g(\bX) \mid Y = k]\big| \lesssim r\, \Big(\EE_{\btheta_0}[g(\bX)^2 \mid Y = k]\Big)^{1/2}.
\end{equation}
We first show that \eqref{eq: ratio E} implies condition (i). Since $\norm{\bmu_k}_2$ and $\norm{\Sigma}_{op}$ are bounded, the functions $g(\bx) = \bv^T\bx$ and $g(\bx) = (\bv^T\bx)^2$ with any unit vector $\bv \in \RR^d$, and the function $g(\bx) = (\bv^T\tilde\bx)^4$ with any unit vector $\bv \in \RR^{d+1}$, satisfy $\EE_{\btheta_0}[g(\bX)^2 \mid Y = k] \lesssim 1$. Applying \eqref{eq: ratio E} to these functions, we obtain, uniformly over $\bv$,
\begin{align*}
\big|\bv^T(\bmu_k(\btheta) - \bmu_k)\big| &\lesssim r,\\
\big|\EE_{\btheta}[(\bv^T\bX)^2 \mid Y = k] - \EE_{\btheta_0}[(\bv^T\bX)^2 \mid Y = k]\big| &\lesssim r,\\
\big|\EE_{\btheta}[(\bv^T\tilde\bX)^4 \mid Y = 1] - \EE_{\btheta_0}[(\bv^T\tilde\bX)^4 \mid Y = 1]\big| &\lesssim r.
\end{align*}
Since $\bv^T\Sigma_k(\btheta)\bv = \EE_{\btheta}[(\bv^T\bX)^2 \mid Y = k] - (\bv^T\bmu_k(\btheta))^2$, the first two bounds give
\[
\norm{\bmu_k(\btheta) - \bmu_k}_2 \lesssim r \qquad \text{and} \qquad \norm{\Sigma_k(\btheta) - \Sigma}_{op} \lesssim r.
\]
Under $P_{\btheta_0}$, we have $\norm{\bmu_k}_2 \lesssim 1$, $\lambda_{\min}(\Sigma) \gtrsim 1$, $\lambda_{\max}(\Sigma) \lesssim 1$ and $\EE_{\btheta_0}[(\bv^T\tilde\bX)^4 \mid Y = 1] \lesssim 1$. Since $r \leq c_1$, the bounds above imply that, when $c_1$ is sufficiently small,
\[
\norm{\bmu_k(\btheta)}_2 \lesssim 1, \qquad \lambda_{\min}(\Sigma_1(\btheta)) \gtrsim 1, \qquad \lambda_{\max}(\Sigma_k(\btheta)) \lesssim 1, \qquad \EE_{\btheta}[(\bv^T\tilde\bX)^4 \mid Y = 1] \lesssim 1.
\]
Hence condition (i) holds for $\btheta$, since the constants $C$ and $C_0$ in \eqref{eq: dist-class} are sufficiently large and $c_0$ is sufficiently small.

It remains to prove \eqref{eq: ratio E}. Let $\Delta = (\btheta - \btheta_0)^T\tilde\bX$ and
\[
u_1(\bX) = \frac{p_{\btheta}(\bX)}{p_{\btheta_0}(\bX)}, \qquad u_0(\bX) = \frac{1 - p_{\btheta}(\bX)}{1 - p_{\btheta_0}(\bX)}.
\]
Since $\bX$ has density $f$ under both $P_{\btheta}$ and $P_{\btheta_0}$,
\begin{equation}\label{eq: ratio id}
\begin{aligned}
\EE_{\btheta}[g(\bX) \ind\{Y = 1\}] &= \int g(\bx) p_{\btheta}(\bx) f(\bx) \; d\bx = \int g(\bx) u_1(\bx) p_{\btheta_0}(\bx) f(\bx) \; d\bx\\
&= \EE_{\btheta_0}[g(\bX) u_1(\bX) \ind\{Y = 1\}],
\end{aligned}
\end{equation}
and similarly $\EE_{\btheta}[g(\bX) \ind\{Y = 0\}] = \EE_{\btheta_0}[g(\bX) u_0(\bX) \ind\{Y = 0\}]$. Applying these identities to $g$ and to the constant function $1$, we obtain
\begin{equation}\label{eq: ratio f}
\EE_{\btheta}[g(\bX) \mid Y = k] = \frac{\EE_{\btheta_0}[g(\bX) u_k(\bX) \mid Y = k]}{\EE_{\btheta_0}[u_k(\bX) \mid Y = k]}, \qquad k = 0, 1.
\end{equation}
We next bound $u_k(\bX) - 1$. Since $(\log \sigma(t))' = 1 - \sigma(t) \in (0, 1)$ and $(\log(1 - \sigma(t)))' = -\sigma(t) \in (-1, 0)$, the mean value theorem gives $|\log u_k(\bX)| \leq |\Delta|$, and thus
\begin{equation}\label{eq: ratio p}
|u_k(\bX) - 1| \leq e^{|\Delta|} - 1 \leq |\Delta| e^{|\Delta|}, \qquad k = 0, 1.
\end{equation}
Under $P_{\btheta_0}$, conditional on $Y = k$, $\Delta$ follows $N(m_k, s^2)$, where $m_k = (\alpha - \alpha_0) + (\bbeta - \bbeta_0)^T\bmu_k$ and $s^2 = (\bbeta - \bbeta_0)^T\Sigma(\bbeta - \bbeta_0)$ satisfy $|m_k| \lesssim r$ and $s^2 \lesssim r^2$, since $\norm{\btheta - \btheta_0}_2 \leq r$. Hence
\begin{align*}
\EE_{\btheta_0}[\Delta^4 \mid Y = k] &= m_k^4 + 6 m_k^2 s^2 + 3 s^4 \lesssim r^4,\\
\EE_{\btheta_0}[e^{4|\Delta|} \mid Y = k] &\leq e^{4 m_k + 8 s^2} + e^{-4 m_k + 8 s^2} \lesssim 1.
\end{align*}
By \eqref{eq: ratio p} and the Cauchy--Schwarz inequality,
\begin{equation}\label{eq: ratio delta}
\Big(\EE_{\btheta_0}[(u_k(\bX) - 1)^2 \mid Y = k]\Big)^{1/2} \leq \Big(\EE_{\btheta_0}[\Delta^4 \mid Y = k]\Big)^{1/4} \Big(\EE_{\btheta_0}[e^{4|\Delta|} \mid Y = k]\Big)^{1/4} \lesssim r.
\end{equation}
In particular, $\EE_{\btheta_0}[u_k(\bX) \mid Y = k] \geq 1/2$ when $c_1$ is sufficiently small. By \eqref{eq: ratio f}, the difference $\EE_{\btheta}[g(\bX) \mid Y = k] - \EE_{\btheta_0}[g(\bX) \mid Y = k]$ equals
\[
\frac{\EE_{\btheta_0}[g(\bX)(u_k(\bX) - 1) \mid Y = k] - \EE_{\btheta_0}[g(\bX) \mid Y = k]\, \EE_{\btheta_0}[u_k(\bX) - 1 \mid Y = k]}{\EE_{\btheta_0}[u_k(\bX) \mid Y = k]}.
\]
By the Cauchy--Schwarz inequality, the numerator is at most
\[
2 \Big(\EE_{\btheta_0}[g(\bX)^2 \mid Y = k]\Big)^{1/2} \Big(\EE_{\btheta_0}[(u_k(\bX) - 1)^2 \mid Y = k]\Big)^{1/2}
\]
in absolute value. Together with \eqref{eq: ratio delta}, this proves \eqref{eq: ratio E}. Therefore $P_{\btheta} \in \mathcal P$.

For the last claim, \eqref{eq: ratio id} with $g = 1$ gives $\PP_{\btheta}(Y = 1) = \delta\, \EE_{\btheta_0}[u_1(\bX) \mid Y = 1]$, and $\big|\EE_{\btheta_0}[u_1(\bX) \mid Y = 1] - 1\big| \lesssim r$ by \eqref{eq: ratio delta}. Hence $\PP_{\btheta}(Y = 1) \asymp \delta$ when $c_1$ is sufficiently small. All constants above depend only on the constants in Corollary \ref{cor: random thm for gaussian}, so the bounds are uniform over $P_{\btheta} \in \mathcal P(\btheta_0, r)$.
\end{proof}

\begin{proposition}\label{prop: algo in local class}
Let $b > 0$ be a fixed bandwidth. Suppose $N_1 \asymp N_2 \asymp N$, $r \leq c_1 (\log\frac{1}{\delta})^{-2}$ for a sufficiently small constant $c_1 > 0$, and
\begin{equation}\label{eq: step1 local}
n_1 \delta \gtrsim d^2 (\log N)^5 \Big(\log\frac{1}{\delta}\Big)^2.
\end{equation}
Then the sampling scheme $Q$ of Algorithm \ref{algo: adaptive} is a special case of the region-based scheme in Remark \ref{rmk: region-based example} with $K = 3$, and $Q \in \mathcal Q_n(\mathcal P(\btheta_0, r), \rho^+_{\delta}, \bar P)$ with $\rho^+_{\delta} \asymp (\log\frac{1}{\delta})^2$ and $\bar P = P_b^*$, where $P_b^* = \PP(|\btheta_0^T\tilde\bX| \leq b)$ is the quantity in Corollary \ref{cor: active thm for gaussian}.
\end{proposition}

\begin{proof}
Fix $P_{\btheta^*} \in \mathcal P(\btheta_0, r)$ and suppose the data are generated from $P_{\btheta^*}$. Here $\btheta^*$ is the true parameter, which can be any point with $\norm{\btheta^* - \btheta_0}_2 \leq r$, whereas $\btheta_0$ is the parameter of the Gaussian model, and $\delta$, $L$, $\Delta^2$ and $P_b^*$ are defined under $P_{\btheta_0}$. By Lemma \ref{lem: local class}, $P_{\btheta^*}$ satisfies Assumption \ref{ass: moments} and its minority proportion $\PP_{\btheta^*}(Y = 1)$ is of the same order as $\delta$. Hence, by Proposition \ref{prop: ex2 belongs to sampling class} applied to $P_{\btheta^*}$, to prove $Q \in \mathcal Q_n(\btheta^*, \rho^+_{\delta}, \bar P)$ it suffices to show that $Q$ is a region-based scheme in Remark \ref{rmk: region-based example} that satisfies conditions (a)--(c) in \eqref{eq: sampling class}, conditions (A1)--(A3) and the frequency bound $\sum_{i=1}^N \PP_{\btheta^*}(\mathcal G_i^c) \leq C_2\, n$. We verify these in Steps 1--5 below. All constants depend only on $b$ and the constants in Corollary \ref{cor: random thm for gaussian}, and not on $\btheta^*$, so the conclusion holds for all $P_{\btheta^*} \in \mathcal P(\btheta_0, r)$ with the same constant in (d).

Let $M_N = C \log N$ for a sufficiently large constant $C > 0$, and define
\[
\mathcal G_N := \big\{ \norm{\hat\btheta_1 - \btheta^*}_2 \leq r_N \big\}, \qquad r_N := C M_N \sqrt{\frac{d \log N}{n_1 \delta}}, \qquad \epsilon_N := r_N \sqrt{1 + d M_N^2}.
\]
Since $\epsilon_N \lesssim d (\log N)^{5/2} / \sqrt{n_1 \delta}$, condition \eqref{eq: step1 local} gives $\epsilon_N \log\frac{1}{\delta} \leq 1$ and $\epsilon_N \leq b$.

\medskip\noindent\textit{Step 1 (Region-based scheme and conditions (a)--(c)).} We index the data points in $\mathcal D_1$ before those in $\mathcal D_2$. For $\bX_i \in \mathcal{D}_1$, take $c_{i,1} = c_{i,2}$, so that the middle slab $S_i^{(2)}$ is empty, with $g_i^{(1)} = g_i^{(3)} = n_1/N_1$, and we set $\mathcal{G}_i = \Omega$. For $\bX_i \in \mathcal{D}_2$, take $\bw_i = \hat\btheta_1$, $c_{i,1} = -b$ and $c_{i,2} = b$, so that $S_i^{(2)} = \{ \bx : |\hat\btheta_1^T \tilde\bx| \le b \} = S$, with $\mathcal{A}_1 = \{2\}$, $\mathcal{A}_2 = \{1, 3\}$ and
\[
  g_i^{(2)} = c_{n,2} = \min\Big( \frac{n_2}{N_2 P_S},\, 1 \Big), \qquad g_i^{(1)} = g_i^{(3)} = c'_{n,2} = \frac{(n_2 - N_2 P_S)_+}{N_2 (1 - P_S)},
\]
where $P_S = \PP(\bX \in S \mid \hat\btheta_1)$. We set $\mathcal{G}_i = \mathcal G_N$, which is $\sigma(\bar O_{i-1})$-measurable since $\hat\btheta_1$ is determined by the data in $\mathcal{D}_1$. Conditions (a) and (b) hold because each $Q_i$ depends on the labels only through $\hat\btheta_1$. Condition (c) holds since
\[
\sum_{i=1}^N \EE[Q_i] = n_1 + N_2\, \EE\big[c_{n,2} P_S + c'_{n,2} (1 - P_S)\big] = n_1 + \EE\big[\min(n_2, N_2 P_S) + (n_2 - N_2 P_S)_+\big] = n.
\]
Since $S_i^{(2)}$ is empty for $\bX_i \in \mathcal D_1$, conditions (A1) and (A3) only concern $\bX_i \in \mathcal D_2$.

\medskip\noindent\textit{Step 2 (Condition (A1)).} We show that, on the event $\mathcal G_N$,
\begin{equation}\label{eq: A1 local}
P_S \lesssim P_b^*.
\end{equation}
Since $\delta \to 0$, we may assume $L \geq \Delta^2 + 2b$, so that \eqref{eq: slab comparison} and \eqref{eq: slab order L} apply with $a = b$. On the event $\mathcal G_N$, for any $\bx$ with $|\hat\btheta_1^T \tilde\bx| \leq b$ and $\norm{\bx}_\infty \leq M_N$,
\[
|\btheta^{*T} \tilde\bx| \leq |\hat\btheta_1^T \tilde\bx| + |(\hat\btheta_1 - \btheta^*)^T \tilde\bx| \leq b + r_N \sqrt{1 + d M_N^2} = b + \epsilon_N.
\]
Hence, on the event $\mathcal G_N$,
\begin{align*}
P_S &\leq \PP\big(|\btheta^{*T}\tilde\bX| \leq b + \epsilon_N\big) + \PP(\norm{\bX}_\infty > M_N)\\
&\leq e^{C r L^2}\, \PP\big(|\btheta_0^{T}\tilde\bX| \leq b + \epsilon_N\big) + \PP(\norm{\bX}_\infty > M_N)\\
&\leq e^{C r L^2} \Big(2 + e^{\epsilon_N (L/\Delta^2 + 1)}\Big) P_b^* + \PP(\norm{\bX}_\infty > M_N),
\end{align*}
where the second inequality follows from Lemma \ref{lem: slab perturbation} with $a = 2b$ and $a' = b + \epsilon_N$, and the third from \eqref{eq: slab comparison} with $(a, s) = (b, \epsilon_N)$. Since $L \leq \log\frac{1}{\delta}$, $r (\log\frac{1}{\delta})^2 \leq c_1$ and $\epsilon_N \log\frac{1}{\delta} \leq 1$, the first term is at most a constant multiple of $P_b^*$. For the second term, \eqref{eq: slab order L} with $a = b$ gives $P_b^* \geq e^{-C' L^2}$ for some constant $C' > 0$, and \eqref{eq: step1 local} implies $\delta \geq 1/N$ and $d \leq N$, so that $L \leq \log N$ and
\[
\PP(\norm{\bX}_\infty > M_N) \leq 2d\, e^{-cC^2 (\log N)^2} \leq e^{-C' (\log N)^2} \leq P_b^*
\]
when $C$ is sufficiently large. This proves \eqref{eq: A1 local}, which is (A1) with $\bar P = P_b^*$.

\medskip\noindent\textit{Step 3 (Condition (A2)).} We have $g_i^{(k)} = n_1/N_1 \lesssim n/N$ for $\bX_i \in \mathcal D_1$, and $g_i^{(k)} = c'_{n,2}$ for $\bX_i \in \mathcal D_2$ and $k \in \mathcal A_2$. If $P_S \leq 1/2$, then $c'_{n,2} \leq 2 n_2/N_2$. If $P_S > 1/2$ and $c'_{n,2} > 0$, then $n_2 > N_2 P_S > N_2/2$, so $c'_{n,2} \leq 1 < 2 n_2/N_2$. Hence $c'_{n,2} \leq 2 n_2/N_2 \lesssim n/N$, and (A2) holds.

\medskip\noindent\textit{Step 4 (Condition (A3)).} We show that, on the event $\mathcal G_N$,
\begin{equation}\label{eq: A3 local}
\lambda_{\max}\Big( \EE\big[ \bX \bX^T \mid \bX \in S, \hat\btheta_1 \big] \Big) \lesssim \Big(\log\frac{1}{\delta}\Big)^2.
\end{equation}
This matrix depends on the distribution of the data only through the marginal density $f$ of $\bX$, so it is the same under $P_{\btheta^*}$ and under $P_{\btheta_0}$, where $\bX$ given $Y = k$ follows $N_d(\bmu_k, \Sigma)$. On the event $\mathcal G_N$, we have $\norm{\hat\btheta_1 - \btheta_0}_2 \leq r_N + r$, where $r_N \leq \epsilon_N \leq 1/\log\frac{1}{\delta}$ and $r \leq c_1$. Since $\alpha_0 = \log\delta + O(1)$ and $\norm{\bbeta_0}_2 \asymp 1$, this gives $\hat\alpha_1 = \log\delta + O(1)$ and $\norm{\hat\bbeta_1}_2 \asymp 1$. Hence \eqref{eq: A3 local} follows from Proposition \ref{prop: rho+} below with $g_k(t) = e^{-t/2}$, for which $C_k \equiv 1$.

\medskip\noindent\textit{Step 5 (Frequency bound).} Since $\mathcal G_i = \Omega$ for $\bX_i \in \mathcal D_1$, we have
\[
\sum_{i=1}^N \PP_{\btheta^*}(\mathcal G_i^c) = N_2\, \PP_{\btheta^*}\big( \norm{\hat\btheta_1 - \btheta^*}_2 > r_N \big).
\]
Under $P_{\btheta^*}$, $\bX$ given $Y$ is no longer Gaussian, so Corollary \ref{cor: random thm for gaussian} does not apply directly. However, its proof uses the Gaussian model only through Assumptions \ref{ass: moments} and \ref{ass: par rate}, which hold under $P_{\btheta^*}$ by Lemma \ref{lem: local class}, and through the marginal distribution of $\bX$, which is still $f$. Following that proof with $M_n$ replaced by $M_N$ and with each probability bound $\frac{1}{d}$ replaced by $\frac{n}{4N}$, we obtain
\[
\PP_{\btheta^*}\bigg( \norm{\hat\btheta_1 - \btheta^*}_2 > C M_N \sqrt{\frac{d\, (\log d + \log\frac{N}{n})}{n_1 \delta}} \bigg) \leq \frac{n}{N}
\]
provided
\[
n_1 \delta \gtrsim d^2 M_N^4 \Big( \log d + \log\frac{N}{n} \Big).
\]
Here the level $M_N$ ensures that the truncation event satisfies $\PP(\mathcal E^c) \leq 2 n_1 d\, e^{-c M_N^2} \leq \frac{n}{4N}$. Since $d \leq n$ by \eqref{eq: step1 local}, we have $\log d + \log\frac{N}{n} \leq \log N$, so the condition holds by \eqref{eq: step1 local} and the radius above is at most $r_N$. Hence
\[
\sum_{i=1}^N \PP_{\btheta^*}(\mathcal G_i^c) = N_2\, \PP_{\btheta^*}(\mathcal G_N^c) \leq N \cdot \frac{n}{N} = n.
\]

\medskip
Steps 1--5 and Proposition \ref{prop: ex2 belongs to sampling class} give $Q \in \mathcal Q_n(\btheta^*, \rho^+_{\delta}, \bar P)$ with $\rho^+_{\delta} \asymp (\log\frac{1}{\delta})^2$ and $\bar P = P_b^*$, which completes the proof. The same argument applies to the sampling scheme of Algorithm \ref{algo: active}, for which $g_i^{(1)} = g_i^{(3)} = 0$ for $\bX_i \in \mathcal D_2$.
\end{proof}

\begin{proposition}\label{prop: rho+}
Suppose $\bX \mid Y = k \sim EC_d(\bmu_k, \Sigma_k, g_k)$ for $k = 0, 1$ with $\norm{\bmu_k}_2 \leq C$ and $c_0 \leq \lambda_{\min}(\Sigma_k) \leq \lambda_{\max}(\Sigma_k) \leq C_0$ for some constants $C, C_0, c_0 > 0$. Let $S = \{\bx : |\hat\btheta_1^T\tilde\bx| \leq b\}$ with $b \lesssim 1$, where $\hat\btheta_1 = (\hat\alpha_1, \hat\bbeta_1^T)^T$ satisfies $\hat\alpha_1 = \log\delta + O(1)$ and $\norm{\hat\bbeta_1}_2 \asymp 1$. Then $\lambda_{\max}\big(\EE[\bX\bX^T \mid \bX \in S]\big) \leq \rho^+_{\delta}$ with
\[
  \rho^+_{\delta} \;\asymp\; \max_{k \in \{0,1\}} \sup_{t \in I} C_k\big(q_k(t)\big) \;+\; \Big(\log \frac{1}{\delta}\Big)^2,
\]
where $I = \big[(-\hat\alpha_1 - b)/\|\hat\bbeta_1\|,\; (-\hat\alpha_1 + b)/\|\hat\bbeta_1\|\big]$ is the interval corresponding to the active set $S$ projected onto the direction $\bu_1 = \hat\bbeta_1 / \|\hat\bbeta_1\|$, and for each $k = 0, 1$,
\[
  C_k(x) = \frac{\int_x^\infty g_k(u)\, du}{2 g_k(x)}, \qquad q_k(t) = \frac{(t - v_{k1})^2}{\Lambda_{k,11}},
\]
with $v_{k1} = \bu_1^T \bmu_k$ and $\Lambda_{k,11} = \bu_1^T \Sigma_k\, \bu_1$. The first term arises from the conditional variance $\mathrm{Var}_k(\bX \mid \bX \in S)$ via Lemma \ref{lem: elliptical conditional mean/var}, while the second term arises from the conditional mean $\|\EE_k[\bX \mid \bX \in S]\|^2 \asymp (\log\frac{1}{\delta})^2$. In particular, for Gaussian designs with $g_k(t) = e^{-t/2}$, we have $C_k \equiv 1$, and hence $\rho^+_{\delta} \asymp (\log\frac{1}{\delta})^2$.
\end{proposition}

\begin{proof}[\textbf{\upshape Proof of Proposition \ref{prop: rho+}}]
We show the biggest eigenvalue of the second moment for each class $k \in \{0, 1\}$ separately. Decompose
\[
  \EE_k\big[ \bX \bX^T \mid \bX \in S \big] = \mathrm{Var}_k(\bX \mid \bX \in S) + \bmu_{Sk}\, \bmu_{Sk}^T,
\]
where $\bmu_{Sk} = \EE_k[\bX \mid \bX \in S]$, so that
\begin{equation}\label{eq: lambda max decomp}
  \lambda_{\max}\big( \EE_k[ \bX \bX^T \mid \bX \in S ] \big) \le \lambda_{\max}\big( \mathrm{Var}_k(\bX \mid \bX \in S) \big) + \|\bmu_{Sk}\|^2.
\end{equation}

For the second mean term in \eqref{eq: lambda max decomp}, let $U = (\bu_1, \dots, \bu_d)$ be an orthogonal matrix with first column $\bu_1$ and define $\bZ = U^T \bX$, so that $\bX \in S$ is equivalent to $Z_1 \in I$. By Lemma \ref{lem: elliptical rotation}, $\bZ \mid Y = k \sim EC_d(U^T \bmu_k, U^T \Sigma_k\, U, g_k)$. Following the same argument as in the proof of Proposition
\ref{prop: bound for pop Hessian active}, we write
\[
  U^T \bmu_k = \begin{pmatrix} v_{k1} \\ \bv_{k,-1} \end{pmatrix}, \qquad U^T \Sigma_k\, U = \begin{pmatrix} \Lambda_{k,11} & \Lambda_{k,12} \\ \Lambda_{k,21} & \Lambda_{k,22}
  \end{pmatrix},
\]
where $v_{k1} = \bu_1^T \bmu_k \in \RR$, $\bv_{k,-1} \in \RR^{d-1}$, $\Lambda_{k,11} = \bu_1^T \Sigma_k\, \bu_1 \in \RR$, and $\Lambda_{k,21} \in \RR^{(d-1) \times 1}$. By the proof of Proposition \ref{prop: bound for pop Hessian active}, we have
\[
  \EE_k[Z_1 \mid Z_1 \in I] \le \frac{-\hat\alpha_1 + b}{\|\hat\bbeta_1\|} \asymp \log \frac{1}{\delta}, \qquad \EE_k[\bZ_{-1} \mid Z_1 \in I] = \bv_{k,-1} + \Lambda_{k,21} \Lambda_{k,11}^{-1} \big( \EE_k[Z_1 \mid Z_1 \in I] - v_{k1} \big),
\]
and hence $\|\bmu_{Sk}\|^2 = \|\EE_k[\bZ \mid Z_1 \in I]\|^2 \lesssim (\log \frac{1}{\delta})^2$.

For the variance term in \eqref{eq: lambda max decomp}, since $\mathrm{Var}_k(\bX \mid \bX \in S) = U\, \mathrm{Var}_k(\bZ \mid Z_1 \in I)\, U^T$, the two matrices share the same eigenvalues. By the law of total variance,
\[
  \mathrm{Var}_k(\bZ \mid Z_1 \in I) = \EE_k\big[ \mathrm{Var}_k(\bZ \mid Z_1) \mid Z_1 \in I \big] + \mathrm{Var}_k\big[ \EE_k(\bZ \mid Z_1) \mid Z_1 \in I \big].
\]
From Proposition \ref{prop: bound for pop Hessian active}, we know the first term equals $\begin{pmatrix} 0 & \mathbf{0}^T \\ \mathbf{0} & \tilde{c}_{\delta,b}^{(k)}\, \Lambda_{k,22 \cdot 1} \end{pmatrix}$ where $\tilde{c}_{\delta,b}^{(k)} = \EE_k[C_k(q_k(Z_1)) \mid Z_1 \in I]$ and $\Lambda_{k,22 \cdot 1} = \Lambda_{k,22} - \Lambda_{k,21} \Lambda_{k,11}^{-1} \Lambda_{k,12}$, and the second term equals $\tau_k^2\, \bl_k \bl_k^T$ where $\tau_k^2 = \mathrm{Var}_k(Z_1 \mid Z_1 \in I)$ and $\bl_k = (1,\; \Lambda_{k,21} \Lambda_{k,11}^{-1})^T$. Hence
\begin{equation}\label{eq: var decomp}
  \mathrm{Var}_k(\bZ \mid Z_1 \in I) = \begin{pmatrix} 0 & \mathbf{0}^T \\ \mathbf{0} & \tilde{c}_{\delta,b}^{(k)}\, \Lambda_{k,22 \cdot 1} \end{pmatrix} + \tau_k^2\, \bl_k \bl_k^T.
\end{equation}
For any unit vector $\bv = \begin{pmatrix}
    v_1\\
    \bv_2
\end{pmatrix} \in \RR^d$ with $\norm{\bv}_2 = 1$ and $v_1 \in \RR, \bv_2 \in \RR^{d-1}$, we know
\begin{equation}\label{eq: quad form of cond var}
    \bv^T \Var_k(\bZ \mid Z_1 \in I) \bv = \tilde{c}_{\delta,b}^{(k)} \bv_2^T \Lambda_{k,22.1} \bv_2 + \tau_k^2\left(v_1 + \bv_2^T \Lambda_{k,21}(\Lambda_{k,11})^{-1} \right)^2.
\end{equation}
For the first term,
\begin{align*}
    \bv_2^T \Lambda_{k,22 \cdot 1} \bv_2
    &\leq \lambda_{\max}(\Lambda_{k,22 \cdot 1})\, \norm{\bv_2}_2^2
    \leq \lambda_{\max}(\Lambda_{k,22 \cdot 1})
    \leq \lambda_{\max}(\Lambda_{k,22})
    \leq \lambda_{\max}(U^T \Sigma_k\, U)
    \leq C,
\end{align*}
for some constant $C>0$, where the second inequality uses $\norm{\bv_2}_2^2 \le \norm{\bv}_2^2 = 1$, the third follows from $\Lambda_{k,22 \cdot 1} = \Lambda_{k,22} - \Lambda_{k,21} \Lambda_{k,11}^{-1} \Lambda_{k,12} \preceq \Lambda_{k,22}$, the fourth from the interlacing inequality for principal submatrices, and the last from $\lambda_{\max}(U^T \Sigma_k\, U) = \lambda_{\max}(\Sigma_k) \le C_0$ by assumption. For the second term in \eqref{eq: quad form of cond var}, we know
\[
\tau_k^2 = \Var_k(Z_1 \mid Z_1 \in I) \leq \frac{|I|^2}{4} = \frac{b^2}{\norm{\hat\bbeta_1}^2} = O(1).
\]
Additionally,
\[
\left(v_1 + \bv_2^T \Lambda_{k,21}(\Lambda_{k,11})^{-1} \right)^2 \leq 2 (v_1^2 + (\bv_2^T \Lambda_{k,21}(\Lambda_{k,11})^{-1})^2) \lesssim v_1^2 + \norm{\Lambda_{k,21}(\Lambda_{k,11})^{-1}}^2 \norm{\bv_2}^2.
\]
Since $\Lambda_k = U^T \Sigma_k U$ and $\Sigma_k \bu_1 = \sum_{j=1}^d (\bu_j^T \Sigma_k \bu_1) \bu_j$, we get $\norm{\Sigma_k \bu_1}^2 = \norm{\Lambda_{k,11}}^2 + \norm{\Lambda_{k,21}}^2$, which implies
\[
\norm{\Lambda_{k,21}}^2 = \norm{\Sigma_k \bu_1}^2 - \norm{\Lambda_{k,11}}^2 \leq \norm{\Sigma_k \bu_1}^2 \leq \norm{\Sigma_k}^2_{op} \leq C_0^2.
\]
Also, $\Lambda_{k,11} = \bu_1^T \Sigma_k \bu_1 \geq c_0$. Hence, $\norm{\Lambda_{k,21}(\Lambda_{k,11})^{-1}}^2 = O(1)$ and $\left(v_1 + \bv_2^T \Lambda_{k,21}(\Lambda_{k,11})^{-1} \right)^2 = O(1)$.
Combining bounds for the two terms, we get
\[
    \bv^T \Var_k(\bZ \mid Z_1 \in I) \bv \lesssim \tilde{c}_{\delta,b}^{(k)} + 1
\]
and
\[
\lambda_{\max}(\EE_k(\bX\bX^T \mid \bX \in S)) \lesssim \tilde{c}_{\delta,b}^{(k)} + (\log \frac{1}{\delta})^2.
\]
By Bayes' formula,
\begin{align*}
    \EE[\bX\bX^T \mid \bX \in S] &= \PP(Y=1 \mid \bX \in S) \EE_1[\bX\bX^T \mid \bX \in S] + \PP(Y=0 \mid \bX \in S) \EE_0[\bX\bX^T \mid \bX \in S]\\
    &\preceq \left(\max_{k \in \{0,1\}} \sup_{t \in I} C_k\big(q_k(t)\big) \;+\; \Big(\log \frac{1}{\delta}\Big)^2\right) \mathbb{I},
\end{align*}
which completes the proof.
\end{proof}

\begin{remark}[Upper bound over the local class]\label{rmk: local upper bound}
Suppose $r \leq c_1 \min\{(\log\frac{1}{\delta})^{-2}, (\sqrt{d}\, \log n_2)^{-1}\}$ for a sufficiently small constant $c_1 > 0$. Then the bound in Corollary \ref{cor: adaptive-gaussian} holds for every $P_{\btheta^*} \in \mathcal P(\btheta_0, r)$ with constants that do not depend on $\btheta^*$. Replacing $\btheta_0$ by $\btheta^*$ affects the proof of Corollary \ref{cor: adaptive-gaussian} in three places. First, Assumptions \ref{ass: moments} and \ref{ass: par rate} still hold with $\PP_{\btheta^*}(Y = 1) \asymp \delta$ by Lemma \ref{lem: local class}, and $\norm{\bbeta^*}_2 \asymp 1$ since $\norm{\bbeta^* - \bbeta_0}_2 \leq r$ and $\norm{\bbeta_0}_2 \asymp 1$. Second, $P_S \asymp P_b^*$ by Lemma \ref{lem: slab perturbation} and \eqref{eq: slab comparison}, as in Step 2 of the proof of Proposition \ref{prop: algo in local class}. Third, for $\bx \in S$ with $\norm{\bx}_\infty \leq M_n$, where $M_n = C\log n_2$ is the truncation level in the proof of Corollary \ref{cor: active thm for gaussian}, both $|\btheta^{*T}\tilde\bx|$ and $|\btheta_0^T\tilde\bx|$ are bounded by a constant, so that
\[
p_{\btheta^*}(\bx)\big(1 - p_{\btheta^*}(\bx)\big) \;\asymp\; p_{\btheta_0}(\bx)\big(1 - p_{\btheta_0}(\bx)\big) \;\asymp\; 1,
\]
and the lower bound on the Hessian in Step 2 of the proof of Corollary \ref{cor: active thm for gaussian} holds with the same $\kappa_{\delta,b} \asymp (\log\frac{1}{\delta})^{-4}$. The remaining steps depend on the distribution of the data only through $f$.
\end{remark}

\subsection{Additional Results for Real Data Analysis} \label{sec: additional_real_data}
This section presents additional results for the EMNIST analysis in Section~\ref{sec: real data}. We examine the effects of the label budget and tuning parameters on Algorithm~\ref{algo: adaptive}, and evaluate the bandwidth selection procedure in Algorithm~\ref{algo: cv bandwidth}. We also report the coverage of the confidence intervals. Unless otherwise specified, we use the same reference configuration as in Section~\ref{sec: real data}.
 
\begin{figure}[htbp]
  \centering
  \includegraphics[width=0.5\textwidth]{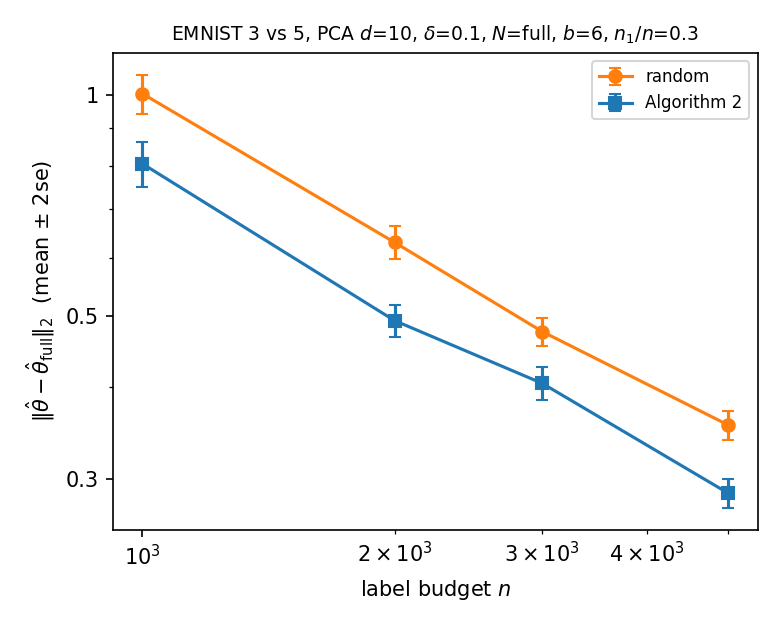}
  \caption{Estimation error of random sampling and Algorithm~\ref{algo: adaptive} on the EMNIST data as the label budget $n$ varies; at $n=1{,}000$ the pilot fails in $7\%$ of the replications.}
  \label{fig:real-n}
\end{figure}

\paragraph{Effects of the label budget and tuning parameters}
Figure~\ref{fig:real-n} examines the label budget $n$.
The errors of both methods decrease as $n$ increases, and
Algorithm~\ref{algo: adaptive} has smaller errors throughout.
The ratio of the random-sampling error to the active-sampling
error remains approximately $1.2$--$1.3$, indicating a fairly
stable relative improvement across the budgets considered.
At $n=1{,}000$, estimation fails in $7\%$ of active-sampling
replications, and the reported error excludes these failures.

\begin{figure}[htbp]
  \centering
  \begin{subfigure}[b]{0.48\textwidth}
    \includegraphics[width=\textwidth]{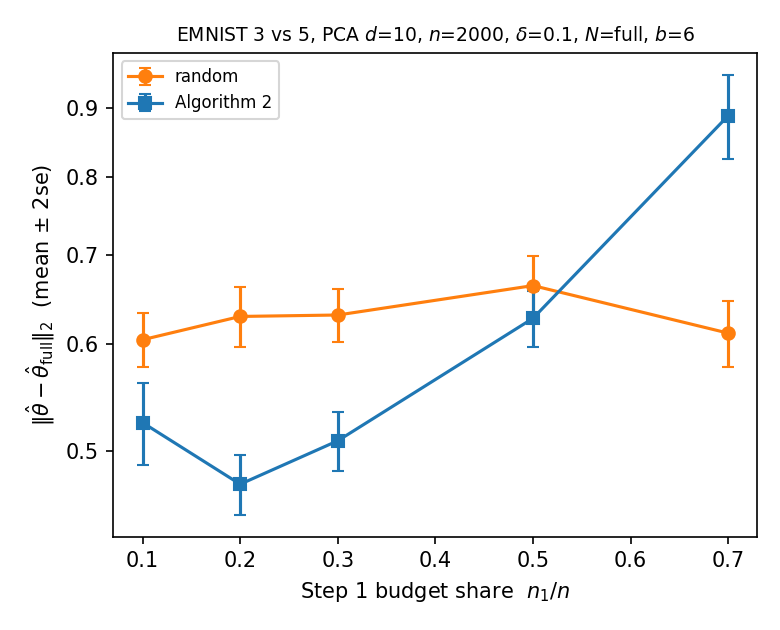}
    \caption{}\label{fig:real-sens-a}
  \end{subfigure}
  \hfill
  \begin{subfigure}[b]{0.48\textwidth}
    \includegraphics[width=\textwidth]{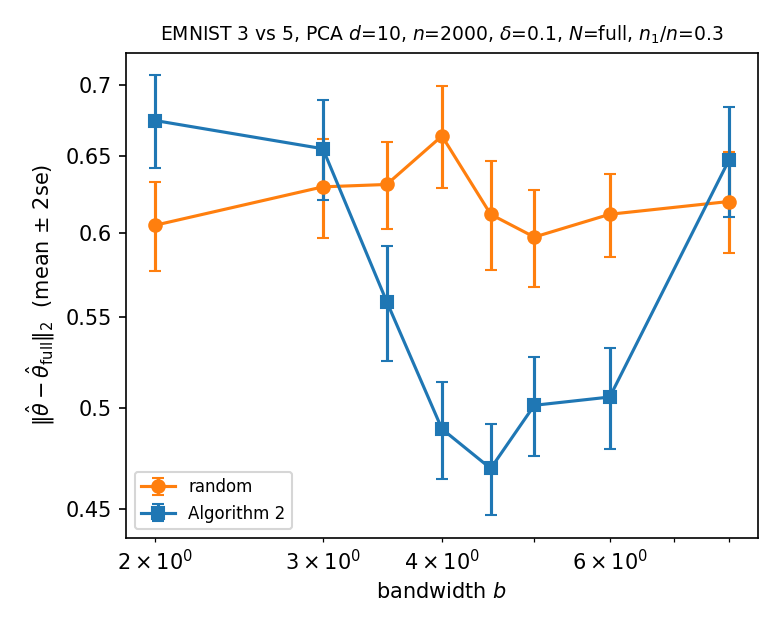}
    \caption{}\label{fig:real-sens-b}
  \end{subfigure}
  \caption{Sensitivity of Algorithm~\ref{algo: adaptive} on the EMNIST data, with random sampling as a reference. \subref{fig:real-sens-a} Error as the Step~1 budget fraction $n_1/n$ varies; at $n_1/n=0.1$ the pilot fails in $37\%$ of the replications and the result is conditional on pilot success. \subref{fig:real-sens-b} Error as the bandwidth $b$ varies.}
  \label{fig:real-sens}
\end{figure}

Figure~\ref{fig:real-sens-a} examines the Step~1 budget fraction
$n_1/n$. The error is U-shaped, with the minimum around
$n_1/n=0.2$. When the fraction is too small, the pilot may contain
too few minority observations to estimate the decision boundary
reliably. At $n_1/n=0.1$, estimation fails in $37\%$ of replications,
and the reported active-sampling error excludes these failures.
When the fraction is too large, fewer labels remain for Step~2,
and the error increases.

Figure~\ref{fig:real-sens-b} examines the bandwidth $b$.
The error is also U-shaped, with the smallest errors at around
$b=4.5$. Bandwidths of $3$ or less give errors comparable
to or larger than those of random sampling. As $b$ increases
beyond $4.5$, the error rises. At $b=8$, the active set covers
most of $\mathcal D_2$, and sampling within it becomes closer
to uniform sampling. Thus, a moderate bandwidth performs best
in this experiment. We use $b=6$ in the main experiments, so
the reported gains do not rely on choosing the bandwidth
with the smallest observed error.

\begin{figure}[htbp]
  \centering
  \includegraphics[width=0.5\textwidth]{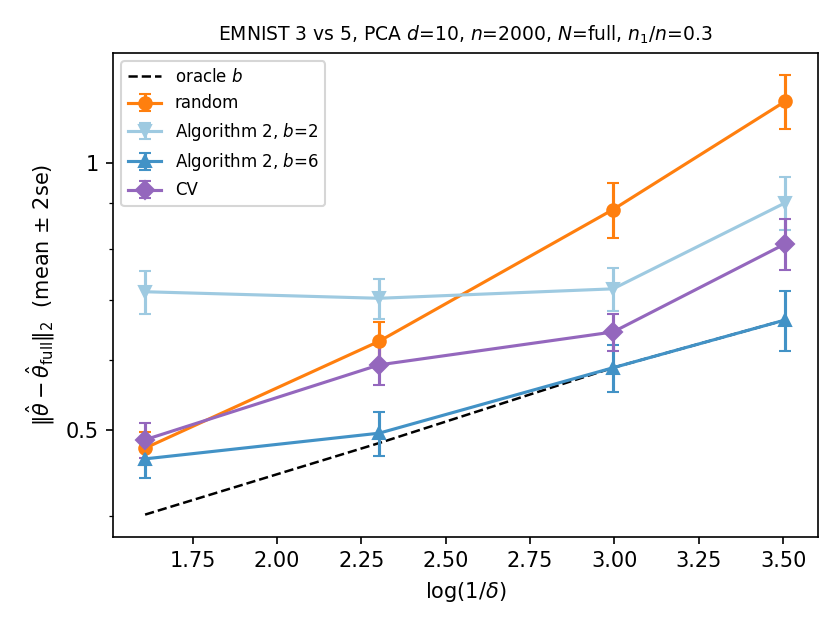}
  \caption{Comparison of the data-driven bandwidth selection procedure with random sampling, two fixed bandwidths, and the oracle bandwidth on the EMNIST data.}
  \label{fig:real-cv}
\end{figure}

\paragraph{Data-driven choice of the bandwidth.}
Figure~\ref{fig:real-cv} evaluates the bandwidth selection procedure in Algorithm~\ref{algo: cv bandwidth}, using the candidate set $\mathcal B=\{2,3,4,6,8\}$ and the same exploration and validation fractions as in Section~\ref{sec:sim-cv}. We compare the resulting estimator with random sampling, two fixed bandwidths, and the oracle bandwidth. The oracle bandwidth is the candidate with the smallest mean error relative to $\hat{\btheta}_{\mathrm{full}}$ at each $\delta$. It is not available in practice because its selection requires the full-pool labels. The selected estimator performs similarly to random sampling at $\delta=0.2$ and improves on it as the imbalance becomes more severe. Its mean error is about $10\%$--$25\%$ larger than the oracle error. It also improves on the fixed choice $b=2$, but has larger errors than the fixed choice $b=6$.
 
\begin{figure}[htbp]
  \centering
  \includegraphics[width=0.85\textwidth]{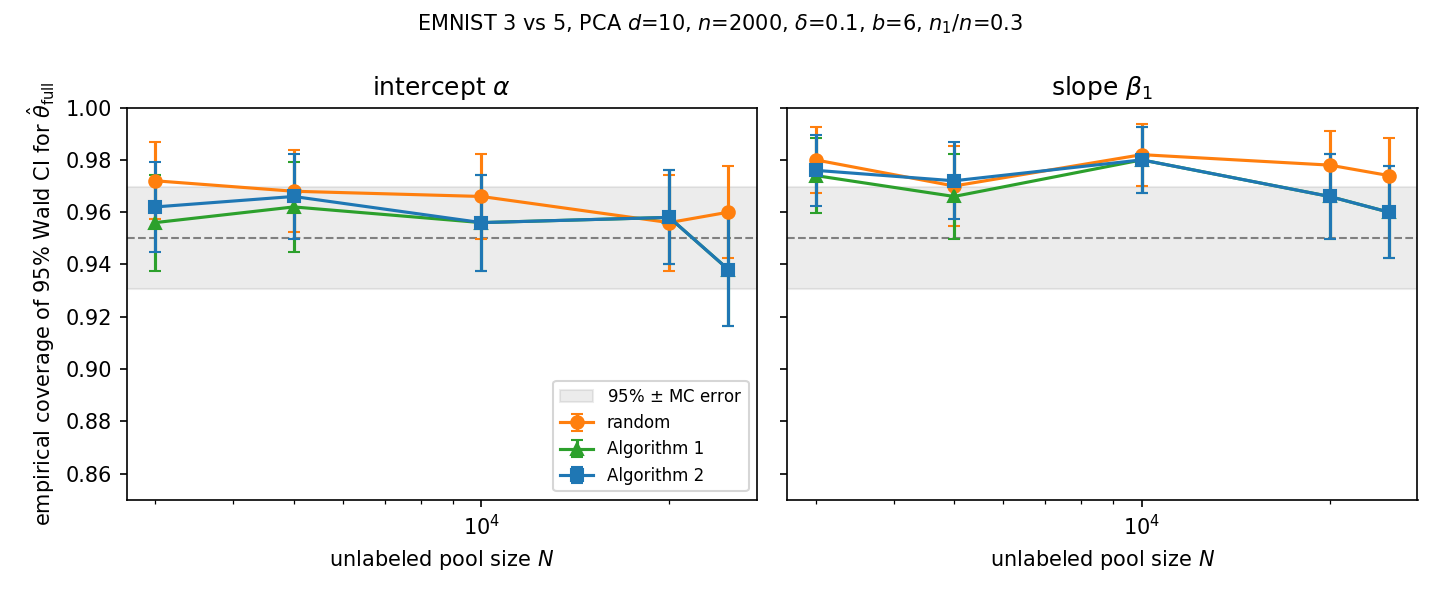}
  \caption{Empirical coverage of the $95\%$ confidence intervals for the intercept (left) and the first slope coordinate (right) of $\hat{\boldsymbol\theta}_{\rm full}$ on the EMNIST data, as the pool size varies, based on 500 replications. Error bars are $\pm2$ Monte Carlo standard errors and the shaded band is the approximate $95\%$ Monte Carlo confidence interval centered at $0.95$.}
  \label{fig:real-coverage}
\end{figure}

\paragraph{Coverage of the confidence intervals.}
Figure~\ref{fig:real-coverage} reports the empirical coverage of the $95\%$ confidence intervals in Corollaries~\ref{cor: CLT algo 1} and~\ref{cor: CLT algo 2}, using the intercept and first slope coordinate of $\hat{\btheta}_{\mathrm{full}}$ as reference targets. We use 500 replications and the same pool sizes as in Figure~\ref{fig:real-b}. Coverage is generally close to $95\%$ for the intercept and slightly higher for the slope across the three sampling methods. These results describe coverage of the full-data estimates rather than of known true parameters.
 
\end{document}